\documentclass{article}
\usepackage{fullpage}
\usepackage{amssymb}
\usepackage{amsmath}
\usepackage{amsthm}
\usepackage{multirow}
\usepackage{enumerate}
\usepackage{graphicx}
\usepackage{mathrsfs}
\usepackage[utf8]{inputenc}
\usepackage{makecell}

\usepackage{float}
\usepackage{pdfpages}
\usepackage{listings}

\usepackage[scr=euler, scrscaled=1.05]{mathalpha}

\usepackage[T1]{fontenc}  
\usepackage[inline]{enumitem}  
\usepackage{lmodern}  
\usepackage{braket}

\makeatletter%
\newsavebox{\Exbox}%

\newenvironment{remarks}
{\settowidth{\jeroenlen}{\textit{Remarks.}}%
	\begin{description}[leftmargin=\jeroenlen,labelwidth=0pt,labelsep=0pt]
		\item[\textit{Remarks.\qquad}]%
		\begin{enumerate}[leftmargin=0em,labelsep=0.5em]}
		{\end{enumerate}\end{description}}

\setlist[description]{font=\normalfont\itshape\space}
 \newlength{\jeroenlen}

\makeatother%

\usepackage{color}
\usepackage[pdfstartview=FitH,pdfpagemode=UseNone,colorlinks=true,citecolor=blue,linkcolor=blue,backref=page]{hyperref}

\usepackage{hyperref}
\usepackage{cleveref}
\usepackage{mathtools}
\usepackage{relsize}
\usepackage{amsfonts}
\usepackage[T1]{fontenc}
\usepackage{mathpazo}
\usepackage{bm}
\usepackage{changepage}
\usepackage{tcolorbox}
\usepackage{tikz}
\usepackage[dvipsnames,svgnames,table]{xcolor}
\usepackage{subcaption}
\usepackage{enumitem}
\usepackage{algorithm}
\usepackage{algcompatible}

\usepackage{dirtytalk}
\usepackage[thinc]{esdiff}
\usepackage[numbers]{natbib}
\usepackage{bbm}

\usepackage{tikz}
\usetikzlibrary{positioning}
\usetikzlibrary{calc}
\usetikzlibrary{decorations.shapes}
\usetikzlibrary{decorations.pathreplacing,angles,quotes}
\usepackage{todonotes}
\usepackage{BOONDOX-cal} 
\usepackage{textcomp}
\usepackage{blkarray}

\allowdisplaybreaks

\definecolor{blueviolet}{RGB}{60,50,200}
\definecolor{oliveg}{RGB}{40,200,30}
\hypersetup{colorlinks=true,       
    linkcolor=blueviolet,
    citecolor=oliveg,
}

\newtheorem{theorem}{Theorem}
\newtheorem{Lemma}{Lemma}
\theoremstyle{definition}
\newtheorem{definition}{Definition}[section]
\newtheorem{problem}{Problem}[section]
\newtheorem{proposition}{Proposition}[section] 
\newtheorem{lemma}{Lemma}[section]
\newtheorem{fact}{Fact}[section]

\newtheorem{corollary}{Corollary}[section]
\newtheorem{claim}{Claim}[section]

\newtheorem{observation}{Observation}[section]



\algrenewcommand\alglinenumber[1]{\footnotesize #1.}

\newcommand{\abs}[1]{\left\lvert#1\right\rvert}

\newcommand{\veca}{{\mathbf{a}}}
\newcommand{\vecb}{{\mathbf{b}}}

\newcommand{\vece}{{\mathbf{e}}}

\newcommand{\vecu}{{\mathbf{u}}}

\newcommand{\vecx}{{\mathbf{x}}}
\newcommand{\vecy}{{\mathbf{y}}}

\newcommand{\vecone}{{\mathbf{1}}}

\newcommand{\C}{\mathbb{C}}
\newcommand{\F}{\mathbb{F}}

\newcommand{\K}{\mathbb{K}}

\newcommand{\N}{\mathbb{N}}
\newcommand{\Q}{\mathbb{Q}}
\newcommand{\R}{\mathbb{R}}

\newcommand{\Z}{\mathbb{Z}}

\newcommand{\cC}{\mathcal{C}}

\newcommand{\cF}{\mathcal{F}}
\newcommand{\cG}{\mathcal{G}}

\renewcommand{\P}{\mathsf{P}}
\newcommand{\NP}{\mathsf{NP}}

\newcommand{\VP}{\mathsf{VP}}
\newcommand{\VNP}{\mathsf{VNP}}

\newcommand{\SAT}{\mathrm{3\text{-}SAT}}

\newcommand{\poly}{\textnormal{poly}}

\newcommand{\NW}{\mathsf{NW}}
\newcommand{\GL}{\mathrm{GL}}

\makeatletter
\newcommand\footnoteref[1]{\protected@xdef\@thefnmark{\ref{#1}}\@footnotemark}
\makeatother

\definecolor{DSgray}{cmyk}{0,0,0,0.7}

\definecolor{anti-flashwhite}{rgb}{0.95, 0.95, 0.96}
\definecolor{britishracinggreen}{rgb}{0.0, 0.26, 0.15}
\definecolor{cornellred}{rgb}{0.7, 0.11, 0.11}
\definecolor{cream}{rgb}{1.0, 0.99, 0.82}
\definecolor{lavender}{rgb}{0.9, 0.9, 0.98}
\definecolor{midnightblue}{rgb}{0.1, 0.1, 0.44}	
\definecolor{deepsaffron}{rgb}{1.0, 0.6, 0.2}
\definecolor{piggypink}{rgb}{0.99, 0.87, 0.9}
\definecolor{dollarbill}{rgb}{0.52, 0.73, 0.4}
\definecolor{crimsonred}{rgb}{0.6, 0.0, 0.0}
\definecolor{persiangreen}{rgb}{0, 0.5, 0.0}
\definecolor{celadon}{rgb}{0.87, 0.99, 0.8}
\definecolor{dukeblue}{rgb}{0.53, 0.0, 0.69}
\definecolor{sealbrown}{rgb}{0.44, 0.28, 0.1}
\definecolor{wheat}{rgb}{0.94, 0.92, 0.84}	
\definecolor{patriarch}{rgb}{0.03, 0.57, 0.82}
\definecolor{cerise}{rgb}{0.96, 0.0, 0.63}
\definecolor{scarlet}{rgb}{0.96, 0.0, 0.63}
\definecolor{almond}{rgb}{0.94, 0.87, 0.8}
\definecolor{aliceblue}{rgb}{0.94, 0.97, 1.0}

\newcommand{\Fqzk}{\mathbb{F}_q[z]_{<k}}
\newcommand{\Uq}{\mathsf{U}_q}
\newcommand{\NWfamily}{\mathscr{NW}}
\newcommand{\Ufamily}{\mathscr{U}}
\newcommand{\divs}{\; | \;}
\newcommand{\Ccal}{\mathcal{C}}
\newcommand{\tCSP}{3\text{-}\mathsf{CSP}}
\newcommand{\tCSPfamily}{3\text{-}\mathscr{CSP}}
\newcommand{\Fc}{F_{\Ccal}}
\newcommand{\HC}{\mathsf{HC}_n}
\newcommand{\HCfamily}{\mathscr{HC}}
\newcommand{\Gfamily}{\mathscr{G}}
\newcommand{\chitilde}{\Tilde{\chi}}
\newcommand{\NWZ}{\mathsf{NW\text{-}ZERO}}
\newcommand{\NWNZ}{\mathsf{NW\text{-}NONZERO}}
\newcommand{\chiM}{\chi\text{ mod }M}
\newcommand{\CmodM}{C\text{ mod }M}

\usepackage{graphicx} 

\title{On the Hardness of the Nisan-Wigderson Polynomial \\ and of Andreev's Problem}
\author{
 {Abhiram Aravind} \\ \normalsize{Indian Institute of Science}\\
 	\normalsize{\tt{abhirama@iisc.ac.in}} \and 
{Agrim Dewan} \\	\normalsize{Indian Institute of Science}\\
 	\normalsize{\tt{agrimdewan@iisc.ac.in}} \and 
{Nikhil Gupta} \\	\normalsize{Indraprastha Institute of } \\ \normalsize{Information Technology, Delhi} \\
 	    \normalsize{\tt{nikhil@iiitd.ac.in}} \and      
{Chandan Saha} \\ \normalsize{Indian Institute of Science}\\ 	  \normalsize{\tt{chandan@iisc.ac.in}}
}
\date{}
\begin{document}

\maketitle

\begin{abstract}
The Nisan-Wigderson design polynomial $(\NW)$ has been extensively used in proving strong lower bounds for various classes of arithmetic circuits. Every pair of monomials in $\NW$ exhibits \emph{low overlap}, a structural property that directly connects $\NW$ to the celebrated Reed--Solomon codes and has been crucially exploited in every lower bound result obtained by using this polynomial. Given $\NW$'s utility, it is natural to ask if the Nisan-Wigderson polynomial family $\NWfamily \in \VP$, i.e., whether $\NW$ can be computed by a polynomial-size arithmetic circuit. The definition of $\NWfamily$ given in \cite{KayalSS14} puts it in $\VNP$, an algebraic analogue of $\NP$, but the exact computational complexity of $\NW$ remained elusive for more than a decade.

We prove that $\NWfamily$ is $\VNP$-complete over all fields by showing that the \emph{Hamiltonian cycle polynomial} ($\mathsf{HC}$) is a $p$-projection of $\NW$. The Hamiltonian cycle and the permanent polynomial families are classic $\VNP$-complete families \cite{Val79a}. For both, Anthropic \cite{Anth26} and OpenAI \cite{Open26} recently claimed super-polynomial circuit lower bounds over every field (except permanent over characteristic 2 fields), settling Valiant's long-standing conjecture that $\VP \neq \VNP$ over every field. Combining this remarkable result with the $\VNP$-completeness of $\NWfamily$ implies that $\NW$ admits no polynomial-size arithmetic circuit over any field. 

We also study the \emph{zero testing} problem for $\NWfamily$, denoted by $\NWZ$, and its complement, denoted by $\NWNZ$. In $\NWZ$, we are given a Boolean assignment $\veca$, and we have to decide whether $\NW(\veca) = 0$. Efficient zero-testing algorithms are known for the permanent, while zero-testing for the Hamiltonian cycle polynomial is co-$\NP$-complete. While $\NWNZ\in \NP$, it was unknown whether $\NWNZ$ is $\NP$-complete. $\NWNZ$ is closely connected to another long-standing open question called \emph{Andreev's Problem}, which asks to decide, for a given $S\subseteq \F_q^2$ and an integer $d$, whether there exists a polynomial $f\in \F_{q}[z]$ of degree less than $d$ such that $(a,f(a))\in S$ for every element $a$ of $\F_q$. Andreev's problem was defined in \cite{Andreev85}, and \cite{Johnson86} left its $\NP$-completeness as an open problem. We show that $\NWNZ$ is $\NP$-complete under Las-Vegas polynomial-time reductions.  

The $\VNP$-completeness of $\NWfamily$ goes via a polynomial $\mathsf{CSP}$ corresponding to \emph{Constraint Satisfaction Problems}. We observe that proving $\mathsf{CSP}$ is a $p$-projection of $\NW$ suffices to argue that $\mathsf{HC}$ is a $p$-projection of $\NW$. We prove the former by carefully mapping some \emph{nice} monomials of $\NW$ to the monomials of $\mathsf{CSP}$ and mapping other monomials to zero. One of the main tools used to argue this is the existence (in fact, the abundance) of \underline{irreducible} polynomials of low degree that take prescribed values at chosen points from the finite field. This is obtained by studying \emph{characters} of quotient polynomial rings and using \emph{Weil's bound}. The $\NP$-completeness of $\NWNZ$ under Las-Vegas polynomial-time reduction follows from the proof of the $\VNP$-completeness of $\NWfamily$ and the density of such irreducible polynomials.\\

\noindent \textbf{AI use disclosure:} GPT-6 Astra came up with the proofs of all the results in this work with almost no technical input from the human authors. Subsequently, the authors interacted with Astra to understand and simplify the proofs. The authors take complete responsibility for the correctness of the proofs. The article is written entirely by the authors. GPT-6.3 Astra has been used for minor copy-editing. 
\end{abstract}
\thispagestyle{empty}
\clearpage
\thispagestyle{empty}
\setcounter{tocdepth}{2}
\tableofcontents
\thispagestyle{empty}
\newpage
\setcounter{page}{1}

\section{Introduction} \label{section-intro}

Polynomials are among the most fundamental objects in mathematics, with a pervasive presence across both pure mathematics and theoretical computer science. In this work, we study multivariate polynomials from a computational complexity perspective, with an emphasis on their efficient computation. An arithmetic circuit is a natural model for computing polynomials. It is a directed acyclic graph whose input nodes are labelled by variables or constants from a field $\F$, and whose internal nodes are labelled by either (+) or $(\times)$. Each internal node computes the polynomial obtained by applying its corresponding operation to the polynomials computed by its children, and the polynomial computed at the output node is the polynomial computed by the circuit. We define the size of a circuit as the number of nodes in it, which captures the number of arithmetic operations needed to compute a polynomial. 

It is natural to ask whether a degree-$d$ polynomial $f\in \F[x_1,\ldots,x_n]$ can be computed by an arithmetic circuit of size $\poly(n,d)$, which we henceforth refer to as a \emph{small} circuit. This question leads naturally to the complexity classes $\VP$ and $\VNP$, the algebraic analogues of $\P$ and $\NP$, respectively.\footnote{The classes $\VP$ and $\VNP$ originate in the seminal work of Valiant~\cite{Val79a}, where they were introduced as the classes of $p$-computable and $p$-definable families of polynomials, respectively.} Throughout this discussion, we restrict our attention to $n$-variate polynomials of degree $\poly(n)$. $\VP$ consists of families of polynomials computable by small arithmetic circuits, whereas $\VNP$ captures families of polynomials whose coefficients are "efficiently" computable; see Lemma \ref{lem: valiant criteria} for a sufficient criterion for membership in $\VNP$. We know that $\VP\subseteq \VNP$ and an immediate question arising here is whether every polynomial family in $\VNP$ is also in $\VP$; Valiant conjectured that this is not true. This question, famously known as the $\VP$ versus $\VNP$ problem, remained one of the central open problems in algebraic complexity for nearly five decades.

The $\VP$ versus $\VNP$ problem was very recently settled independently by Anthropic \cite{Anth26} and OpenAI \cite{Open26}, thereby resolving Valiant's conjecture. They showed that over any field (except characteristic two fields for the permanent\footnote{Over fields of characteristic two, the permanent and the determinant polynomials are the same, hence the permanent family is in $\VP$ over such fields.}), any arithmetic circuit computing the \emph{permanent polynomial} or the \emph{Hamiltonian cycle polynomial} requires super-polynomial size. Since both these polynomial families are in $\VNP$, we get that $\VP$ is a proper subset of $\VNP$ over any field. Apart from its own relevance, the $\VP$ versus $\VNP$ problem is also connected to the $\P$ versus $\NP$ problem. It is known that over finite fields and fields of characteristic zero, $\P \neq \NP$ in the non-uniform setting implies $\VP \neq \VNP$ \footnote{This implication was previously known unconditionally over finite fields \cite{Valiant1992,Burgisser2000}, and conditionally over fields of characteristic $0$ assuming the Generalised Riemann Hypothesis (GRH) \cite{Burgisser2000}. Recently, Alp\"{o}ge and Anthropic \cite{alpoge2026grh} claimed a proof of the GRH. OpenAI also claimed a proof of the Extended Riemann Hypothesis (ERH) \cite{OpenERH26} which implies GRH. If correct, the implication would hold unconditionally over characteristic zero fields as well.}. Thus, separating $\VP$ from $\VNP$ clears a major algebraic prerequisite in the pursuit of settling $\P$ versus $\NP$, though it does not yet settle non-uniform $\P \neq \NP$, as the converse implication remains open.

One may wonder whether the super-polynomial circuit lower bounds for the permanent and the Hamiltonian cycle polynomial families extend to other families in $\VNP$. Indeed, this holds and is precisely captured by the property of $\VNP$-completeness possessed by these two polynomial families. VNP-completeness is the algebraic counterpart of $\NP$-completeness. Any $\VNP$-complete family serves as a universal representative for the computational hardness of $\VNP$ in the sense that every polynomial family in $\VNP$ is a \emph{$p$-projection} of a $\VNP$-complete polynomial; see Section \ref{sec:proj n comp}. Thus, a super-polynomial circuit lower bound for any $\VNP$-family is automatically inherited by every $\VNP$-complete family.  As $\VP \neq \VNP$, no $\VNP$-complete polynomial family admits polynomial-size arithmetic circuits.

Several polynomial families have extensive applications for establishing strong lower bounds on the size of various subclasses of arithmetic circuits, such as the permanent, the determinant, the iterated matrix multiplication (IMM) polynomial, etc. One of the most widely used polynomial families for proving strong circuit lower bounds in algebraic complexity theory is the \emph{Nisan-Wigderson design polynomial family}. The Nisan-Wigderson polynomial, introduced in \cite{KayalSS14}, is a multilinear polynomial with 0-1 coefficients and is parameterised by a natural number $k$ such that every pair of monomials in this polynomial has fewer than $k$ variables in common. Its monomials are in bijection with the set of univariate polynomials having degree less than $k$ over some finite field $\F_q$, where $q \geq k$. For further discussion, we denote this polynomial as $\NW_{q,k}(\vecx)$, which has $q^2$ variables and degree $q$, and the corresponding family by $\NWfamily$; see Section \ref{subsubsec: NW family} for more details. Since its inception, $\NWfamily$ has been extensively used in algebraic complexity for proving strong lower bounds on various classes of arithmetic circuits. See Section \ref{subsec: NW related works} for a detailed overview of the role of $\NWfamily$ in circuit lower bounds.  Given the overlapping constraints of the monomials of $\NW_{q,k}(\vecx)$, this polynomial is also intimately connected to Reed-Solomon codes \cite{ReedSolomon60}, a foundational family of error-correcting codes. Due to the wide-scale utility of $\NWfamily$, it is natural to investigate its computational complexity.

\begin{problem}[Circuit Complexity of $\NWfamily$] \label{prob: complexity of NW}
    \emph{Can $\NW_{q,k}(\vecx)$ be computed by $\poly(q)$-size arithmetic circuits?}
\end{problem}

By Valiant's criterion for $\VNP$ (Lemma \ref{lem: valiant criteria}), it follows that $\NWfamily\in \VNP$, but it was neither known to be $\VNP$-complete nor in $\VP$. We address Problem \ref{prob: complexity of NW} in this work and prove that the family defined by $\NW_{q,k}(\vecx)$ (for an appropriate choice of $k$) is $\VNP$-complete over every field; see Theorem \ref{thm: VNP-completeness of NWq,sqrt(2)} for a precise statement. As $\VP\neq \VNP$, we get that $\NW_{q,k}(\vecx)$ cannot be computed by any small circuit over any field. In the absence of an affirmative answer to Problem \ref{prob: complexity of NW}, some algorithmic questions around $\NWfamily$ are non-trivial. One of them is the \emph{zero testing} problem for $\NWfamily$ on the Boolean hypercube. 

\begin{problem}[Zero Testing for $\NWfamily$] \label{prob: zero-test}
    \emph{Given a prime power $q$, a positive integer $k \leq q$, and an assignment $\veca \in \{0,1\}^{q^2}$, decide whether $\NW_{q,k}(\veca) = 0$ over $\Z$. We denote this problem as $\NWZ$.} 
\end{problem}

Note that in $\NWZ$, the input is only $q, k$, and a Boolean assignment $\veca$. We do not have access to $\NW_{q,k}(\vecx)$, not even as a black-box. The problem $\NWZ$ lies in co-$\NP$. The complementary problem of checking if $\NW_{q,k}(\veca) \neq 0$ is denoted by $\NWNZ$, and it is in $\NP$: the certificate is a univariate $h$ over $\F_q$ of degree less than $k$ such that $\veca$ assigns value $1$ to variable $x_{a, h(a)}$ for every $a \in \F_q$. It was not known whether $\NWNZ$ is $\NP$-complete. This problem has also been studied for the two $\VNP$-complete families mentioned earlier: the permanent and the Hamiltonian cycle family. In particular, a polynomial-time zero testing algorithm for the permanent follows from an efficient algorithm to test whether a bipartite graph has a perfect matching \cite{Kuhn1955,FF56,HopcroftK73}, whereas zero-testing for the Hamiltonian cycle family is co-$\NP$-complete \cite{GareyJ79}. $\NWNZ$ is closely related to another classical problem in Boolean complexity, popularly known as Andreev's problem, introduced in \cite{Andreev85}, which is stated as follows. 

\begin{problem}[Andreev's Problem] \label{prob: Andreev}
    \emph{Given an $S \subseteq \F_{q}\times \F_q$ and a positive integer $d$, check if there is a polynomial $f \in \F_{q}[z]$ of degree less than $d$ such that $(a,f(a)) \in S$ for all $a \in \F_q$?}
\end{problem}
When $d \geq q$, then Andreev's problem can be solved efficiently by using polynomial interpolation. When $d$ is a constant, then, since the number of polynomials of degree less than $d$ is $q^{d}$, we can go over all choices of $f$ to solve Andreev's problem in time polynomial in $q$. Thus, the problem is interesting when $d < q$ and is not a constant. Note that if the input set $S$ in Andreev's problem is given as a $q \times q$ matrix over $\{0,1\}$, then flipping a $0$ to a $1$ in the matrix of a YES instance of the problem does \emph{not} cause the instance to become a NO instance. In other words, the underlying decision function in Andreev's problem is a \emph{monotone} function.\footnote{A Boolean function $f$ is monotone if for any $\veca$ we have  $f(\veca) \leq f(\vecb)$ for any $\vecb$ obtained from $\veca$ by flipping $0$s to $1$s in $\veca$.} Andreev's problem was introduced in \cite{Andreev85}, where the author studied  \emph{monotone} circuit lower bounds and showed an exponential monotone circuit lower bound.\footnote{A Boolean circuit is monotone if it uses OR and AND gates but does not use NOT gates.} In \cite{Johnson86}, Andreev's problem was noted to be in $\NP$ but its $\NP$-completeness was left as an open question. Andreev's problem is also connected to the list recovery problem for Reed-Solomon codes; see Section \ref{subsec: Andreev prob related works} for a more detailed exposition on Andreev's problem. As mentioned in the previous paragraph, Andreev's problem and $\NWNZ$ are closely connected. Informally, Andreev's problem asks whether there is a polynomial $f$ of degree less than $d$ such that the graph of the evaluations of $f$ over $\F_q$ passes through the set $S \subseteq \F_{q}^2$. If there is such an $f$, then it corresponds to a monomial of $\NW_{q, d}(\vecx)$, and consequently $\NW$ must evaluate to a non-zero value at the point $\veca \in \{0,1\}^{q^2}$ determined by the set $S$, and the converse can also be shown; for a formal statement, see Observation \ref{obs: NWNZ and Andreev} in Section \ref{sec: proof of Thm 4}. In this work, we show the $\NP$-completeness of $\NWNZ$ under randomised Las-Vegas reduction. This in turn shows that Andreev's problem is $\NP$-complete under the same reduction; see the discussion at the end of Section \ref{sec: proof of Thm 4} for the existence of a deterministic reduction.

We now formally state the results. The notations and terminologies that we follow are given in Section \ref{sec: prelims}.

\subsection{Our results}\label{subsec: our results}
In this section, we list the main results related to the computational hardness of $\NWfamily$ and of Andreev's problem. We formally define the Nisan-Wigderson polynomial in Section \ref{subsubsec: NW family} and give an important variant of this polynomial here. Let $q\in \N$ be a power of a prime number and $\vecy = \{y_{i,j}\, :\, i,j\in \F_{q^2}\}$. Let $\Uq(\vecy):= \NW_{q^2,q}(\vecy)$, i.e., 
    \begin{equation}\label{eq: poly Uq}
       \Uq(\vecy) = \sum_{f\in \F_{q^2}[z]_{<q}} \prod_{a\in \F_{q^2}} y_{a,f(a)}.
    \end{equation}

The first result establishes the pivotal role of $\Uq(\vecy)$. 
\begin{theorem}[Universality of $\Uq$]\label{thm: universal NW family}
    Let $q\in \N$ be a power of a prime number,  $S\subseteq \F_q$ be an arbitrary subset, $k\in \{1,\ldots, |S|\}$ be arbitrary, and $\NW_{q,S,k}(\vecx)$ be as described in Definition \ref{def: NW poly}. Then, there exists a projection $\pi:\vecy \to \vecx\cup\{0,1\}$ such that $\Uq(\pi(\vecy)) = \NW_{q,S,k}(\vecx)$. In other words, the Nisan-Wigderson polynomial family $\NWfamily$ is a $p$-projection of $\Ufamily:=\{\Uq(\vecy)\, :\, q\in \N \text{ is a power of a prime}\}$. 
\end{theorem}

We prove the above theorem in Section \ref{sec: proof of Thm 1}. A proof of the next theorem is given in Section \ref{sec: proof of Thm 2}.

\begin{theorem}[$\VNP$-completeness of $\{\Uq\}_{q \text{ prime}}$]\label{thm: VNP-completeness of Uq}
    Let $\K$ be a field. Then, the family $\{\Uq(\vecy)\, :\, q\in \N \text{ is a prime}\}$ is $\VNP$-complete over the coefficient field $\K$ under $p$-projections.
\end{theorem}

\begin{remarks}
    \item Theorem \ref{thm: VNP-completeness of Uq} implies $\VNP$-completeness of $\NWfamily$ for prime power index field $\F_{q^2}$. Theorem \ref{thm: VNP-completeness of NWq,sqrt(2)} (given below) establishes the $\VNP$-completeness of $\NWfamily$ for prime index field $\F_p$. Although Theorems \ref{thm: universal NW family} and \ref{thm: VNP-completeness of NWq,sqrt(2)} imply Theorem \ref{thm: VNP-completeness of Uq}, we still give its proof first as it is simpler and it builds the intuition behind the proof of Theorem \ref{thm: VNP-completeness of NWq,sqrt(2)}.
   \item The $\VNP$-completeness of $\NWfamily$ along with the super-polynomial lower bound for the Hamiltonian cycle polynomial \cite{Open26,Anth26} implies $\NWfamily$ is \emph{not} in $\VP$.
    \item The polynomial family $\{\Uq(\vecy)\, :\, q\in \N \text{ is a prime power}\}$ is also $\VNP$-complete over $\K$.
    \item Let $p_1\in \N$ be an arbitrarily fixed prime. Then, the polynomial family $\{\mathsf{U}_{q}(\vecy)\, :\, q = p_1^r, \text{ for some }r \in \N\}$ indexed by $q$ is also $\VNP$-complete over $\K$. Although this result does not follow immediately from Theorem \ref{thm: VNP-completeness of Uq}, it can be deduced from its proof.
    \item In the proof of the theorem, we show that the well-known $\VNP$-complete family $\HCfamily$ (Definition \ref{def: Hamiltonian cycle poly}) is a $p$-projection of $\{U_q(\vecy)\,:\, q\text{ is prime}\}$. This $p$-projection is not only existential, but also uniform, i.e., it can be constructed in randomised (Las-Vegas) polynomial time.
\end{remarks}

 At the core of the proof of Theorem \ref{thm: VNP-completeness of Uq} sits Lemma \ref{lem: irreducible interpolation lemma} given in Section \ref{subsubsec: proof idea of VNP completeness of Uq}, which shows how to perform interpolation to obtain low degree irreducible univariate polynomials. 

\begin{theorem}[$\VNP$-completeness of $\NWfamily$ for prime index field]\label{thm: VNP-completeness of NWq,sqrt(2)}
    Let $\K$ be a field. Then, the family $\{\NW_{p,\lfloor \sqrt{p}/2 \rfloor}:p \in \N,  \ p  \text{ is a prime}\}$ is $\VNP$-complete over $\K$ under $p$-projections.
\end{theorem}
\begin{remarks}
        \item More generally, the completeness holds for $\{\NW_{p,k}\}_{p \text{ prime}}$ for any function $k = k(p) \in [p^{\epsilon},p/3]$ where $\epsilon \in (0,1)$ is a fixed constant. See Section \ref{subsec: projection broader k} for details.
\end{remarks}
The proof of Theorem \ref{thm: VNP-completeness of NWq,sqrt(2)} relies on Lemmas \ref{lem: square-test} and \ref{lem: nonsquare-bound} given in Section \ref{subsubsec: proof idea of thm NWq,sqrt(2)}. Lemma \ref{lem: square-test} shows that if a bounded-degree polynomial over $\F_p$ evaluates to squares on all points in the field, then the polynomial is itself a square polynomial. Lemma \ref{lem: nonsquare-bound} bounds the number of points at which a non-square bounded degree polynomial evaluates to square values. 

Lastly, we show $\NWNZ$ is $\NP$-complete under randomised reductions in Theorem \ref{thm: Zero test NW NPh}, which also establishes the $\NP$-completeness of Andreev's problem under randomised reductions. The proof of Theorem \ref{thm: Zero test NW NPh} essentially follows from that of Theorem \ref{thm: VNP-completeness of NWq,sqrt(2)}.
\begin{theorem} \label{thm: Zero test NW NPh}
There is a randomised Las-Vegas reduction from $\SAT$ to $\NWNZ$.
\end{theorem}
\begin{remarks}
        \item The proof of the theorem in fact establishes that evaluating $\NW$ at a point in the Boolean hypercube is $\#\P$-complete under randomised Las Vegas reductions by using the \emph{parsimonious} nature of the reduction in the proof of Theorem \ref{thm: VNP-completeness of NWq,sqrt(2)}.

        \item The hardness of Andreev's problem also implies that of the list recovery problem for Reed-Solomon codes; see Section \ref{subsec: Andreev prob related works} for the connection between the two problems.

\end{remarks}

\begin{corollary} \label{corollary: Andreev NPh}
 Andreev's problem over $\F_p$ with degree parameter $d \in [p^{\epsilon},p/3]$, where $\epsilon \in (0,1)$ is a fixed constant, is $\NP$-complete, and the counting version is $\#\P$-complete, under randomised Las Vegas reductions.
\end{corollary}

\paragraph{Organisation of the paper.} Section \ref{subsec: proof overview} gives a high-level overview of the proofs of all the theorems. Section \ref{subsec: related works} surveys the known literature on $\NWfamily$ (Section \ref{subsec: NW related works}) and Andreev's problem (Section \ref{subsec: Andreev prob related works}). Section \ref{subsec: NW comparison} compares $\NWfamily$ with the permanent and the Hamiltonian cycle polynomial families. Section \ref{sec: proof of Thm 1} proves Theorem \ref{thm: universal NW family}. In Section \ref{sec: proof of Thm 2}, Theorem \ref{thm: VNP-completeness of Uq} is proved using Lemma \ref{lem: irreducible interpolation lemma}. Theorem \ref{thm: VNP-completeness of NWq,sqrt(2)} is proved in Section \ref{sec: proof of Thm 3}. Lastly, Theorem \ref{thm: Zero test NW NPh} is proved in Section \ref{sec: proof of Thm 4}. The proofs of Lemmas \ref{lem: irreducible interpolation lemma}, \ref{lem: square-test}, and \ref{lem: nonsquare-bound} are given in Appendices \ref{sec: Proof of Irreducibilty Interpolation lemma}, \ref{sec: Proof of the square value lemma}, and \ref{sec: Proof of non-square evaluation bound} respectively. The algebraic preliminaries for the proofs of the aforementioned lemmas are in Appendix \ref{appendix: alg prelim}.

\subsection{Proof overviews} \label{subsec: proof overview}
In this section, we give high-level proof ideas for our results. We direct the reader to Section \ref{subsubsec: NW family} to become familiar with the formal details of the Nisan-Wigderson design polynomial family. 

\subsubsection{Proof overview of Theorem \ref{thm: universal NW family}}

The complete proof of Theorem \ref{thm: universal NW family} is given in Section \ref{sec: proof of Thm 1}. Recall the polynomial $\Uq(\vecy)$ defined in Equation \eqref{eq: poly Uq}. Let $q$ be a power of a prime number. We want to show that for every $S\subseteq \F_q$ and for every $k\in [|S|]$, there exists a projection $\pi:\vecy \to \vecx \cup \{0,1\}$ such that $\Uq(\pi(\vecy)) = \NW_{q,S,k}(\vecx)$. We know from Equations \eqref{eq: poly Uq} and \eqref{eq: NW{q,S,k} defn} that the monomials of $\Uq(\vecy)$ and $\NW_{q,S,k}(\vecx)$ correspond to polynomials in $\F_{q^2}[z]_{<q}$ and polynomials in $\F_q[z]_{<k}$ whose evaluations are restricted to $S$, respectively, and we want to map some of the polynomials in $\F_{q^2}[z]_{<q}$ to polynomials in $\F_q[z]_{<k}$ via $\pi$. 

The core idea of this proof is twofold: how to bring the degrees of univariate polynomials down from $q$ to $k$ and how to project polynomials over $\F_{q^2}$ to polynomials over $\F_q$. To address the first issue, we choose a specific polynomial $Q\in \F_{q^2}[z]$ such that $\deg(Q)=q-k$. Then, we restrict our attention only to the polynomials in $\F_{q^2}[z]_{<q}$ of the kind $h\cdot Q$, where $\deg(h)<k$. So, in principle, we just focus on $h\in \F_{q^2}[z]_{<k}$, thereby bringing down the degree cutoffs from $q$ to $k$. To address the second objective mentioned above, we just focus on polynomials $h$ in $\F_{q^2}[z]_{<k}$ with coefficients in $\F_q$. This is done by retaining only those variables in $\vecy$ whose \emph{indices} correspond to evaluations of polynomials in $\F_{q^2}[z]_{<k}$ in $\F_q$ only. By achieving these two objectives, we get the desired projection $\pi$.

\subsubsection{Proof overview of Theorem \ref{thm: VNP-completeness of Uq}} \label{subsubsec: proof idea of VNP completeness of Uq}

We give the full proof in Section \ref{sec: proof of Thm 2}. In this theorem, we show that the family $\Ufamily:= \{\Uq\, :\, q\in \N \text{ is prime}\}$ is $\VNP$-complete. It follows from Valiant's criterion (Lemma \ref{lem: valiant criteria}) that this polynomial family is in $\VNP$. We prove that this family is $\VNP$-hard by giving a $p$-projection from the Hamiltonian Cycle polynomial family $\HCfamily$ (see Section \ref{subsubsec: HC poly family}) to $\Ufamily$, i.e., for $\HC(\vecx)$, there exists $\Uq(\vecy)$ with $q = \poly(n)$ and a projection $\pi:\vecy \to \vecx \cup \{0,1\}$ such that $\Uq(\pi(\vecy)) = \HC(\vecx)$. Every monomial of $\HC(\vecx)$ corresponds to a Hamiltonian cycle, and every monomial in $\Uq(\vecy)$ is associated with a polynomial in $\F_{q^2}[z]_{<q}$, and we want to find a way to map some polynomials in $\F_{q^2}[z]_{<q}$ to all Hamiltonian cycles in a graph with $n$ vertices. Rather than addressing the problem directly, we take an indirect but cleaner approach by passing through an auxiliary family of polynomials derived from 3-\emph{constraint satisfaction systems}.

A 3-constraint system is defined in Section \ref{subsubsec: 3-CSP polynomial}. Let $\Ccal$ be a 3-constraint system in $m$ variables. We say that $\vecb\in \{0,1\}^m$ is a satisfying assignment of $\Ccal$, denoted $\vecb\vDash \Ccal$, if $\vecb$ satisfies every constraint in $\Ccal$. Then, the 3-constraint satisfaction polynomial ($\tCSP$ polynomial) with respect to $\Ccal$, denoted $F_{\Ccal}$, is obtained by adding a monomial corresponding to every satisfying assignment of $\Ccal$. It is formally described in Definition \ref{def: 3-CSP polynomial}. Let $\tCSPfamily$ be the family of all $\tCSP$ polynomials. One can easily show that if $\tCSPfamily\leq_p \Ufamily$, then $\HCfamily\leq_p \Ufamily$ (see Lemma \ref{lem: involving family G}). So, it is sufficient to show $\tCSPfamily\leq_p \Ufamily$ to prove the $\VNP$-completeness of $\Ufamily$.

Let $F_{\Ccal}(\vecx)\in \tCSPfamily$ be a polynomial corresponding to an $m$-variate 3-constraint system $\Ccal$ containing $t$ constraints. We want to show that there exists a power of a prime $q\in \N$ and a projection $\pi:\vecy\to \vecx\cup \{0,1\}$ such that $q = \poly(m)$ and $\Uq(\pi(\vecy)) = \Fc(\vecx)$. In principle, we want $\pi$ to map a subset of $\F_{q^2}[z]_{<q}$ to all the satisfying assignments of $\Ccal$. In this pursuit, we appeal to Lemma \ref{lem: irreducible interpolation lemma} given below, which forms the core of our proof. In the lemma, we show how to construct a low-degree monic irreducible univariate polynomial over $\mathbb{F}_q$ that takes prescribed values at chosen points from $\F_q$. We give a proof of this lemma in Appendix \ref{sec: Proof of Irreducibilty Interpolation lemma}. 

We pick three classes of distinct "marked" points from the base field $\F_q$, namely \emph{constraint points $c_1,\ldots, c_t$, weight points $w_1,\ldots,w_m$}, and a \emph{normalisation point $a_0$}. Then, we invoke Lemma \ref{lem: irreducible interpolation lemma} and get coprime monic irreducible polynomials $P_1,\ldots, P_m$ by carefully prescribing the evaluations of the irreducibles at the marked points. We define $P_{\Ccal} := P_1\cdots P_m$ and observe that there is a natural bijection between Boolean assignments to the $m$ variables of $\Ccal$ and what we call \emph{normalised factorisations} $(A,B)$ of $P_{\Ccal}$, that is, factorisations $P_{\Ccal} = A\cdot B$ where $A(a_0) = B(a_0) = 1$. This bijection is determined by the bit values of an assignment. The first part of the projection $\pi$ restricts $\Uq$ to those monomials that correspond to univariates of the form $H(A + \theta B)$, where $H$ is a specifically chosen polynomial, $\theta$ is a generator of $\F_{q^2}$ over $\F_q$ and $(A,B)$ is a normalised factorization of $P_{\Ccal}$. In other words, the surviving monomials after the first part correspond to Boolean assignments to the $m$ variables. The second part of $\pi$ then crucially exploits the prescribed values of the irreducibles (particularly, at the constraint points) to further restrict $\Uq$ to those monomials that correspond to the satisfying assignments of $\Ccal$. The transition from univariate polynomials in $\F_{q^2}[z]_{<q}$ to the normalised factorisations of $P_{\Ccal}$ and the rich structure of the evaluations of the irreducibles at the marked points lie at the heart of the projection $\pi$. 

\begin{Lemma}[Interpolation of irreducibles]\label{lem: irreducible interpolation lemma}
    Let $D,L,q\in \N, D\geq 1, L\geq 2D+2$ and $q\geq D+2$ be a power of a prime number. Let $a_1, \ldots, a_D\in \F_q$ be distinct points. Then, for every $v_1,\ldots,v_D\in \F_q^*$, there exists a monic \underline{irreducible} polynomial $Q\in \F_q[z]$ such that $\deg(Q)=L$ and for every $i\in [D]$, $Q(a_i) = v_i$.  Furthermore, if $q \geq 3D$, then $Q$ can be constructed from $(a_1,v_1), \ldots, (a_D,v_D)$ using a Las Vegas algorithm with expected run-time $\poly(L,\log q)$.
\end{Lemma}
\begin{remarks}
        \item An interpolation technique like Lagrange's interpolation gives us a $Q\in \F_q[z]_{<D}$ satisfying $Q(a_i) = v_i$ for every $i\in [D]$, but it does not guarantee irreducibility of $Q$.
        \item Two main technical ingredients of the proof of this lemma are \emph{orthogonality of characters of finite groups} and a certain consequence of \emph{Weil's theorem} \cite{Weil41}, which proves the Riemann hypothesis for curves over finite fields.
        \item We give a proof of the Lemma in Appendix \ref{sec: Proof of Irreducibilty Interpolation lemma} for two reasons: First, it is central to the proof of Theorem \ref{thm: VNP-completeness of Uq}. Second, the only source of randomness in the construction of the projection $\pi$ is this lemma. The lemma also follows from Theorem 5.1 of \cite{Wan1997}.
        \item For the Las Vegas algorithm, if $L\geq 9D$ instead of $2D+2$, then $q>D+3$ suffices. 
\end{remarks}

\subsubsection{Proof overview of Theorem \ref{thm: VNP-completeness of NWq,sqrt(2)}}\label{subsubsec: proof idea of thm NWq,sqrt(2)}
Theorem \ref{thm: VNP-completeness of NWq,sqrt(2)} shows the $\VNP$-completeness of $\NW_{p, \lfloor \sqrt{p}/2 \rfloor}$ over every field, and is proved in Section \ref{sec: proof of Thm 3}. Like Theorem \ref{thm: VNP-completeness of Uq}, we show the existence of a projection $\pi : \vecy \to \vecx \uplus \{0,1\}$ such that $\NW_{p,\lfloor \sqrt{p}/2 \rfloor}(\pi(\vecy)) = F_{\Ccal}(\vecx)$ using Lemma \ref{lem: irreducible interpolation lemma}. However, there is an important difference between the proofs of Theorems \ref{thm: VNP-completeness of Uq} and \ref{thm: VNP-completeness of NWq,sqrt(2)} arising due to different index fields for $U_q$ and $\NW_{p,k}$. The index field is $\F_{q^2}$ for $\Uq$ but $\F_p$ for $\NW_{p,k}$.

The proof of Theorem \ref{thm: VNP-completeness of Uq} leverages the fact that the monomials of $\Uq$ are defined using univariates over $F_{q^2}$. In particular, any polynomial $f \in \F_{q^2}[z]$ can be written as $f = g + \theta h$, where $\{1, \theta \}$ is a basis for $\F_{q^2}$ over $\F_q$, and $g,h \in \F_q[z]$. This fact, combined with the bijection between Boolean assignments and normalised factorisation $(A,B)$ of $P_{\cC}$ and the carefully prescribed values for the irreducibles $P_1, \ldots, P_m$, is used to identify univariates that correspond to satisfying assignments of $\Ccal$.

For $\NW_{p,\lfloor \sqrt{p}/2 \rfloor}$, the monomials are defined using polynomials over $\F_p$, because of which $f$ cannot be expressed in the same way as one can do over $\F_{q^2}$. This creates a hurdle in establishing a correspondence between satisfying assignments and a subset of polynomials in $\F_p[z]$. Instead, we carefully choose an element $\eta \in \F_p$, and leverage the fact that the degree of $f$ is less than $\sqrt{p}/2$ along with Lemma \ref{lem: square-test}, stated below, to establish a correspondence between an assignment $\vecb$ and a polynomial over $\F_p[z]$ of the form $A_{\vecb} + \eta B_{\vecb}$, with $A_{\vecb}B_{\vecb} = P$ and $A_\vecb(a_0) = 1$ just as in the proof of Theorem \ref{thm: VNP-completeness of Uq}. Consequently, the projection $\pi$ defined for $\NW_{p,\lfloor \sqrt{p}/2 \rfloor}$  (see Table \ref{table: projection sqrt(p)/2}) differs from that for $U_q$ (see Table \ref{table: projection sqrt(p)}). The proof for $\NW_{p,\lfloor \sqrt{p}/2 \rfloor}$ also holds for $\NW_{p,k}$, where $k \in [p^{\epsilon}, \lfloor \sqrt{p}/2 \rfloor)$ and $\epsilon \in (0, 1/2)$ is a constant, because the conditions of Lemma \ref{lem: square-test} are satisfied for such $k$. For $k \in [\lfloor \sqrt{p}/2 \rfloor,p/3]$, we use Lemma \ref{lem: nonsquare-bound} instead to establish the correspondence. We prove Lemmas \ref{lem: square-test} and \ref{lem: nonsquare-bound} in Appendices \ref{sec: Proof of the square value lemma} and \ref{sec: Proof of non-square evaluation bound}, respectively.

\begin{Lemma}[The Square-Value Lemma \cite{Zannier98,Petersen2001}] \label{lem: square-test}
Let $p$ be an odd prime and $\Delta \in \F_p[z]$ have degree at most $d < \sqrt{p}$. If $\Delta(a)$ is zero or square  for all $a \in \F_p$, then $\Delta$ is a square in $\F_p[z]$, that is, $\Delta = h^2$ for some $h \in \F_p[z]$.
\end{Lemma}

\begin{Lemma}[Bounding square evaluations] \label{lem: nonsquare-bound}
Let $p$ be an odd prime and $\Delta \in \F_p[z]$ be a non-square polynomial of degree $d$. If $d \leq \sqrt{p}/3$, then $\Delta(a)$ is square or zero for at most $2p/3$ points $a$ in $\F_p$. 
\end{Lemma}

\subsubsection{Proof overview of Theorem \ref{thm: Zero test NW NPh}}\label{subsubsec: proof idea of thm Andreev}
Theorem \ref{thm: Zero test NW NPh} is proved in Section \ref{sec: proof of Thm 4}. We first show that Andreev's problem is equivalent to $\NWNZ$, the complement of the zero-testing problem for $\NW$, under polynomial time many-one reductions (Observation \ref{obs: NWNZ and Andreev}). Thus, showing $\NWNZ$ is $\NP$-hard shows the $\NP$-hardness of Andreev's problem. The proof of Theorem \ref{thm: VNP-completeness of NWq,sqrt(2)} yields a projection $\pi: \vecy \to \vecx \uplus \{0,1\}$ (see Table \ref{table: projection sqrt(p)/2}) which implies a bijective map from the monomials of any $\tCSP$ polynomial $F_{\Ccal}(\vecx)$ to a specific subset of the monomials of $\NW_{p,k}(\vecy)$ and can be implemented by a Las Vegas algorithm. Using $\SAT$ for the $\tCSP$ polynomial and modifying the projection $\pi$ to map all $\vecx$ variables to $1$ gives a point $\veca \in \{0,1\}^{|\vecy|}$ such that $\NW_{p,k}(\veca)$ is the number of satisfying assignments for the $\SAT$ instance. Since $\pi$ can be implemented using a Las Vegas algorithm, we get the $\NP$-completeness of Andreev's problem and the $\#\P$-completeness of the counting version of it under randomised reductions.

\subsection{Related works} \label{subsec: related works}
\subsubsection{Nisan-Wigderson polynomial family} \label{subsec: NW related works}
The Nisan-Wigderson polynomial $\NW$, inspired by the Nisan-Wigderson design \cite{NW94}, was introduced in \cite{KayalSS14} to prove lower bounds against certain depth-$4$ circuits \cite{GKKS14} that appear in known depth reduction results \cite{AgrawalV08,Koiran12,Tavenas15,GKKS16}. Since its introduction, $\NW$ and its variants have been used to prove lower bounds against depth-$3$, depth-$4$ and depth-$5$ circuits \cite{KayalLSS14,KayalS16,FournierLMS15,KS17,KS17b,FKS16,GST20}. In some cases, $\NW$ led to lower bounds not known for other families such as the permanent, the determinant and IMM \cite{KayalS16,KS17,KS17b,FKS16}. 

The authors of \cite{GuptaS19} explored certain structural and complexity aspects of $\NW$ and also gave a randomised polynomial time Equivalence Testing\footnote{Equivalence Testing (ET) for a polynomial family $\cF$ is the problem of deciding if, for a polynomial $f(\vecx)$ given as a black-box, there exists an invertible matrix $A$ such that $f(A\vecx) \in \cF$ and outputting $A$ if so.} (ET) algorithm for $\NWfamily$ in a special case; later, the work \cite{BDS24} gave a general ET algorithm for $\NWfamily$ with a randomised \emph{subexponential} running time. Among the structural properties, \cite{GuptaS19} studied the symmetries\footnote{The symmetries of a polynomial $f(\vecx)$, denoted by $\cG_f$, are the set (group) of invertible matrices $A$ such that $f(A\vecx) = f(\vecx)$. For example, the transform $A: x_1 \mapsto -x_3, x_2 \mapsto x_4, x_3 \mapsto -x_2, x_4 \mapsto x_1$ is a symmetry for the polynomial $x_1x_2 - x_3x_4$.} of $\NW$ and showed that all the symmetries are generated by permutations and scaling of variables. They also showed that $\NW$ satisfied a property called \emph{characterisation by symmetries} over $\C$ but not over $\R, \Q$ and certain finite fields. Characterisation by symmetries gave an efficient randomised circuit testing algorithm for $\NWfamily$.\footnote{In circuit testing for $\NWfamily$, we are given a circuit and have to decide if it computes a polynomial in $\NWfamily$.} An efficient circuit testing algorithm for $\NWfamily$ is nontrivial given that $\NWfamily$ is \emph{not} computable by small size circuits. The structural properties and the circuit testing algorithm were crucially used in the ET algorithm developed in \cite{GuptaS19}.

Section \ref{subsec: NW comparison} provides a comparison of $\NW$ with the permanent and the Hamiltonian cycle polynomial.

\subsubsection{Andreev's problem} \label{subsec: Andreev prob related works}
In \cite{Andreev85}, the author introduced the problem and gave an exp$(\Omega \left(\frac{q^{1/4}}{\sqrt{ \ln q}}\right))$ monotone circuit lower bound for the Boolean function corresponding to Andreev's problem with degree parameter roughly $q^{1/4}$. The lower bound was improved to exp$(\Omega \left(q^{1/2}\sqrt{\ln q}\right))$ in \cite{AB87} for degree parameter roughly $O(\sqrt{q/\ln q})$. While it is not hard to see that Andreev's problem is in $\NP$, whether it was $\NP$-complete has been a long-standing open question. The question was raised in \cite{Johnson86} and mentioned subsequently in \cite{Johnson05, BS07, Potu19, GuptaS19}. 

The author of \cite{Potu19} showed an exponential $\mathsf{AC}^0[\oplus]$ circuit lower bound for Andreev's problem; that is, any constant-depth Boolean circuit using AND, OR, NOT, and XOR ($\oplus$) gates deciding Andreev's problem has size exponential in $q$ when degree parameter is $rq$ with $0<r<1$. In the same work, the author observed that Andreev's problem is closely related to the \emph{list recovery} problem for Reed-Solomon codes. The list recovery problem for Reed-Solomon codes involves outputting, for sets $A_1, A_2 \dots A_n \subseteq \F_q$, the list of valid codewords contained in $A_1 \times A_2 \dots \times A_n$.  It is not hard to see that Andreev's problem is essentially the question of whether $A_1 \times A_2 \dots \times A_n$ contains a valid codeword. Thus, proving $\NP$-hardness of Andreev's problem essentially proves the $\NP$-hardness of the list recovery problem for Reed-Solomon codes. The parameters associated with the list recovery problem are a bound $\ell$ on the size of each $A_i$, the number of sets $n$, and a lower bound $t$ on the number of coordinates where the codeword agrees with any element in $A_1 \times A_2 \dots \times A_n$. The list recovery problem for Reed-Solomon codes has been studied in the literature for various parameter regimes, with hardness \cite{GRS00,GV05,CW07} and algorithmic results \cite{GuruswamiS99,Sudan97} known. 

\subsection{Comparing \texorpdfstring{$\NWfamily$}{the NW family} with other \texorpdfstring{$\VNP$}{VNP}-complete families} \label{subsec: NW comparison}
In this section, we compare $\NWfamily$ with the permanent and the Hamiltonian cycle polynomial families, both of which are $\VNP$-complete. Table \ref{tab:comparison} summarises the comparison. 

In \cite{Val79a}, the author showed the $\VNP$-completeness of the permanent over fields of characteristic other than $2$, and that of the Hamiltonian cycle polynomial family over \emph{all} fields. Since their introduction, both polynomials have been studied from multiple perspectives and particularly from the perspective of proving circuit lower bounds \cite{JS82,Kalorkoti85,Nisan91,MR04,Raz09,Yehudayoff19,Open26,Anth26}. As we show that the Hamiltonian cycle polynomial is a projection of $\NW$, lower bounds for $\HC$ imply those for $\NW$.  

All three polynomials have been studied from the perspective of Equivalence Testing. In \cite{Kayal12}, the author gave a randomised polynomial-time ET algorithm for the permanent. As mentioned in Section \ref{subsec: NW related works}, \cite{GuptaS19} gave a randomised polynomial-time ET algorithm for $\NWfamily$ in a special case, and \cite{BDS24} later gave a randomised sub-exponential time ET algorithm when $k = o(q)$. For the Hamiltonian cycle polynomial, \cite{Dewan26} gave a randomised polynomial-time  ET algorithm. The algorithms in \cite{Kayal12,GuptaS19,Dewan26} were developed by studying the symmetries and the Lie Algebra associated with the respective polynomials. 

Circuit testing for all three polynomials can be done efficiently. For the permanent, circuit testing follows from its characterisation by symmetries \cite{Mulmuley10} and downward self-reducibility \cite{Lipton89}.\footnote{A problem is said to be downward self-reducible if it can be solved efficiently given an oracle to solve smaller instances of the same problem. For example, the permanent is downward self-reducible because given access to an oracle which computes the permanent of an $(n-1) \times (n-1)$ matrix, we can compute the permanent of an $n \times n$ matrix by using the row expansion formula.} For $\NWfamily$, characterisation by symmetries yields a circuit testing algorithm \cite{GuptaS19}, but whether $\NWfamily$ satisfies downward self-reducibility was \emph{unknown}; in Appendix \ref{appendix: downself NW} we show the downward self-reducibility of $\NW$. In contrast, the Hamiltonian cycle polynomial is \emph{not} characterised by its symmetries over any field \cite{Dewan26}, but circuit testing for it follows from downward self-reducibility \cite{BZ08,Dewan26}. Additionally, Flip theorems were also obtained for all three polynomials using characterisation by symmetries or downward self-reducibility.\footnote{Informally, a Flip theorem for a polynomial $f$ states that if $f$ is ``hard'' then there is an ``easy'' way to witness the hardness of $f$. See \cite{MS01,grochowPhD} for an exposition on Flip theorems.} 

Zero testing for the permanent is the problem of deciding whether a given bipartite graph has no perfect matching which is in $\P$ \cite{Kuhn1955,FF56,HopcroftK73}, and very recently has been shown to be in $\mathsf{NC}$ \cite{CGGRT26}. In contrast, zero testing for the Hamiltonian cycle polynomial involves deciding if a given directed graph has no Hamiltonian cycles and is hence a co-$\NP$-complete problem under \emph{deterministic} reductions \cite{GareyJ79}. For $\NWfamily$, this work shows co-$\NP$-completeness of zero testing under \emph{randomised} Las Vegas reductions.

\begin{table} 
    \centering
    \begin{tabular}{|c|c|c|c|}
        \hline
         \textbf{\emph{Property}} & $\mathsf{HC}_n$ & $\mathsf{Permanent}$ & $\NW$ \\
         \hline
         $\VNP$-complete? & Yes & \makecell{Yes, except over \\  characteristic 2 fields} & \textbf{Yes}\\
         \hline
         Explicit basis of Lie algebra known? & Yes & Yes & Yes\\ 
         \hline
         Characterised by symmetries? & No, for $n \geq 5$ & Almost all fields  & \makecell{Yes over $\C$, \\ No over $\R$, $\Q$ \\ and some finite fields} \\ 
         \hline
         \makecell{Symmetries generated by \\ permutations and scalings?} & Yes  &  Yes & Yes  \\
         \hline
         Characterised by circuit identities? & Yes  &  Yes & Yes \\
         \hline
        Scaling symmetries continuous? 
        & \makecell{Almost all fields, \\ except for $n = 4$ \\  over $\Q,\R,\C$ } & Almost all fields & \makecell{ No over $\C$, \\ Yes over $\R$, $\Q$ \\ and some finite fields} \\
         \hline
        Downward self-reducible? & Yes & Yes & \textbf{Yes}  \\
        \hline
        Flip Theorem known? & Yes & Yes & Yes\\
         \hline
        Complexity of Equivalence Testing? & \makecell{Randomised \\ poly-time} & \makecell{Randomised \\ poly-time } & \makecell{Randomised \\ subexponential time \\ for $k = o(q)$}   \\
        \hline
        Complexity of Zero testing? & co-$\NP$-complete & $\P$ & \makecell{co-$\NP$-complete under \\  \textbf{\emph{randomised reductions}}} \\
        \hline
    \end{tabular}
    \caption{A comparison between the permanent, the Hamiltonian cycle polynomial $\mathsf{HC}_n$, and $\NW$}
    \label{tab:comparison}
\end{table}

\subsection{Discussion and open problems} \label{sec:discussion}
In this work, the $\VNP$-completeness of $\NWfamily$ is established for a varying set of parameters. Specifically, $\NW_{q^2,q}$ and $\NW_{p,k}$ are shown to be $\VNP$-complete over \emph{any} field in Theorems \ref{thm: VNP-completeness of Uq} and \ref{thm: VNP-completeness of NWq,sqrt(2)} respectively. The proofs of both theorems involve showing that $p$-projections of $\NW$ capture the polynomial family $F_{\cC}$ defined from any 3-constraint system $\cC$. Here, the $F_{\cC}$ family is itself $\VNP$-complete due to the Hamiltonian cycle polynomial being a $p$-projection of $F_{\cC}$. The Zero testing problem for $\NW_{p,k}$ is shown to be co-$\NP$-complete under randomised Las Vegas reductions by leveraging the fact that the reduction in the proof of Theorem \ref{thm: VNP-completeness of NWq,sqrt(2)} is parsimonious. As a result, we also get that Andreev's problem is $\NP$-complete under Las Vegas reductions. The following questions remain open:

\begin{enumerate}
    \item \textbf{Derandomising Lemma \ref{lem: irreducible interpolation lemma}.} The source of randomisation in all the reductions is due to the construction of the irreducible polynomial in Lemma \ref{lem: irreducible interpolation lemma}. Thus, it is natural to ask whether the lemma can be derandomised efficiently, yielding a deterministic reduction.
    \item \textbf{Efficient ET for $\NWfamily$.} The work \cite{GuptaS19} gave an efficient ET algorithm for $\NWfamily$ in a special case by analysing the symmetries and the Lie algebra of $\NW$. On the other hand, the authors of \cite{BDS24} gave a general ET algorithm for $\NWfamily$ with randomised subexponential running time based on a different technique. A natural question is whether a randomised polynomial time ET algorithm for $\NW$ exists.
\end{enumerate}
\section{Preliminaries} \label{sec: prelims}

\subsection{Notations}

For $n,m\in\N, m<n$, $[n]$ and $[m,n]$ represent the sets $\{1,2,3,\dots,n\}$ and $\{m,m+1,\ldots,n\}$, respectively. For $q\in \N$, which is a power of a prime number, $\F_q$ denotes the finite field containing $q$ elements and $\F_q^* := \F_q\setminus\{0\}$. $\F_q[z]$ denotes the ring of univariate polynomials over $\F_q$ and $\Fqzk$ is the set of polynomials in $\F_q[z]$ with degree strictly less than $k$. We use boldface letters like $\veca,\vecb$ to represent vectors and boldface letters like $\vecx, \vecy, \vecu$ to denote sets of variables. For a field $\F, \F[\vecx]$ is the ring of all polynomials in $\vecx$ variables with coefficients from $\F$. 

\subsection{Reductions}
Problem $A$ many-one reduces to problem $B$, denoted $A \leq_m B$, if there exists a polynomial time algorithm ALG such that ALG maps a YES instance of problem $A$ to a YES instance of problem $B$ and a NO instance of problem $A$ to a NO instance of problem $B$.  A \emph{Las-Vegas} reduction from $A$ to $B$ is a randomised algorithm which always maps YES instances of $A$ to those of $B$, and likewise for NO instances, and runs in \emph{expected} polynomial time. A reduction from $A$ to $B$ is said to be \emph{parsimonious} if, for any instance $I$ of $A$, the number of solutions of the instance ALG$(I)$ of $B$ is equal to that of $I$.

\subsection{P-projections and \texorpdfstring{$\VNP$}{VNP}-completeness} \label{sec:proj n comp}
An $n$-variate polynomial $f(\vecx)$ is said to be a projection of an $m$-variate polynomial $g(\vecy)$, denoted by $f \leq g$, if $f(\vecx) = g(a_1,a_2, \dots ,a_m)$, where $a_i \in \F \uplus \vecx$. A polynomial family $(f_n)$ is said to be a $p$-projection of $(g_m)$ if there exists a polynomially bounded function $q$ such that for all $n$, $f_n$ is a projection of $g_{q(n)}$. A polynomial family $(f_n)$ is said to be $\VNP$-complete if $(f_n) \in \VNP$ and every polynomial family $(g_m) \in \VNP$ is a $p$-projection of $(f_n)$. Lemma \ref{lem: valiant criteria} gives a \emph{sufficient} criterion for a family $(f_n)$ to be in $\VNP$. Refer to \cite{Val79a,Burgisser2000} for a formal definition of $\VNP$.
\begin{lemma}[Valiant's criterion \cite{Val79a,Burgisser2000}] \label{lem: valiant criteria}
Let $\phi \in \# \P/ \text{poly}$. Define the polynomial family $(f_n)_{n \in \N}$ where $f_n(\vecx) = \sum_{\vece \in \{0,1\}^{n}} c_{\vece} \prod_{i \in [n]} x_i^{e_i}$, with $c_{\vece} = \phi(\vece)$. Then, the family $(f_n)$ is in $\VNP$.
\end{lemma}

\subsection{Three important polynomial families}
Here, we define three polynomial families relevant to our work, namely the Nisan-Wigderson design family, the Hamiltonian cycle polynomial family, and the polynomial family corresponding to 3-constraint satisfaction problems.

\subsubsection{The Nisan-Wigderson polynomial family}\label{subsubsec: NW family}

\begin{definition}[Nisan-Wigderson polynomial]\label{def: NW poly}
    Let $q\in \N$ be a power of a prime number, $\vecx:= \{x_{i,j}\, :\, i,j\in \F_q\},  S\subseteq \F_q$ and $k\in \N$ such that $k\leq |S|$. Then, the Nisan-Wigderson design polynomial for the parameters $q,S,k$ is defined as follows.
    \begin{equation}\label{eq: NW{q,S,k} defn}
       \NW_{q,S,k}(\vecx):= \sum_{h\in \Fqzk} \prod_{a\in S} x_{a,h(a)}. 
    \end{equation}
Whenever $S = \F_q$, we drop $S$ from the subscript of $\NW_{q,S,k}$ and denote the polynomial as $\NW_{q,k}$. 

The family of Nisan-Wigderson design polynomials is defined as 
\[
   \NWfamily:= \{\NW_{q,S,k}\, :\, q\in \N \text{ is a power of a prime}, S\subseteq \F_q, k\in [\,|S|\,]\}.
\]
\end{definition}

By definition, $\NW_{q,S,k}$ is a homogeneous multilinear polynomial of degree $|S|$ with 0,1 coefficients. As every monomial of $\NW_{q,S,k}$ is defined by a polynomial in $\Fqzk$, it follows immediately that every pair of distinct monomials of $\NW_{q,S,k}$ can have at most $(k-1)$ common variables. This is known as the \emph{low-intersection} property of $\NWfamily$. The following fact is implied by Lemma \ref{lem: valiant criteria}. 

\begin{fact}[\cite{KayalSS14}]\label{fact: NW in VNP}
    The Nisan-Wigderson polynomial family $\NWfamily$ is in $\VNP$.
\end{fact}

\subsubsection{The Hamiltonian cycle polynomial family}\label{subsubsec: HC poly family}

\begin{definition}[Hamiltonian cycle polynomial]\label{def: Hamiltonian cycle poly}
    Let $n \in \N$. Then, the Hamiltonian cycle polynomial is defined as follows.
    \[
    \HC(\mathbf{x}) = \sum_{\sigma \text{ is an $n$-cycle}} \prod_{i \in [n]} x_{i,\sigma(i)}.\]

$\HCfamily:= \{\HC\,:\, n\in \N\}$ denotes the Hamiltonian cycle polynomial family.
\end{definition}
Intuitively, $\HC$ can be interpreted as the sum of the weighted Hamiltonian cycles in an $n$-vertex complete directed graph where every edge has weight $x_{i,j}$. The weight of a path (likewise a cycle) is the product of the weights of its edges.

\begin{lemma}[{\cite{Val79a}}]\label{lemma_HCn_VNP_Complete} 
    The Hamiltonian cycle polynomial family is \textsf{VNP-complete} over every field.
\end{lemma}

\subsubsection{The 3-CSP polynomial family}\label{subsubsec: 3-CSP polynomial}

Let $x_1,\ldots,x_m$ be Boolean variables. A \emph{3-constraint} $c$ on these variables is a pair $((i_1,\ldots,i_s), T_{c})$, where $(i_1,\ldots,i_s)\in [m]^s$ is the ordered tuple of distinct variable indices where $1\leq s\leq 3$ and $T_c \subseteq \{0,1\}^s$ is a set of \emph{allowed assignments}. A 3-constraint system $\mathcal{C}$ is a set of 3-constraints. We say that a Boolean assignment $\vecb = (b_1,\dots,b_m) \in \{0,1\}^m$ \emph{satisfies} a constraint $c = ((i_1,i_2,\dots,i_s),T_c)$ if and only if $(b_{i_1},b_{i_2},\dots,b_{i_s}) \in T_c$. Further, $\vecb$ is a satisfying assignment for a 3-constraint system $\Ccal$, denoted $b \vDash \mathcal{C}$, if and only if  $\vecb$ satisfies every constraint $c\in \Ccal$. A 3-constraint satisfaction problem (3-CSP) is an algorithmic problem that takes as input a 3-constraint system $\Ccal$ on $m$ Boolean variables and outputs a Boolean assignment $\vecb\in \{0,1\}^m$ such that $\vecb \vDash \Ccal$, if one exists.

\begin{definition}[$\tCSP$ polynomial]\label{def: 3-CSP polynomial}
    Let $m \in \N$, $\Ccal$ be a 3-constraint system in $m$ Boolean variables and $\vecx:=\{x_1,\ldots, x_m\}$. Then, the $\tCSP$ polynomial is defined as follows.
    \[
       F_{\mathcal{C}}(\mathbf{x}) = \sum_{\substack{\vecb=(b_1,\ldots, b_m) \in \{0,1\}^m,\\ \vecb \vDash \mathcal{C}}}\,\,\,\, \prod_{i \in [m]} x_i^{b_i}.
    \]
The 3-CSP polynomial family $\tCSPfamily$ is defined as
\[
    \tCSPfamily = \{\Fc(x_1,\ldots, x_m)\,:\, \Ccal \text{ is a 3-constraint system in $m$ Boolean variables}, m\in \N \}.
\]
\end{definition}

The above definition implies that the $\tCSP$ polynomial $\Fc(\vecx)$ is a multilinear polynomial with 0-1 coefficients, where every monomial corresponds to a Boolean assignment $\vecb$ that satisfies the 3-Constraint system $\Ccal$. This polynomial family will play a crucial role in arguing the $\VNP$-completeness of $\NWfamily$. By Lemma \ref{lem: valiant criteria}, $\tCSPfamily \in \VNP$.
\section{Universality of \texorpdfstring{$\Ufamily$}{the U family}} \label{sec: proof of Thm 1}

Recall the family $\NWfamily$ from Definition \ref{def: NW poly} and the family $\Ufamily$ defined in Theorem \ref{thm: universal NW family}. In this section, we show that $\NWfamily \leq_p \Ufamily$. Specifically, we prove that for a power of a prime number $q\in \N, S\subseteq \F_q$ and $k\in [\,|S|\,]$ chosen arbitrarily, there exists a projection $\pi:\vecy \to \vecx \cup \{0,1\}$ such that $\Uq(\pi(\vecy)) = \NW_{q,S,k}(\vecx)$, where $\vecy = \{y_{i,j}\, :\, i,j\in \F_{q^2}\}$ and $\vecx = \{x_{i,j}\, :\, i\in S, j\in \F_q\}$. We know that every non-zero monomial in $\Uq$ and $\NW_{q,S,k}$ has coefficient 1. Thus, we want that every monomial of $\Uq$, which corresponds to a polynomial in $\F_{q^2}[z]_{< q}$, either gets mapped to zero or to a unique monomial of $\NW_{q,S,k}$, which is associated to a polynomial in $\Fqzk$, under the projection $\pi$. In order to show this, we choose a polynomial $Q\in \F_{q^2}[z]$ of degree exactly $(q-k)$. The projection $\pi$ is designed in such a way that in $\Uq(\pi(\vecy))$, exactly the monomials corresponding to $\{Q\cdot h \, :h\, \in \F_{q}[z]_{<k}\}$ are preserved and mapped to all the monomials obtained from $\Fqzk$, which is the underlying set of univariate polynomials of $\NW_{q,S,k}(\vecx)$. This is the crux of the argument. Now, we first describe the polynomial $Q$ and then outline the projection $\pi$. 

Let $R\subseteq \F_{q^2}\setminus \F_q$ be an arbitrary set of size $q-k$. Such a set always exists because $q(q-1) \geq q - 1 \geq q - k$. Now, consider the polynomial $Q(z) := \prod_{a\in R} (z-a)$. Clearly, $Q(z)\in \F_{q^2}[z]$ and $\deg(Q) = q-k$. Further, as $R\cap \F_q = \emptyset$,  $Q(a)\neq 0$ for every $a\in \F_q$. Now, we give three projections, namely $\pi_1,\pi_2,\pi_3$, and show that their composition $\pi = \pi_3\circ \pi_2 \circ \pi_1:\vecy \to \vecx \cup \{0,1\}$ satisfies $\Uq(\pi(\vecy)) = \NW_{q,S,k}(\vecx)$. Whenever we do not define the action of a projection $\pi_\ell$ on some variable $y_{i,j}$, it means that $\pi_\ell(y_{i,j}) = y_{i,j}$. 
\begin{enumerate}
    \item Let $\pi_1:\vecy\to \vecy \cup \{0,1\}$ be defined as follows: for every $a\in R, b\in \F_{q^2}$, 
    \[
    \pi_1(y_{a,b}) = \begin{cases} 
            1 & \text{if }  b =0, \\
            0   & \text{ otherwise}  
        \end{cases}
    \]
    Now, let us see the impact of $\pi_1$ on monomials of $\Uq(\vecy)$. Let $f\in \F_{q^2}[z]_{<q}$ be arbitrary. Then, it follows from the definition of $\pi_1$ that $\pi_{1}(\prod_{a\in \F_{q^2}} y_{a,f(a)})\neq 0$ if and only if  for every $a\in R, f(a) = 0$, that is, when $Q \divs f$. As $\deg(f) < q$, $\deg\left(\frac{f}{Q}\right)<k$. This immediately implies that 
    \begin{equation}\label{eq: application of pi1}
        \Uq(\pi_1(\vecy)) = \sum_{h\in \F_{q^2}[z]_{<k}} \prod_{a\in \F_{q^2}\setminus R} y_{a, (Q\cdot h)(a)}. 
    \end{equation}
    \item Let $\pi_2:\vecy \to \vecy\cup \{0,1\}$ be defined as follows: let $a\in \F_q, b\in \F_{q^2}$.
     \[
    \pi_2(y_{a,b}) = \begin{cases} 
            y_{a, b\cdot Q(a)^{-1}} & \text{if }    b\cdot Q(a)^{-1}\in \F_q, \\
            0   & \text{ otherwise}  
        \end{cases}
    \]
     As we noted above, for every $a\in \F_q, Q(a)\in \F_{q^2}^{*}$, hence $Q(a)^{-1}\in \F_{q^2}^*$.  We know from Equation \eqref{eq: application of pi1} that a monomial of $\Uq(\pi_1(\vecy))$ looks like $m_h:= \prod_{a\in \F_{q^2\setminus R}}y_{a, (Q\cdot h)(a)}$, where $h\in \F_{q^{2}}[z]_{<k}$. Then, it follows that  $\pi_2(m_h)\neq 0$ if and only if for every $a\in \F_q, h(a) \in \F_q$. As $\deg(h)<k\leq q$, observe that this happens if and only if $h\in \Fqzk$, i.e., all coefficients of $h$ are in the base field $\F_q$. This follows immediately from Lagrange's interpolation. Observe that for every $a,a'\in \F_q$, $b, b'\in \F_{q^2}$ such that $b\cdot Q(a)^{-1}, b'\cdot Q(a')^{-1}\in \F_q$, if either $a\neq a'$ or $b\neq b'$ then $\pi_2(y_{a,b}) \neq \pi_2(y_{a',b'})$. Thus, for every pair of distinct monomials $m_h \neq m_{h'}$ of $\Uq(\pi_1(\vecy))$ such that $\pi_2(m_h), \pi_2(m_{h'})$ are non-zero, we have $\pi_2(m_h) \neq \pi_2(m_{h'})$. Hence, 
     \begin{equation}\label{eq: application of pi2}
         \Uq(\pi_2\circ \pi_1 (\vecy)) = \sum_{h\in \Fqzk} \prod_{a\in \F_q} y_{a, h(a)} \cdot \prod_{b\in \F_{q^2} \setminus (R\uplus \F_q)}y_{b, (Q\cdot h)(b)}.
     \end{equation}
     
     \item It is very clear from Equation \eqref{eq: application of pi2} that to obtain $\NW_{q,S,k}(\vecx)$ from $\Uq(\pi_2\circ \pi_1(\vecy))$, it suffices to substitute all variables of the kind $y_{c,*}$ by 1 for $c \in \F_{q^2} \setminus (R\uplus S)$. Let $\pi_3:\vecy \to \vecx \cup \{0,1\}$ be defined as follows: for every $a, b\in \F_{q^2},$
    \[
    \pi_3(y_{a,b}) = \begin{cases} 
            x_{a, b} & \text{if }    a \in S, b \in \F_q \\
            1  & \text{otherwise } \\ 
        \end{cases}
    \] 
    Then, it follows from Equation \eqref{eq: application of pi2} that
     \[
        \Uq(\pi_3\circ \pi_2\circ \pi_1(\vecy)) = \sum_{h\in \Fqzk} \prod_{a\in S} x_{a,h(a)} = \NW_{q,S,k}(\vecx).
     \]
\end{enumerate}
This completes the proof of Theorem \ref{thm: universal NW family}.

\section{\texorpdfstring{$\VNP$}{VNP}-completeness of \texorpdfstring{$\{\Uq\}_{q \text{ prime}}$}{U}}\label{sec: proof of Thm 2}

Recall that $\Uq(\vecy) = \NW_{q^2,q}(\vecy)$. For this section, let $\Ufamily:= \{\Uq(\vecy) \,:\, q \in \N \text{ a prime}\}$. It follows from Lemma \ref{lem: valiant criteria} that $\Ufamily$ is in $\VNP$. Thus, we only have to prove that $\Ufamily$ is $\VNP$-hard. In this regard, we show that the family of Hamiltonian Cycle polynomials $\HCfamily$ (Definition \ref{def: Hamiltonian cycle poly}) is a $p$-projection of $\Ufamily$. As $\HCfamily$ is $\VNP$-complete (Lemma \ref{lemma_HCn_VNP_Complete}), it follows immediately that $\Ufamily$ is $\VNP$-hard. In this process, a crucial intermediate step is done using the $\tCSPfamily$ family (Definition \ref{def: 3-CSP polynomial}). In particular, we prove in Section \ref{subsec: role of 3-CSP in VNP completeness of NW} that if $\tCSPfamily\leq_p \Ufamily$ then $\HCfamily\leq_p \Ufamily$. This allows us to establish the \(\VNP\)-hardness of \(\Ufamily\) by shifting the focus from \(\HCfamily\) to \(\tCSPfamily\).

\subsection{\texorpdfstring{$\VNP$}{VNP}-hardness of \texorpdfstring{$\Ufamily$}{U} via \texorpdfstring{$\tCSPfamily$}{3-CSP}}\label{subsec: role of 3-CSP in VNP completeness of NW}

We first establish a general result in the following lemma. Subsequently, throughout the remainder of Section \ref{sec: proof of Thm 2}, we show that the polynomial family \(\Gfamily\) can be instantiated as \(\Ufamily\) in the lemma.

\begin{lemma}\label{lem: involving family G}
  Let $\K$ be an arbitrary field. Let $\Gfamily$ be a polynomial family such that $\tCSPfamily \leq_p \Gfamily$ over the coefficient field $\K$. Then, $\HCfamily \leq_p \Gfamily$ over $\K$.
\end{lemma}
\begin{proof}
     Recall from Definition \ref{def: Hamiltonian cycle poly} that the Hamiltonian Cycle polynomial in $n^2$ variables is the sum of monomials, where every monomial corresponds to a unique Hamiltonian cycle (or an $n$-cycle) in the underlying graph. Let $\mathcal{A}$ be a polynomial-time algorithm that takes the adjacency matrix $B_G = (b_{i,j})_{i,j\in [n]}$ of a digraph $G$ with $n$ vertices as input and outputs $1$ if $G$ is a single directed $n$-cycle, otherwise outputs $0$. Then, by the Cook-Levin theorem \cite{Cook71,Levin73}, there exists a polynomial time constructible fan-in 2 Boolean circuit $\mathtt{C}$ with input variables $\{x_{i,j}\,:\, i,j\in [n]\}$ such that $\mathtt{C}(b_{1,1},\ldots,b_{n,n}) = 1$ if and only if $G$ is an $n$-cycle. For every non-input gate $w$ in $\mathtt{C}$, we introduce an auxiliary variable $u_{w}$ and associate a natural $3$-constraint $c_{w}$ with $w$ depending upon the operation labelling $w$. For example, if $w$ computes $w_1 \land w_2$ then $c_w = ((w_1,w_2,w), T_{c_w})$ where $T_{c_w} = \{(0,0,0), (0,1,0), (1,0,0), (1,1,1)\}$. Define $\Ccal$ to be the 3-constraint system containing all of these constraints along with the constraint $(u_{out}, \{1\})$ corresponding to the output gate of $\mathtt{C}$. 

      Let $\vecu = \{u_1,\ldots,u_r\}$ and $t$ be the number of constraints in $\mathcal{C}$. Let $m = |\vecx|+|\vecu| = n^2+r$. As size$(\mathtt{C}) = \poly(n)$ \footnote{We define the size of $\mathtt{C}$ to be the number of gates in it.}, we get that the three quantities $r,t$ and $m$ are polynomial in $n$. Note that the moment we substitute $\vecx$ variables with an assignment $\vecb\in \{0,1\}^{|\vecx|}$ in $\mathtt{C}$, the values of all the auxiliary variables $\vecu$ get fixed immediately. Hence, it follows from the construction of $\mathtt{C}$ that $(\vecb,\vece)\in \{0,1\}^{m}$ is a satisfying assignment of the 3-constraint system $\Ccal$ if and only if $(b_{i,j})_{i,j\in [n]}$ is the adjacency matrix of an $n$-cycle and $\vece$ records the gate values on input $\vecb$, where $\vecb = (b_{1,1},\ldots, b_{n,n})\in \{0,1\}^{n^2}$. We know from Definition \ref{def: 3-CSP polynomial} that the $\tCSP$ polynomial $F_\Ccal$ corresponding to $\Ccal$ looks as
      \[
         F_{\Ccal}(\vecx, \vecu) = \sum_{\substack{(\vecb,\vece) \in \{0,1\}^{m},\\ (\vecb,\vece)\vDash \Ccal}} \prod_{i,j\in [n]} x_{i,j}^{b_{i,j}} \cdot \prod_{k\in [r]} u_k^{e_k},
      \]
    where $\vecb = (b_{1,1},\ldots, b_{n,n})$ and $\vece = (e_1,\ldots, e_r)$. Then, as discussed above, since every choice of $\vecb\in \{0,1\}^{n^2}$ fixes $\vece$, it follows that 
    \[
        F_{\Ccal}(\vecx, \vecu) = \sum_{\substack{(b_{i,j})_{i,j\in [n]} \in \{0,1\}^{n^2},\\ (b_{i,j})_{i,j\in [n]} \text{ is the adjacency matrix of an $n$-cycle}}} \prod_{i,j\in [n]} x_{i,j}^{b_{i,j}}\cdot \prod_{k\in [r]} u_k^{e_k},
    \]
    where $(e_1,\ldots, e_r)$ gets uniquely fixed for every $(b_{i,j})_{i,j\in [n]}\in \{0,1\}^{n^2}$ depending on the structure of $\mathtt{C}$. Let $\sigma: \vecx\cup \vecu \to \vecx \cup \{1\}$ be the projection defined such that for every $u_i\in \vecu, \sigma(u_i) = 1$ and for every $x_{i,j}\in \vecx, \sigma(x_{i,j}) = x_{i,j}$. Then, Definition \ref{def: Hamiltonian cycle poly} implies
    \[
        F_{\Ccal}(\sigma(\vecx, \vecu)) = \sum_{\substack{(b_{i,j})_{i,j\in [n]} \in \{0,1\}^{n^2},\\ (b_{i,j})_{i,j\in [n]} \text{ is the adjacency matrix of an $n$-cycle}}} \prod_{i,j\in [n]} x_{i,j}^{b_{i,j}} = \HC(\vecx).
    \]
     It is given that $\tCSPfamily \leq_p \Gfamily$ over $\K$. Then, there exists a polynomial $G_{\ell}(\vecy)\in \Gfamily$ with $\ell= \poly(|\vecx|, |\vecu|) = \poly(n)$ and projection $\pi:\vecy\to \vecx \cup \vecu \cup \K$ such that $\mathsf{G}_{\ell}(\pi(\vecy)) = \Fc(\vecx, \vecu)$. Finally, the above equation implies that $\mathsf{G}_{\ell}(\sigma \circ \pi(\vecy)) = \HC(\vecx)$. As $\sigma \circ \pi$ is a $p$-projection, we get that $\HCfamily\leq_p \Gfamily$ over $\K$.
\end{proof}

\begin{corollary}\label{cor: 3CSP p-proj of NW implies NW is VNP-hard}
    Let $\K$ be an arbitrary field. If $\tCSPfamily \leq_p \Ufamily$ over $\K$, then $\HCfamily\leq_p \Ufamily$ over $\K$.
\end{corollary}

Corollary \ref{cor: 3CSP p-proj of NW implies NW is VNP-hard} implies that in order to show that $\Ufamily$ is $\VNP$-hard, it suffices to prove that $\tCSPfamily$ is a $p$-projection of $\Ufamily$. The rest of Section \ref{sec: proof of Thm 2} is devoted to proving the following result.

\begin{lemma}\label{lem: 3-CSP is a p-proj of U}
    Over every coefficient field $\K, \tCSPfamily \leq_p \Ufamily$.
\end{lemma}

We prove this lemma in Section \ref{subsec: proof of Lemma 3-CSP is a proj of U}. Now, assuming this lemma, let us complete the proof of Theorem \ref{thm: VNP-completeness of Uq}.\\

\noindent \textbf{Proof of Theorem \ref{thm: VNP-completeness of Uq}}. Lemma \ref{lem: 3-CSP is a p-proj of U} implies that $\tCSPfamily \leq_p \Ufamily$. Now, Corollary \ref{cor: 3CSP p-proj of NW implies NW is VNP-hard} implies that $\HCfamily\leq_p \Ufamily$. Since $\HCfamily$ is $\VNP$-complete over every coefficient field $\K$ \cite{Val79a}, we get that $\Ufamily$ is also $\VNP$-complete over $\K$.\qed

\subsection{Setup for proving Lemma \ref{lem: 3-CSP is a p-proj of U}}\label{subsec: setup for p-prof from Uq to 3-CSP poly}

In this section, we present all the ingredients needed for proving Lemma \ref{lem: 3-CSP is a p-proj of U}, which we prove in the subsequent section. We want to come up with a scheme that helps us map every monomial of $\Uq(\vecy)$ to either a monomial of $\Fc(\vecx)$ where $\Ccal$ is a 3-constraint system, or to zero. We develop the required machinery here. This section hinges on Lemma \ref{lem: irreducible interpolation lemma}. \\

\noindent \textbf{Important notations for rest of Section \ref{sec: proof of Thm 2}}. Let $\Ccal$ be a 3-constraint system on $m$ variables with $t$ constraints. We choose $m+t+1$ distinct points $a_0, w_1,\ldots, w_m, c_1,\ldots,c_t \in \F_q$ arbitrarily. We call these $m+t+1$ field elements \emph{marked points}. Further, we name $a_0$ as the \emph{normalisation point}, $w_1,\ldots, w_m$ as \emph{weight points}, and $c_1,\ldots,c_t$ as \emph{constraint points} as each of $c_1,\ldots,c_t$ will uniquely correspond to a 3-constraint in $\Ccal$. We define some important parameters here, which will also be used in Section \ref{subsec: proof of Lemma 3-CSP is a proj of U}. We define $D := m+t+1$, i.e., the number of marked points; $L := 2D+2$, which is the degree of the irreducible polynomial $Q$ in Lemma \ref{lem: irreducible interpolation lemma}; and $N:=m L$. We assume the field size $q > 8$ and $q \geq D+2$ (greater than or equal to $3D$ if we want the projection to be uniform).

\subsubsection{Irreducible polynomials from a 3-constraint system}\label{subsubsec: obtaining irreducible polys from constraint system}

In this section, we lay the foundation for establishing a correspondence between monomials of $\Fc(\vecx)$ and $\Uq(\vecy)$. Let $g$ be an arbitrarily fixed generator of $\F_q^*$ (see Fact \ref{fact: Fq* is cyclic}), where $\F_q$ is the base field and $\F_{q^2}$ is the extension field underlying the univariate polynomials used to define the monomials of $\Uq(\vecy)$. Using Lemma \ref{lem: irreducible interpolation lemma}, we get $m$ irreducible polynomials $P_1,\ldots, P_m\in \F_q[z]$, each of degree $L = 2D + 2$, where $D$ is the number of marked points, by prescribing their values at every marked point as follows.
\begin{enumerate}
    \item \textbf{Prescription on the normalisation point}. For every $i\in [m], P_i(a_0) = 1$.
    \item  \textbf{Prescription on $m$ weight points}. For every $i,j\in [m], P_i(w_j) = g$ if $i = j$, otherwise $P_i(w_j) = 1$.
    \item  \textbf{Prescription on $t$ constraint points}. Let $c\in \{c_1,\ldots, c_t\}$ be an arbitrary constraint point associated with the 3-constraint $((i_1,\ldots,i_s), T)$ in $\Ccal$ for $s\leq 3$. Then, for every $j\in [s], P_{i_j}(c) = g^{2^{j-1}}$ and for every $\ell \in [m]\setminus \{i_1,\ldots, i_s\}, P_{\ell}(c) = 1$.
\end{enumerate}

Note that the prescription on weight points $w_1,\ldots, w_m$ implies that the irreducible polynomials $P_1,\ldots, P_m$ obtained above by invoking Lemma \ref{lem: irreducible interpolation lemma} are pairwise distinct. Further, we define
\[
   P_{\Ccal}(z):= P_1\cdots P_m.
\]

Whenever the 3-constraint system $\Ccal$ is clear from the context, we will drop it from the subscript of $P_{\Ccal}$. The observation below follows from the prescription of $P_i$'s on weight points.

\begin{observation}\label{obs: Ab(wi)}
    Let $\vecb = (b_1,\ldots, b_m)\in \{0,1\}^m$ be arbitrary and $A_{\vecb}:= \prod_{i\in [m], b_i = 1} P_i$. For every $i\in [m], $ if $b_i=1$, then $A_{\vecb}(w_i) = g$, otherwise $A_{\vecb}(w_i) = 1$.
\end{observation}

As $\deg(P_i) = L$ for every $i\in [m]$, $\deg(P) = m\cdot L = N$. As $P_i$'s are pairwise distinct polynomials, clearly $P$ is square-free. This polynomial $P$ will play a crucial role in subsequent sections.

\subsubsection{Connecting assignments with factorisations of $P$} \label{subsubsec: assignments and factorisations bijection}
In this section, we show that there is a bijection between $\{0,1\}^m$ and the set of all \emph{normalised factorisations} $S$ of $P$, defined in Claim \ref{clm: bijection bw {0,1}m and AB = P s.t. A(a0) = 1}. We refine it further in the next section.

\begin{claim}\label{clm: bijection bw {0,1}m and AB = P s.t. A(a0) = 1}
    Let $P = P_1\cdots P_m$ be the polynomial defined in Section \ref{subsubsec: obtaining irreducible polys from constraint system}. Let $S:= \{(A,B)\in \F_q[z]\times \F_q[z]\,:\, AB = P, A(a_0) = 1\}$. Then, there exists a bijective function 
    \begin{align*}
     \phi:\;\{0,1\}^m \quad&\to \quad S\\
           \phi(\vecb) \quad&=\quad  (A_{\vecb}, B_{\vecb})
    \end{align*}
    where $\vecb = (b_1,\ldots, b_m)$, $A_{\vecb} := \prod_{i\in [m], b_i = 1} P_i$ and $B_{\vecb}:= \prod_{i\in [m], b_i = 0} P_{i}$.
\end{claim}
\begin{proof}
     Observe that $\phi$ is well-defined as for every $i\in [m]$, $P_i(a_0) = 1$. Now, we argue that $\phi$ is bijective. Observe that injectivity follows immediately from the definition of $\phi$. Now, let $(A,B)\in S$ be arbitrary. Then, $AB = P$ and $A(a_0) = 1$. As $\F_q[z]$ is a unique factorisation domain, there exists a subset $I\subseteq [m]$ such that 
    \[
        A = \alpha \cdot \prod_{i\in I} P_i \qquad \text{ and } \qquad B = \alpha^{-1} \cdot \prod_{i\in [m]\setminus I} P_i,
    \]
    for some $\alpha \in \F_q^*$. Further, we know that $A(a_0) = 1$. As $P_i(a_0) = 1$ for every $i\in [m]$, we get from the definition of $A$ given above that $\alpha = 1$. This implies that $A = A_{\vecb}$ and $B = B_{\vecb}$ for some $\vecb\in \{0,1\}^m$, where $A_{\vecb}$ and $B_{\vecb}$ are defined above. Hence, $\phi$ is surjective.
\end{proof}

\subsubsection{Connecting satisfying assignments with allowed lists} \label{subsubsec: sat assignments and allowed list bijection}
Recall from Definition \ref{def: 3-CSP polynomial} that there is a bijection between the satisfying assignments of $\Ccal$ and the non-zero monomials of $\Fc(\vecx)$. In the previous section, we gave a bijective function from $\{0,1\}^m$ to the set of normalised factorisations of $P$. We now strengthen this result here so that we get a bijection between the \emph{satisfying} assignments of $\Ccal$ and some \emph{suitable} normalised factorisations of $P$. 

Let $\vecb = (b_1,\ldots, b_m)\in \{0,1\}^m$, $A_{\vecb} = \prod_{i\in [m], b_i = 1} P_i$ and $B_{\vecb} = \prod_{i\in [m], b_i = 0} P_i$. Let $c \in \{c_1,\ldots,c_t\}$ be a constraint point associated with a 3-constraint $((i_1,\ldots,i_s), T_c)$, where $s\in [3]$. For the ordered tuple of indices $(i_1,\ldots, i_s)$, we define
\begin{equation}\label{eq: definition of ec}
    e_c:= \sum_{j\in [s]} 2^{j-1} b_{i_j}.
\end{equation}
Note that $e_c\in [0,7]$. Also note that as $q>8$, $g^{e_c}$ uniquely defines the tuple $(b_{i_1},\ldots, b_{i_s})$. The following observation will be useful later.

\begin{observation}\label{obs: values of Ab(c), P(c) and Bb(c)}
    Let $c\in \{c_1,\ldots,c_t\}$ be a constraint point associated with the 3-constraint $((i_1,\ldots, i_s), T_c)\in \Ccal$ where $s\in [3]$, $e_c$ be as defined in Equation \eqref{eq: definition of ec}, $\vecb = (b_1,\ldots, b_m)\in \{0,1\}^m$, $A_{\vecb} = \prod_{i\in [m], b_i = 1} P_i$ and $B_{\vecb} = \prod_{i\in [m], b_i = 0} P_i$. Then, $P(c) = g^{2^s-1}, A_{\vecb}(c) = g^{e_c}$ and $B_{\vecb}(c) = g^{2^s-1-e_c}$. 
\end{observation}
\begin{proof}
    We know that $P = A_{\vecb} B_{\vecb}$. Recall that for $j\in [s]$, $P_{i_j}(c) = g^{2^{j-1}}$ and for every $l\in [m] \setminus \{i_1,\ldots, i_s\}$, $P_l(c) = 1$. This immediately implies that
    \[
      A_{\vecb}(c) = \prod_{j\in [s], b_{i_j} = 1} P_{i_j}(c) = \prod_{j\in [s]} g^{2^{j-1}\cdot b_{i_j}} = g^{e_c}.
    \]
    Since $P = P_1\cdots P_m$, it follows that $P(c) = g^{1+2+\cdots+2^{s-1}} = g^{2^s-1}$, where $s\leq 3$. As $P = A_{\vecb} B_{\vecb}$, we have $B_{\vecb}(c) = g^{2^s-1-e_c}$. 
\end{proof}

\begin{definition}[Set of allowed values]\label{def: set Sc}
     Let $c\in \{c_1,\ldots,c_t\}$ be a constraint point associated with a 3-constraint $((i_1,\ldots, i_s), T_c)$ where $s\in [3]$ and $T_c\subseteq \{0,1\}^s$. Then, the set $S_c$ defined as follows is called the set of allowed values for $c$.
     \[
        S_{c} = \{ g^{d_1+2d_2+\cdots+ 2^{s-1}d_{s}}\,:\, (d_1,\ldots, d_s)\in T_c\}.
     \]
\end{definition}

As $s\leq 3$, $|S_c| \leq 8$. Note that given a 3-constraint system $\Ccal$, we can construct the set $\{S_c\,:\, c\in \Ccal\}$ from $\Ccal$ in $\poly(q)$ time, as we can compute a generator of $\F_q^*$ efficiently by checking all elements of $\F_q^*$ by brute force.  The following observation connects satisfying assignments of a 3-constraint system $\Ccal$ and the set of allowed values for every constraint in $\Ccal$. It plays a crucial role in the $p$-projection from $\Ufamily$ to $\HCfamily$ given in the next section.

\begin{observation}\label{obs: b in C iff A(c) in Sc}
    Let $\vecb = (b_1,\ldots, b_m)$ and $\Ccal$ be a 3-constraint system with $t$ constraints in $m$ variables. Then, $\vecb\vDash \Ccal$ if and only if for every constraint point $c\in \{c_1,\ldots,c_t\}$, $ A_{\vecb}(c)\in S_c$, where $A_{\vecb} = \prod_{i\in [m], b_i =1} P_i$.
    
\end{observation}
\begin{proof}
    As shown in Observation \ref{obs: values of Ab(c), P(c) and Bb(c)}, for every constraint point $c\in \{c_1,\ldots,c_t\}$ associated with a 3-constraint $((i_1,\ldots, i_s), T_c)$ and for every assignment $\vecb\in \{0,1\}^m$, $A_{\vecb}(c) = g^{b_{i_1}+ 2b_{i_2}+\cdots+2^{s-1}b_{i_s}}$. Recall that $\vecb\vDash \Ccal$ if and only if for every constraint point $c\in \{c_1,\ldots, c_t\}$ associated with the 3-constraint $((i_1,\ldots,i_s), T_c)$, $(b_{i_1}$, $\ldots, b_{i_s})\in T_c$, which by the definition of $S_c$, happens if and only if $A_{\vecb}(c)\in S_c$. 
\end{proof}

\subsection{Proof of Lemma \ref{lem: 3-CSP is a p-proj of U}}\label{subsec: proof of Lemma 3-CSP is a proj of U}

Now, we will use the machinery developed so far to show that $\tCSPfamily$ is a $p$-projection of $\Ufamily$. Let $\Ccal$ be a 3-constraint system on $m$ variables with $t$ constraints. We recall the parameters defined in Section \ref{subsec: setup for p-prof from Uq to 3-CSP poly}. We have $D:= m+t+1,$ $L:= 2D+2,$ $N := mL,$ $k := N+1$, and $q>\max\{8, D+2, 2N\}$. Also, recall from Section \ref{subsubsec: 3-CSP polynomial} that the polynomial corresponding to $\Ccal$ is 
\[
    \Fc(\vecx)  = \sum_{\substack{\vecb \in \{0,1\}^m\\ \vecb \vDash \Ccal}} \prod_{i\in [m]} x_i^{b_i},
\]
where $\vecb = (b_1,\ldots, b_m)$, and the polynomial $\Uq(\vecy)$ is 
\[
    \Uq(\vecy) = \NW_{q^2,q}(\vecy) = \sum_{f\in \F_{q^2}[z]_{<q}} \prod_{a\in \F_{q^2}} y_{a,f(a)}.
\]

\noindent \textbf{Main idea behind the $p$-projection}. The monomials in $\Uq(\vecy)$ correspond to univariate polynomials of degree less than $q$ over the finite field $\F_{q^2}$. On the other hand, monomials in $\Fc(\vecx)$ are obtained from all satisfying assignments of $\Ccal$. In order to give a $p$-projection from $\Ufamily$ to $\tCSPfamily$, conceptually, we want to map polynomials in $\F_{q^2}[z]_{<q}$ to Boolean assignments that satisfy all 3-constraints in $\Ccal$. At a high level, we start by focusing on monomials of $\Uq(\vecy)$ obtained by polynomials which are multiples of a specific degree $(q-k)$ polynomial $H\in \F_{q^2}[z]$ where $k = N+1$ and map other monomials to zero. After this, any surviving arbitrary monomial of $\Uq(\vecy)$ corresponds to a polynomial $H\cdot h \in \F_{q^2}[z]_{<q}$. We know that $\deg(H) = q - k$, which implies $h\in \F_{q^2}[z]_{<k}$. As $\F_{q^2}$ is an $\F_q$ vector space of dimension 2, there exists an element $\theta\in \F_{q^2}\setminus \F_q$ such that $\{1,\theta\}$ forms an $\F_q$-basis of $\F_{q^2}$. We arbitrarily fix one such $\theta$. As $h\in \F_{q^2}[z]_{<k}$, it can be written as $h(z) = A(z) + \theta B(z)$, where $A(z), B(z)\in \F_{q}[z]_{<k}$. We arbitrarily pick $m+t+1$ "marked" points from $\F_q$ comprising one normalisation point $a_0$, $m$ weight points $w_1,\ldots, w_m$, and $t$ constraint points $c_1,\ldots, c_t$. We only preserve monomials where $A(z)B(z) = P_{\Ccal}(z)$ and $A(a_0) = 1$, as defined in Section \ref{subsubsec: obtaining irreducible polys from constraint system}. Then, using the prescriptions on these $m+t+1$ marked points as given in Section \ref{subsubsec: obtaining irreducible polys from constraint system}, we have that $P$ \footnote{As $\Ccal$ is clear from the context, we drop the subscript of $P_{\Ccal}$.}  splits into irreducible polynomials $P_1,\ldots, P_m$. Once we have this, we associate a Boolean assignment with this factorisation using Claim \ref{clm: bijection bw {0,1}m and AB = P s.t. A(a0) = 1}. Then, we check if $A(c) \in S_c$ for every constraint point $c\in \{c_1,\ldots, c_t\}$. If so, we preserve the monomial associated with $H\cdot h$, as we know from Observation \ref{obs: b in C iff A(c) in Sc} that this monomial corresponds to a satisfying assignment of $\Ccal$, otherwise we map it to zero.\\

Now we present the required projection and formally prove the results. Let $q$ be a prime number satisfying $q>\max\{2N, D+2, 8\}$. Bertrand's postulate \cite{bertrand1845} guarantees a prime $q$ such that $2N < q < 4N$. We can naively test all numbers in the range for primality. This whole process can be done in poly$(N)$ time. We now present the required projection $\pi: \vecy \to \vecx \cup \{0,1\}$ satisfying $\Uq(\pi(\vecy)) = \Fc(\vecx)$, where $\vecy = \{y_{a,b}\,:\, a,b\in \F_{q^2}\}$ and $\vecx = \{x_1,\ldots, x_m\}$. This projection is presented in four steps (Steps A to D), including six parts (Parts 1 to 6). In any part, whenever we do not specify the action of a projection on a variable, it means that variable is mapped to itself. \\

\noindent \textbf{Step A: Factorising out extra degree}. 

\underline{Part 1}. Let $R\subseteq \F_{q^2}\setminus \F_q$ be an arbitrary set of size $q-k$, where $k = N+1$. Since $q^2-q \geq q-k$, such a set always exists. Define 
\[
    H(z) = \prod_{a\in R} (z - a).
\]
Clearly, $\deg(H) = q-k$. Let $\pi_1:\vecy \to \vecy \cup \{0,1\}$ be defined as follows: for every $a\in R, b\in \F_{q^2}$,
\[
    \pi_1(y_{a,b}) := \begin{cases} 
            1 & \text{if }    b=0, \\
            0   & \text{ otherwise}  
        \end{cases}
 \]

It follows from the argument at the beginning of Theorem \ref{thm: universal NW family} that 
\[
    \Uq(\pi_1(\vecy)) = \sum_{h\in \F_{q^2}[z]_{\leq N}} \prod_{a\in \F_{q^2}\setminus R} y_{a, (H\cdot h)(a)}, 
\]
where $N = k-1$. Let $\theta\in \F_{q^2}\setminus \F_q$ be such that $\{1,\theta\}$ is a basis of $\F_{q^2}$, when viewed as a 2-dimensional vector space over $\F_q$. Then, $\F_{q^2} = \F_q(\theta)$ \footnote{By definition, $\F_q(\theta)$ is the \emph{smallest} extension field of $\F_q$ containing $\theta$.}. Let $h\in \F_{q^2}[z]_{\leq N}$ be an arbitrary polynomial. Then, there exist $A,B\in \F_q[z]_{\leq N}$ such that $h(z) = A(z) + \theta B(z)$. Thus, the above equation can be rewritten as 
\[
    \Uq(\pi_1(\vecy)) = \sum_{A,B\in \F_{q}[z]_{\leq N}} \prod_{a\in \F_{q^2}\setminus R} y_{a, (H\cdot (A+\theta B))(a)}.
\]

\noindent \textbf{Step B: Retaining exactly those monomials that correspond to Boolean assignments}


\underline{Part 2}.  Let $P_1,\ldots, P_m$ be irreducible polynomials obtained by invoking Lemma \ref{lem: irreducible interpolation lemma} on the prescriptions given on the $m+t+1$ marked points $a_0, w_1,\ldots, w_m, c_1,\ldots, c_t\in \F_q$ for the 3-constraint system $\Ccal$, as mentioned in Section \ref{subsubsec: obtaining irreducible polys from constraint system}. Let $P := P_1\cdots P_m$. As $a\in \F_q$ and $R\cap \F_q = \emptyset$, by definition of $H(z)$, we have $H(a)\neq 0$. Define $\pi_2:\vecy\to \vecy\cup \{0, 1\}$ as follows: for every $a\in \F_q$ and $b\in \F_{q^2}$ such that $\frac{b}{H(a)} = u_b + \theta v_b$, where $u_b,v_b\in \F_q$, 

 \[
    \pi_2(y_{a,b}) := \begin{cases} 
            0 & \text{if }    u_b \cdot v_b \neq  P(a), \\
            y_{a,b}   & \text{ otherwise}
        \end{cases}
 \]

The following observation characterises the surviving monomials in $\Uq(\pi_2\circ \pi_1(\vecy))$.

\begin{observation}
    Let $A,B\in \F_q[z]_{\leq N}$ and $p_{A,B}:= \prod_{a\in \F_{q^2}\setminus R} y_{a, (H\cdot (A+\theta B))(a)}$. Then, $\pi_2(p_{A,B})\neq 0$ if and only if $A(z) \cdot B(z) = P(z)$.
\end{observation}
\begin{proof}
    Suppose $\pi_2(p_{A,B})\neq 0$. Then, by the definition of $\pi_2$, $(A\cdot B)(a) = P(a)$ for every $a\in \F_q$. Consider the polynomial $A(z)B(z) - P(z) \in \F_q[z]$, which is of degree at most $2N$. As $q>2N$ and $A(a)B(a)-P(a) = 0$ for every $a\in \F_q$, we get that $A(z)B(z) = P(z)$. Conversely, let $A,B\in \F_q[z]_{\leq N}$ such that $A(z)B(z) = P(z)$. Then, for every $a\in \F_q,$ as $H(a)\neq 0$, clearly $\pi_2(p_{A,B})\neq 0$.
\end{proof}

This observation implies the following impact on $\Uq(\vecy)$.
\begin{equation}\label{eq: Uq(pi2 pi 1 (y))}
    \Uq(\pi_2\circ \pi_1(\vecy)) = \sum_{\substack{A,B\in \F_{q}[z]_{\leq N},\\ AB = P}} \prod_{a\in \F_{q^2}\setminus R} y_{a, (H\cdot (A+\theta B))(a)}.
\end{equation}

\noindent \textbf{Remark}. In subsequent parts, after this part, the projections are applied only to the surviving variables.\\


\underline{Part 3}.  The projection in this part acts on variables of the kind $y_{a_0,*}$, where $a_0\in \F_q$ is the normalisation point chosen earlier. We define $\pi_3: \vecy \to \vecy \cup \{0,1\}$ as follows: for every $b\in \F_{q^2}$ such that $\frac{b}{H(a_0)} = u_b + \theta v_b$ for some $u_b, v_b \in \F_q$,
\[
    \pi_3(y_{a_0,b}) := \begin{cases} 
            1 & \text{if }    u_b = 1, \\
            0   & \text{ otherwise}  
        \end{cases}
\]
Recall from Equation \eqref{eq: Uq(pi2 pi 1 (y))} that a monomial of $\Uq(\pi_2\circ \pi_1(\vecy))$ corresponds to some $(A,B)\in (\F_{q}[z]_{\leq N})^{2}$ such that $AB = P$ and has the form $\left(\prod_{a\in \F_{q^2}\setminus R} y_{a, (H\cdot (A+\theta B))(a)}\right)$. Then, it follows from the definition of $\pi_3$ that this monomial survives in $\Uq(\pi_3\circ \cdots\circ  \pi_1 (\vecy))$ if and only if $A(a_0) = 1$. Further, as $AB = P$, and as noted in Section \ref{subsubsec: obtaining irreducible polys from constraint system}, $P(a_0) = 1$, we get that $B(a_0) = 1$. Thus, as $b/H(a_0) = u_b + \theta v_b$ and $u_b =1$, we get $v_b = 1$. Then, we get the following.


\begin{equation}\label{eq: Uq(pi3 ... pi1 (y)) initial}
    \Uq(\pi_3\circ \cdots \circ \pi_1(\vecy)) = \sum_{\substack{A,B\in \F_{q}[z]_{\leq N},\\ AB = P, A(a_0)=1}} \left(\prod_{a\in \F_{q^2}\setminus (R\uplus \{a_0\})} y_{a, (H\cdot (A+\theta B))(a)}\right).
\end{equation}

This equation implies that every non-zero monomial of $\Uq(\pi_3\circ \cdots \circ \pi_1 (\vecy))$ is identified with a factorisation $AB = P$ where $A(a_0) = 1$. Let us take the monomial $p_{A,B}$ of $\Uq(\pi_3\circ \cdots \circ \pi_1 (\vecy))$ corresponding to $A,B$. Now, it follows from Claim \ref{clm: bijection bw {0,1}m and AB = P s.t. A(a0) = 1} and Equation \eqref{eq: Uq(pi3 ... pi1 (y)) initial} that we can associate $p_{A,B}$ with a Boolean assignment $\vecb = (b_1,\ldots, b_m)\in \{0,1\}^m$ such that $A = \prod_{i\in [m], b_i =1} P_i$ and $B = \prod_{i\in [m], b_i=0} P_i$, where $P_1,\ldots, P_m$ are irreducible polynomials corresponding to $\Ccal$, as mentioned in Section \ref{subsubsec: obtaining irreducible polys from constraint system}. Thus, there is a one-to-one correspondence between the non-zero monomials of $\Uq(\pi_3\circ \cdots \circ \pi_1(\vecy))$ and the set $\{0,1\}^m$. For an assignment $\vecb = (b_1,\dots,b_m) \in \{0,1\}^m$, we let $A_\vecb = \prod_{b_i = 1}P_i$ and $B_\vecb = \prod_{b_i = 0}P_i$. Thus, we can rewrite $\Uq(\pi_3\circ \cdots \circ \pi_1(\vecy))$ as follows.



\begin{equation}\label{eq: Uq(pi3 ... pi 1 (y))}
    \Uq(\pi_3\circ \cdots \circ \pi_1(\vecy)) = \sum_{\vecb \in \{0,1\}^m} \left(\prod_{a\in \F_{q^2}\setminus (R\uplus \{a_0\})} y_{a, (H\cdot (A_{\vecb}+\theta B_{\vecb}))(a)}\right).
\end{equation}




\noindent \textbf{Step C: Retaining exactly those monomials corresponding to satisfying assignments for $\Ccal$}


\underline{Part 4}:  In this part, we define a projection that maps variables of the kind $y_{c,*}$ for every constraint point $c\in \{c_1,\ldots, c_t\}\subseteq \F_q$.   As noted in Equation \eqref{eq: Uq(pi3 ... pi 1 (y))}, every non-zero monomial of $\Uq(\pi_3\circ \cdots \circ \pi_1(\vecy))$ is associated with a factorisation $(A_{\vecb},B_{\vecb})$ of $P$ such that $A_{\vecb}(a_0) = 1$ where $A_{\vecb} = \prod_{i\in [m], b_i = 1} P_i$, $B_{\vecb} = \prod_{i\in [m], b_i = 0} P_i$ and $\vecb = (b_1,\ldots, b_m)$. Then, we know from Observation \ref{obs: values of Ab(c), P(c) and Bb(c)} that for every $\vecb\in \{0,1\}^m$ and for every $c\in \{c_1,\ldots, c_t\}, A_{\vecb}(c) = g^{e_c}$, where $e_c$ is defined in Equation \eqref{eq: definition of ec}. After Part 3, every non-zero monomial in  $\Uq(\pi_3\circ \cdots \circ \pi_1(\vecy))$ associated with a factorisation $(A_{\vecb}, B_{\vecb})$ of $P$ satisfies $A_{\vecb}(a_0) = 1$ and $A_{\vecb}(c) = g^{e_c}$ for every constraint point $c\in \{c_1,\ldots, c_t\}$. 

We know from Observation \ref{obs: b in C iff A(c) in Sc} that $\vecb \vDash \Ccal$ if and only if for all $c$, $A_\vecb(c) = g^{e_c} \in S_c$, where $S_c$ is the set of allowed values corresponding to $c$ (Definition \ref{def: set Sc}). The projection in this step exploits this connection. Let $\pi_4: \vecy \to \vecy\cup \{0,1\}$ be a projection defined as follows: For every $c\in \{c_1,\ldots, c_t\}$ and for every $b\in \F_{q^2}$ with $\frac{b}{H(c)} = u_b + \theta v_b$, where $u_b,v_b\in \F_q$,
\[
    \pi_4(y_{c,b}) := \begin{cases} 
            0 & \text{if }    u_b \not\in S_c, \\
            1   & \text{ otherwise}.  
        \end{cases}
\]
Then, we get the following from Equation \eqref{eq: Uq(pi3 ... pi 1 (y))}.


\begin{equation*}
 \Uq(\pi_4\circ \cdots \circ \pi_1(\vecy)) = \sum_{\substack{\vecb \in \{0,1\}^m, \\ \forall i\in [t],\; A_{\vecb}(c_i) \in S_{c_{i}}}} \left( \prod_{a\in \F_{q^2}\setminus (R\uplus \{a_0,c_1,\ldots,c_t\})} y_{a, (H\cdot (A_{\vecb}+\theta B_{\vecb}))(a)}\right).
\end{equation*}

It follows from Observation  \ref{obs: b in C iff A(c) in Sc}  that the above equation can be rewritten as

\begin{equation}\label{eq: Uq(pi4 ... pi 1 (y))}
 \Uq(\pi_4\circ \cdots \circ \pi_1(\vecy)) = \sum_{\vecb \in \{0,1\}^m,\; \vecb\vDash \Ccal} \left( \prod_{a\in \F_{q^2}\setminus (R\uplus \{a_0,c_1,\ldots,c_t\})} y_{a, (H\cdot (A_{\vecb}+\theta B_{\vecb}))(a)}\right).
\end{equation}

\noindent \textbf{Step D: Shaving off extra variables and mapping every monomial of $\Uq$ to a monomial of $\Fc$}

{ \underline{Part 5}. In this part, we map every $y_{a,*}$ to 1 for $a\in \F_{q^2}\setminus(\F_q \uplus R)$. Formally, let $\pi_5: \vecy \to \vecy \cup \{0,1\}$ be defined as follows: for every $a\in \F_{q^2}\setminus (\F_q\uplus R)$, $b\in \F_{q^2}$, $\pi_5(y_{a,b}) := 1$. Then, Equation \eqref{eq: Uq(pi4 ... pi 1 (y))} implies the following.


\begin{equation}\label{eq: Uq(pi5 ... pi 1 (y))}
   \Uq(\pi_5\circ \cdots \circ \pi_1(\vecy)) = \sum_{\vecb \in \{0,1\}^m,\; \vecb\vDash \Ccal} \left(\prod_{a\in \F_{q}\setminus \{a_0, c_1,\ldots, c_t\}} y_{a, (H(A_{\vecb}+\theta B_{\vecb}))(a)}\right).
\end{equation}

\begin{observation}\label{obs: diff assignments yield diff monomials}
    Let $\vecb = (b_1,\ldots, b_m)$, $\vecb' = (b_1',\ldots, b_m')\in \{0,1\}^m$ be two distinct Boolean assignments, $A_{\vecb} = \prod_{i\in [m], b_i=1} P_i$, $B_{\vecb} = \prod_{i\in [m], b_i=0}P_i$, $A_{\vecb'} = \prod_{i\in [m], b'_i=1} P_i$, $B_{\vecb'} = \prod_{i\in [m], b'_i=0}P_i$, and $A_{\vecb}(a_0) = A_{\vecb'}(a_0) = 1$. Then, 
     \[
        \left(\prod_{a\in \F_{q}\setminus \{a_0, c_1,\ldots, c_t\}} y_{a, (H(A_{\vecb}+\theta B_{\vecb}))(a)}\right) \neq \left(\prod_{a\in \F_{q}\setminus \{a_0, c_1,\ldots, c_t\}} y_{a, (H(A_{\vecb'}+\theta B_{\vecb'}))(a)}\right).
    \]
\end{observation}
\begin{proof}
    Suppose this is not true. Then, we get that for every $a\in \F_q\setminus \{a_0,c_1,\ldots, c_t\}, (H(A_{\vecb} + \theta B_{\vecb}))(a) = (H(A_{\vecb'} + \theta B_{\vecb'}))(a)$. As for every $a\in \F_q, H(a)\neq 0$ and $\theta \in \F_{q^2}\setminus\F_q$, this implies $A_{\vecb} (a)= A_{\vecb'} (a)$ and $B_{\vecb}(a) = B_{\vecb'}(a)$ for all $q-(t+1)$ points $a\in \F_q\setminus \{a_0,c_1,\ldots, c_t\}$. We know that the degree of each of $A_{\vecb}, B_{\vecb}, A_{\vecb'}, B_{\vecb'}$ is at most $m\cdot L = N$, where $L = \deg(P_i)$ for all $i\in [m]$. We now argue that $A_{\vecb} = A_{\vecb'}$ and $B_{\vecb} = B_{\vecb'}$. Recall that $D = m+t+1$, which implies $q - (t+1) > q - D$. We know $L = 2D+2, N = m\cdot L,$ and $q>2N$. This implies $D<N$, and hence $q-(t+1)> N$. We know that the degree of each of $A_{\vecb}, B_{\vecb}, A_{\vecb'}, B_{\vecb'}$ is at most $N$. Since $A_{\vecb} (a)= A_{\vecb'} (a)$ and $B_{\vecb}(a) = B_{\vecb'}(a)$ for at least $N+1$ elements of $\F_q$,  we get that $A_{\vecb} = A_{\vecb'}$ and $B_{\vecb} = B_{\vecb'}$. Claim \ref{clm: bijection bw {0,1}m and AB = P s.t. A(a0) = 1} then implies $\vecb = \vecb'$, which is a contradiction.
\end{proof}

The result below follows from Observation \ref{obs: Ab(wi)}. 

\begin{observation}\label{obs: every monomial after Part 5 satisfies Ab(w) = g or 1}
    Every non-zero monomial of $\Uq(\pi_5\circ \cdots \circ \pi_1(\vecy))$ corresponds to a satisfying assignment $\vecb\vDash \Ccal$ such that $A_{\vecb} = \prod_{i\in [m], b_i =1} P_i, B_{\vecb} = \prod_{i\in [m], b_i = 0} P_i$ and $A_{\vecb}(a_0) = 1$. Then, for every weight point $w_i \in \{w_1,\ldots, w_m\}\subseteq \F_q$,
    \[
        A_{\vecb}(w_i) = \begin{cases} 
            g & \text{if }  b_i = 1, \\
            1   & \text{ otherwise}.  
        \end{cases}
    \]
\end{observation}
Now, we present the last part of the required $p$-projection.\\

\underline{Part 6}. The projection in this part focuses on variables of the kind $y_{w_i,*}$, where $w_i \in \{w_1,\ldots, w_m\}\subseteq \F_q$ is a weight point. Let $b\in \F_{q^2}$ be arbitrary. Then, Observation \ref{obs: every monomial after Part 5 satisfies Ab(w) = g or 1} implies that in every surviving monomial of $\Uq(\pi_5\circ \cdots \circ \pi_1(\vecy))$, for every variable of the kind $y_{w_i,b}$ where $b/H(w_i) = u_b + \theta v_b$, $u_b$ is either $g$ or 1.   Let $\pi_6:\vecy \to \vecx \cup \{0,1\}$ be defined as follows: for every $w_i\in \{w_1,\ldots, w_m\}$, $b\in \F_{q^{2}}$ such that $\frac{b}{H(w_i)} = u_b + \theta v_b$,
\[
    \pi_6(y_{w_i,b}) := \begin{cases} 
            x_i & \text{if }    u_b = g, \\
            1   & \text{if }    u_b = 1, \\  
            0   & \text{ otherwise}.  
        \end{cases}
\]
For $a\in \F_q\setminus \{a_0, c_1,\ldots, c_t, w_1,\ldots, w_m\}$, $b\in \F_{q^2}$, $\pi_6(y_{a,b}):=1$. The following observation is straightforward from Equation \eqref{eq: Uq(pi5 ... pi 1 (y))} and the definition of $\pi_6$.

\begin{observation}\label{obs: applying pi6}
    On applying $\pi_6$ to $\Uq(\pi_5\circ \cdots \circ \pi_1 (\vecy))$, the monomial $\left(\prod_{a\in \F_{q}\setminus \{a_0, c_1,\ldots, c_t\}} y_{a, (H(A_{\vecb}+\theta B_{\vecb}))(a)}\right)$ corresponding to the satisfying assignment $\vecb =(b_1,\ldots, b_m)\vDash \Ccal$, gets mapped to  $\prod_{i\in [m]} x_i^{b_i}$.
\end{observation}

Let $\pi := \pi_6\circ \cdots \circ \pi_1$. For readers' convenience, we summarise $\pi$'s action on $\vecy$ in the following table.

\begin{table}[H]
    \centering
    \begin{tabular}{|c|c|c|}
        \hline
     \textbf{Variable} & \textbf{Mapping} & \textbf{Condition} \\
        \hline
        $y_{a,0}$ & $1$ & \makecell{$a\in R$}\\
         \hline
        $y_{a,b}$ & $0$ & \makecell{$a\in R, b\in \F_{q^2}, b \neq 0$}\\
         \hline
        $y_{a,b}$ & $0$ & \makecell{$a\in \F_q, b\in \F_{q^2}$ s.t. $\frac{b}{H(a)} = u_b + \theta v_b, u_b, v_b\in \F_q$\\ $u_b\cdot v_b \neq P(a)$}\\
         \hline
        $y_{a_0,b}$ & $1$ & \makecell{$b\in \F_{q^2}$ s.t. $\frac{b}{H(a_0)} = u_b + \theta v_b, u_b, v_b\in \F_q$\\ $u_b\cdot v_b = P(a_0), u_b=1$}\\
         \hline
        $y_{a_0,b}$ & $0$ & \makecell{$b\in \F_{q^2}$ s.t. $\frac{b}{H(a_0)} = u_b + \theta v_b, u_b, v_b\in \F_q$\\ $u_b\cdot v_b = P(a_0), u_b\neq 1$}\\
         \hline
        $y_{c,b}$ & $1$ & \makecell{$c$ is a constraint point, $b\in \F_{q^2}$ such that \\ $\frac{b}{H(c)} = u_b + \theta v_b, u_b, v_b\in \F_q$, $u_b\cdot v_b  = P(c), u_b\in S_c$}\\
         \hline
         $y_{c,b}$ & $0$ & \makecell{$c$ is a constraint point, $b\in \F_{q^2}$ such that\\ $\frac{b}{H(c)} = u_b + \theta v_b, u_b, v_b\in \F_q$, $u_b\cdot v_b = P(c), u_b\not\in S_c$}\\
         \hline
        $y_{w_i,b}$ & $x_i$ & \makecell{$w_i$ is a weight point, $b\in \F_{q^2}$ such that\\ $\frac{b}{H(w_i)} = u_b + \theta v_b, u_b, v_b\in \F_q$, $u_b\cdot v_b = P(w_i), u_b = g$}\\
         \hline
         $y_{w_i,b}$ & $1$ & \makecell{$w_i$ is a weight point, $b\in \F_{q^2}$ such that\\ $\frac{b}{H(w_i)} = u_b + \theta v_b, u_b, v_b\in \F_q$, $u_b\cdot v_b = P(w_i), u_b = 1$}\\
         \hline
         $y_{w_i,b}$ & $0$ & \makecell{$w_i$ is a weight point, $b\in \F_{q^2}$ such that\\ $\frac{b}{H(w_i)} = u_b + \theta v_b, u_b, v_b\in \F_q$, $u_b\cdot v_b = P(w_i), u_b \notin \{ g, 1 \} $}\\
         \hline
          $y_{a,b}$ & $1$ & \makecell{Unmapped variables $y_{a,b}$ with\\ $a\in \F_{q^2}\setminus(\{a_0,w_1,\dots,w_m,c_1,\dots,c_t\} \uplus R), b\in \F_{q^2}$}\\
         \hline
    \end{tabular}
    \caption{Projection $\pi$ such that $\Uq(\pi(\vecy)) = \Fc(\vecx)$}
     \label{table: projection sqrt(p)}
\end{table}

Observations \ref{obs: diff assignments yield diff monomials} and \ref{obs: applying pi6} imply that every non-zero monomial in $\Uq(\pi_5\circ \cdots \circ \pi_1 (\vecy))$ gets mapped to a distinct non-zero monomial of the type $\prod_{i\in [m]} x_i^{b_i}$ in $\Uq(\pi_6\circ \cdots \circ \pi_1 (\vecy))$. Then,  Equation \eqref{eq: Uq(pi5 ... pi 1 (y))}, Observation \ref{obs: b in C iff A(c) in Sc}, and the definition of $\pi_6$ imply
\[
    \Uq(\pi(\vecy)) = \sum_{\substack{\vecb = (b_1,\ldots, b_m)\in \{0,1\}^m, \\ \vecb \vDash \Ccal}} \prod_{i\in [m]} x_i^{b_i} = \Fc(\vecx).
\]

As $q = \poly(m,t)$, where $m$ and $t$ denote the number of variables and constraints respectively, we get that $\tCSPfamily \leq_p \Ufamily$. This completes the proof of Lemma \ref{lem: 3-CSP is a p-proj of U}. \qed

\paragraph{Uniformity of $\pi$.} Part 1 of Step A can be executed in deterministic poly$(q,k)$ time because the polynomial $H$ and its evaluations can be determined from any set $R \subseteq \F_{q^2} \backslash \F_q$ of size $q-k$, and the mapping $\pi_1$ can be implemented by examining all $(a,b)$ pairs in $\F_{q^2}$ which takes $O(q^4)$ time. Part 2 of Step B requires the construction of the polynomials $P_1, \dots, P_m$ and $P$, which can be done in expected poly$(L,m,\log q)$  time by Lemma \ref{lem: irreducible interpolation lemma}. Implementing Part 3 of Step B can be done in poly$(q)$ time since it involves writing any $b/H(a_0) \in \F_{q^2}$ as $u + \theta v$ and then checking if $u = 1$. Part 4 in Step C can be implemented by first computing, for all constraints $c$, the set $S_c$ and testing if $u \in S_c$ for $b/H(c) = u +\theta v$. Since each constraint $c$ depends on at most $3$ variables, all the sets $S_c$ are of size at most $8$ and can be determined in poly$(t,q)$ time.  Then testing $u \in S_c$ can also be done efficiently. Part 5 in Step D is easily seen to be implementable in $O(q^4)$ time since the set $\F_{q^2} \backslash(\F_{q} \cup R)$ can be determined in $O(q^4)$ time and then setting the variables takes another $O(q^4)$ operations. Part 6 can also be implemented efficiently in $O(q^4)$ time.

Thus, the projection $\pi$ can be computed by a randomised Las-Vegas algorithm in expected poly$(q,m,t)$ time, with the main source of randomisation being the usage of Lemma \ref{lem: irreducible interpolation lemma} to implement Part 2 of Step B.

\section{\texorpdfstring{$\VNP$}{VNP}-completeness of \texorpdfstring{$\NW_{p,k}$}{NW{p,k}}} \label{sec: proof of Thm 3}
In this section, we prove Theorem \ref{thm: VNP-completeness of NWq,sqrt(2)} and also show how the completeness holds for $\NW_{p,k}$ where $k \in [p^{\epsilon},p/3]$ with $\epsilon$ a fixed constant in $(0,1)$. Section \ref{subsec: setup sqrt(p) proof} sets up all the necessary parameters for defining the $p$-projection $\pi$. Section \ref{subsec: projection sqrt(p)} defines $\pi$ for $\NW_{p,\lfloor \sqrt{p}/2 \rfloor}$ and shows that $\pi$ is a uniform projection. Lastly, Section \ref{subsec: projection broader k} shows how to generalise the construction of $\pi$ for $k \in [p^{\epsilon}, p/3]$, where $\epsilon$ is any fixed constant in $(0,1)$. 

\paragraph{Proof idea.} The proof of Theorem \ref{thm: VNP-completeness of Uq} relied on the fact that $\F_{q^2}$ was used as the indexing field to determine the monomials of $U_q$. Any polynomial $f \in \F_{q^2}[z]$ can be written as $A + \theta B$, where $A, B \in \F_q[z]$ and $\{1,\theta\}$ is an $\F_q$-basis for $\F_{q^2}$. This was then leveraged to establish a 1-1 correspondence between satisfying assignments for a 3-constraint system and a subset of the monomials of $U_q$. Specifically, any satisfying assignment $\vecb \in \{0,1\}^{m}$ for an $m$-variate 3 CSP corresponded to a polynomial of the form $H(z).(A(z) + \theta B(z))$ where $AB = P$ and $A(a_0) = 1$. The fact that $\theta$ is \emph{not} an element of $\F_q$ was useful in identifying $A$ and $B$.

For $\NW_{p,\lfloor \sqrt{p}/2 \rfloor}$, we no longer have such a $\theta$ because the indexing field is $\F_p$. However, we show how to choose carefully an element $\eta \in \F^{*}_p$ such that any assignment $\vecb \in \{0,1\}^{m}$ corresponds to $f_{\vecb} = A + \eta B$, where $AB = P$ and $A(a_0) = 1$. To achieve this, the identity $(A + \eta B)^2 - 4\eta AB = (A - \eta B)^2$ along with Lemma \ref{lem: square-test} are used. For more general $k$, we leverage Lemma \ref{lem: nonsquare-bound} to establish the completeness of $\NW_{p,k}$.

\subsection{Setup for the proof} \label{subsec: setup sqrt(p) proof}
Like Section \ref{subsec: setup for p-prof from Uq to 3-CSP poly}, the setup involves using the polynomial $F_{\cC}$, where $\cC$ is a 3-CSP system with $t$ constraints and $m$ variables. Take $D = 1 + m + t $, $L = 2D+2$, $N = mL$. We choose $D$ \emph{marked points} $a_0, w_1 \dots w_m, c_1 \dots c_t \in \F_p$ arbitrarily. Choose an odd prime $p$ in the range $[4(N+2)^2, 8(N+2)^2]$; Bertrand's postulate \cite{bertrand1845} ensures the existence of $p$, and we can test each $\ell \in [4(N+2)^2, 8(N+2)^2]$ for primality efficiently. We construct polynomials $P_1 \dots P_m$ satisfying the prescription given in Section \ref{subsubsec: obtaining irreducible polys from constraint system}. Then, from Section \ref{subsubsec: sat assignments and allowed list bijection}, we have the correspondence between satisfying assignments and allowed lists.

Note that $\lfloor \sqrt{p}/2 \rfloor > N$ and also $p > 3D$; the former condition allows us to invoke Lemma \ref{lem: square-test}, while the latter is used to show that the projection is \emph{uniform}. Further, choose $\eta = g^{8}$, where $g$ is a generator of $\F^{*}_p$. Because $p > 4(N+2)^2 > 16$, the order of $g$ is greater than $15$ and therefore $\eta \neq g^i$ for $i \in [-7,7]$. Also, $\eta \neq 1,0$ by choice. We use these properties of $\eta$ in proving Lemma \ref{lem: dist eval at constraints} and Observation \ref{obs: recover literal}. 

\subsection{Defining the projection} \label{subsec: projection sqrt(p)}
In this section, we prove $NW_{p,k}$ is $\VNP$-complete for $k =\lfloor \sqrt{p}/2 \rfloor$. We first invoke Lemma \ref{lem: square-test} to prove Lemma \ref{lem: discrminant test}, which states the conditions for when a polynomial $f$ of degree $< \lfloor \sqrt{p}/2 \rfloor $ corresponds to an assignment.

\begin{lemma} \label{lem: discrminant test}
    Let $f \in \F_p[z]$ be of degree $< \lfloor \sqrt{p}/2 \rfloor$. Then, $f = A_{\vecb} + \eta B_{\vecb}$, where $\vecb \in \{0,1\}^{m}$ and $A_{\vecb}$ and $B_{\vecb}$ are as per Claim \ref{clm: bijection bw {0,1}m and AB = P s.t. A(a0) = 1}, if and only if $f^2(a) - 4\eta P(a)$ is a square or zero for all $a \in \F_p$ and $f(a_0) = 1 + \eta$. 
\end{lemma}
\begin{proof}
    If $f = A_{\vecb} + \eta B_{\vecb}$, then $f(a_0) = 1 + \eta$ and $f^2 - 4\eta P = (A_{\vecb} - \eta B_{\vecb})^2$. Thus, such an $f$ clearly satisfies the required conditions.

    In the reverse direction, we have $N < \lfloor \sqrt{p}/2 \rfloor$ and $f^2(a) - 4\eta P(a)$ being a square or zero for all $a \in \F_p$. Note that the degree of the polynomial $f^2 - 4\eta P$ is at most $\max(2\deg(f),N) \leq \max(2k-2,N) < \sqrt{p}$. Thus, by Lemma \ref{lem: square-test}, we get that $f^2 - 4\eta P = h^2$ for some $h \in \F_p[z]$. Now $f(a_0) = 1 + \eta$ implies $h^2(a_0) = (1 - \eta)^2$.

    Assume $h(a_0) = 1 - \eta$ for otherwise we can replace $h$ by $-h$ to achieve the same. Take $A = \frac{f + h}{2}$, $B = \frac{f-h}{2\eta}$; we can perform division by $2$ since $p$ is odd. Note that $A(a_0) = 1$ and $AB = \frac{f^2-h^2}{4 \eta} = P$. By the proof of Claim \ref{clm: bijection bw {0,1}m and AB = P s.t. A(a0) = 1}, we get that the tuple $(A,B)$ corresponds to some $\vecb \in \{0,1\}^{m}$.
\end{proof}

Lemma \ref{lem: dist eval at constraints} uses the choice of $\eta$ to show that for any constraint point $c$ in $s \leq 3$ variables, the values $g^{e} + \eta g^{2^s-1-e}$ are all distinct for $e \in [0,2^{s}-1]$. We use Lemma \ref{lem: dist eval at constraints} to preserve only those monomials of $\NW_{p, \lfloor \sqrt{p}/2 \rfloor }$ which correspond to \emph{satisfying} assignments.

\begin{lemma} \label{lem: dist eval at constraints}
    Let $c$ be a constraint in the 3-CSP system with $s_c$ variables. Then, for distinct $e, e' \in [0,2^{s_c}-1]$, we have $g^{e} + \eta g^{2^{s_c}-1-e} \neq g^{e'} + \eta g^{2^{s_c}-1-e'}$.
\end{lemma}
\begin{proof}
Note that since $s_c \leq 3$, and $p > 16$, $g^e$ are all distinct for $e \in [0,2^{s_c}-1]$. Now, suppose

\[g^{e} + \eta g^{2^{s_c}-1-e} = g^{e'} + \eta g^{2^{s_c}-1-e'}\]
\[(g^{e} - g^{e'}) ( 1 - \eta g^{2^{s_c}-1-e - e'})  = 0\]
By assumption $g^{e} - g^{e'} \neq 0$. Thus,

\[1 - \eta g^{2^{s_c}-1-e -e'}  = 0\]
or
\[\eta = g^{e + e' + 1 - 2^{s_c}}\]
Now, $e + e' + 1 - 2^{s_c} \in [-7,7]$ but this implies $\eta = g^j$ for some $j \in [-7,7]$, a contradiction.
\end{proof}
Observation \ref{obs: recover literal} holds as  $1 + \eta g - g - \eta = (1-\eta)(1-g) \neq 0$, and shows how to determine if $b_i$ is $0$ or $1$.
\begin{observation}  \label{obs: recover literal}
    For $f_{\vecb}$ as above, $f_\vecb(w_i) = 1 + \eta g$ implies $b_i = 0$ and $f_\vecb(w_i) = g + \eta$ implies $b_i = 1$.   
\end{observation}

Finally, the projection $\pi$ is defined as in Table \ref{table: projection sqrt(p)/2}, where the mapping in the $i$'th row is defined on the variables left unmapped after the mappings of the first $i-1$ rows.

\begin{table}
    \centering
    \begin{tabular}{|c|c|c|}
        \hline
     \textbf{Variable} & \textbf{Mapping} & \textbf{Condition} \\
        \hline
        $y_{a,u}$ & $0$ & \makecell{$a, u \in \F_p$, \\ $u^2 - 4 \eta P(a)$ is \emph{not} a square or zero}\\
         \hline
        $y_{a_0,u}$ & $1$ &  $u = 1 + \eta$\\
         \hline
        $y_{a_0,u}$ & $0$ &  $u \neq 1 + \eta$ \\
         \hline
        $y_{c_j,u}$, $j \in [t]$ & $1$ &  $u = g^e + \eta g^{2^{s_{c_j}} - 1 -e}$ for some $e \text{ s.t. } g^e \in S_{c_j}$\\
         \hline
        $y_{c_j,u}$, $j \in [t]$ & $0$ &  $u \neq g^e + \eta g^{2^{s_{c_j}} - 1 -e}$ for any $e \text{ s.t. } g^e \in S_{c_j}$\\
         \hline
        $y_{w_i,u}$, $i \in [m]$  & $x_i$ &  $u = g + \eta$\\
         \hline
        $y_{w_i,u}$, $i \in [m]$ & $1$ &  $u = 1 + g\eta$\\
         \hline
        $y_{w_i,u}$, $i \in [m]$ & $0$ &  $u \neq 1 + g\eta$ and $u \neq g + \eta$\\
         \hline
        $y_{a,u}$ & $1$ &  $a \notin \{a_0,c_1, \dots c_t,w_1, \dots, w_m\}$, $u \in \F_p$\\         \hline
    \end{tabular}
    \caption{Projection $\pi$ for $\NW_{p, \lfloor \sqrt{p}/2 \rfloor}$}
     \label{table: projection sqrt(p)/2}
\end{table}

Like in Section \ref{subsec: proof of Lemma 3-CSP is a proj of U}, the projection $\pi$ can be viewed as acting in stages. Observation \ref{obs: sqrt(p) proj stage 1}, which follows from Lemma \ref{lem: discrminant test}, shows that only those monomials of $\NW$ which correspond to assignments of boolean variables survive after the mapping defined by the first three rows in Table \ref{table: projection sqrt(p)/2}. The mapping defined by the first three rows avoids step A from Section \ref{subsec: proof of Lemma 3-CSP is a proj of U} and directly implements Step B, giving a monomial which corresponds to an assignment $\vecb$.

\begin{observation} \label{obs: sqrt(p) proj stage 1}
    Let $f \in \F_p[z]_{< \lfloor \sqrt{p}/2 \rfloor}$. The monomial $\prod_{a \in \F_p} y_{a,f(a)}$ is non-zero after the mapping defined by the first three rows in Table \ref{table: projection sqrt(p)/2} if and only if $f= A_{\vecb} + \eta B_{\vecb}$ for some $\vecb \in \{0,1\}^{m}$. 
\end{observation}

Further, the mapping defined by the fourth and fifth rows ensures that every surviving monomial corresponds to a \emph{satisfying} assignment, implementing step C from Section \ref{subsec: proof of Lemma 3-CSP is a proj of U}.

\begin{observation} \label{obs: sqrt(p) proj stage 2}
    Let $f$ be the polynomial in Observation \ref{obs: sqrt(p) proj stage 1}. The monomial $\prod_{a \in \F_p} y_{a,f(a)}$ is non-zero after the mapping defined by the fourth and fifth rows in Table \ref{table: projection sqrt(p)/2} if and only if $f(c_j) = g^{e} + \eta g^{2^{s}-1-e}$ with $g^e \in S_{c_j}$ for all $j \in [t]$, where $S_{c_j}$ is as defined in Definition \ref{def: set Sc} for a constraint point $c_j$. 
\end{observation}
Step D from Section \ref{subsec: proof of Lemma 3-CSP is a proj of U} is implemented by the last four rows of Table \ref{table: projection sqrt(p)/2}, where the $y_{w_i,u}$'s are mapped in $\vecx \uplus \{0,1\}$ to give a monomial in $\vecx$ corresponding to each satisfying assignment, while the remaining $y_{a,u}$'s are set to $1$ to remove extra variables. This, along with Observations \ref{obs: sqrt(p) proj stage 1} and \ref{obs: sqrt(p) proj stage 2}, gives Observation \ref{obs: sqrt(p) proj stage 3}.

\begin{observation}\label{obs: sqrt(p) proj stage 3}
    The projection $\pi$ as presented in Table \ref{table: projection sqrt(p)/2} is such that $\NW_{p, \lfloor \sqrt{p}/2 \rfloor}(\pi(\vecy)) = F_{\cC}(\vecx)$, where every monomial $\prod_{a \in F_p} y_{a,f_\vecb(a)}$ of $\NW_{p, \lfloor \sqrt{p}/2 \rfloor}$ corresponding to the satisfying assignment $\vecb$ for $\Ccal$ gets mapped to $\prod_{i\in [m]} x_i^{b_i}$ and the remaining monomials of $\NW_{p, \lfloor \sqrt{p}/2 \rfloor}$ get mapped to $0$.
    
\end{observation}
Since $p = \text{poly}(m,t)$, we get $\tCSPfamily \leq_p \NW_{p, \lfloor \sqrt{p}/2 \rfloor}$.

\paragraph{Uniformity of $\pi$.} By Lemma \ref{lem: irreducible interpolation lemma}, the polynomial $P$ can be computed by a Las Vegas algorithm with expected running time poly$(p)$. The mapping defined by the first row of Table \ref{table: projection sqrt(p)/2} can then be computed in deterministic poly$(p)$ time by considering all possible $a,u$. The mappings in the second and third rows of Table \ref{table: projection sqrt(p)/2} can be computed in $O(p)$ time. For computing the mapping in the fourth and fifth rows of Table \ref{table: projection sqrt(p)/2}, we leverage the fact that $s$, the number of variables per constraint, is at most $3$. Thus, the set of valid values $g^{e} + \eta g^{2^{s}-1-e}$ for all constraints can be determined in $O(t)$ time, and testing if $u$ is one of them takes $O(t)$ time as well. Hence, the mappings in the fourth and fifth rows of Table \ref{table: projection sqrt(p)/2} can also be computed in poly$(p)$ time. Similarly, the remaining rows can be computed in poly$(p)$ time. This shows $\pi$ is uniform.

\subsection{Proof for more general \texorpdfstring{$k$}{k}} \label{subsec: projection broader k}
Theorem \ref{thm: VNP-completeness of NWq,sqrt(2)} holds more generally for $\NW_{p,k}$ with $k = k(p) \in [p^{\epsilon},p/3]$, where $\epsilon \in (0,1)$ is a fixed constant.  If $k(p) <\lfloor \sqrt{p}/2 \rfloor$, then suppose $k \geq \lfloor p^{\epsilon} \rfloor $ for some fixed constant $\epsilon \in (0,1/2)$. Lemma \ref{lem: discrminant test} holds if $\lfloor \sqrt{p}/2 \rfloor > N$. Thus, it suffices to choose $p$ such that $\lfloor p^{\epsilon} \rfloor  > N$ and $p > 3D$ hold to ensure that the projection in the previous section and its uniformity continue to hold. Therefore, choose $p = \Theta(N^{1/\epsilon}) = N^{O(1)}$ to make the projection of Section \ref{subsec: projection sqrt(p)} hold. 

We now describe how to make the theorem hold for $k$ in the range $[\lfloor \sqrt{p}/2 \rfloor, p/3]$ by using Lemma \ref{lem: nonsquare-bound}. The projection is similar to that in the proof of Theorem \ref{thm: VNP-completeness of Uq}. We choose $D$, $L$ and $N$ as before. Choose prime $p \in [36(N+2)^2, 72(N+2)^2]$. The choice of $p$ ensures $\sqrt{p}/6 \geq N$, which we need to ensure that Lemmas \ref{lem: discrminant test} and \ref{lem: nonsquare-bound} can be applied. Choose a set $R \subseteq \F_p$ of $k- N-1$ distinct points and different from the marked points in $\F_p$. Define $Z(z) := \prod_{r \in R}(z-r)$. 

The projection $\pi$ is as defined in Table \ref{table: projection p,k}, with the mapping in the $i$'th row defined on all variables left unmapped after the mappings of the first $i-1$ rows. The first two rows of Table \ref{table: projection p,k} implement step A from Section \ref{subsec: proof of Lemma 3-CSP is a proj of U} by ensuring that only those $\vecy$ monomials survive corresponding to polynomials of the form $Z(z).h(z)$, where the degree of $h$ is $< N+1$. We record this as Observation \ref{obs: p,k proj stage 1}.

\begin{observation} \label{obs: p,k proj stage 1}
    Let $f \in \F_p[z]_{<k}$. The monomial $\prod_{a}y_{a,f(a)}$ is non-zero after the mapping defined by the first two rows in Table \ref{table: projection p,k} if and only if $f= Z(z) h(z)$, where $h \in \F_p[z]_{ < N+1}$.
\end{observation}

The third, fourth, and fifth rows of Table \ref{table: projection p,k} implement step B from Section \ref{subsec: proof of Lemma 3-CSP is a proj of U}, that is, we ensure that monomials corresponding to those $f$ survive which satisfy $f = Z(z) h(z)$ and $h(z) = A_{\vecb}(z) + \eta B_{\vecb}(z)$ for some $\vecb \in \{0,1\}^{m}$. Lemma \ref{lem: discrminant test} establishes the conditions on $h$ which will ensure such $f$ survive. We can perform the test by computing, for all $a \in \F_p$, the value $u/Z(a)$ and checking if $(u/Z(a))^2 - 4 \eta P(a)$ is a square or not and if $u/(Z(a_0)) = 1 + \eta$.  However, $Z(a)$ vanishes at all $a \in R$. Observation \ref{obs: smaller square test set} shows that doing the same test over $a \in \F_p \backslash R$ is equivalent to checking if $h^2 - 4 \eta P$ is a square polynomial. 

\begin{observation} \label{obs: smaller square test set}
Let $h \in \F_p[z]_{<N+1}$. Then, $h^2(a) - 4 \eta P(a)$ is a square or zero for all $a \in \F_p$ if and only if $h^2(a) - 4 \eta P(a)$ is a square or zero for all $a \in \F_p \backslash R$. 
\end{observation}
\begin{proof}
The forward direction is trivial. Assume that $h^2(a) - 4 \eta P(a)$ is a square or zero for all $a \in \F_p \backslash R$. Note that $|\F_p \backslash R| = p - k + N + 1 \geq 2p/3 + N + 1 > 2p/3$, since $k \leq p/3$ by assumption. Now, the polynomial $H = h^2 - 4 \eta P$ is of degree at most $2N$ because the degree of $h$ is at most $N$ and the degree of $P$ is $N$. Since $\sqrt{p}/6 \geq N$ by the choice of $p$, thus $2N \leq \sqrt{p}/3$. Thus, applying the contrapositive of Lemma \ref{lem: nonsquare-bound} to $H$, we get that $H$ is a square polynomial. Hence, $H(a)$ is a square for all $a \in \F_p$.
\end{proof}

Thus, we get Observation \ref{obs: p,k proj stage 2}, which states that only those $f$ survive which correspond to Boolean assignments.

\begin{observation} \label{obs: p,k proj stage 2}
    Let $f$ be the polynomial satisfying Observation \ref{obs: p,k proj stage 1}. The monomial $\prod_{a}y_{a,f(a)}$ is non-zero after the mapping defined by the third, fourth and fifth rows of Table \ref{table: projection p,k} if and only if $f = Z(z) (A_{\vecb}(z) + \eta B_{\vecb}(z))$ for some $\vecb \in \{0,1\}^{m}$.
\end{observation}
Then, similar to the case for $k = \lfloor \sqrt{p}/2 \rfloor$, the sixth and seventh rows of Table \ref{table: projection p,k} implement step C from Section \ref{subsec: proof of Lemma 3-CSP is a proj of U}, that is, the mappings in these rows preserve exactly those monomials which correspond to satisfying assignments.

\begin{observation} \label{obs: p,k proj stage 3}
    Let $f$ be the polynomial in Observation \ref{obs: p,k proj stage 2}. The monomial $\prod_{a}y_{a,f(a)}$ is non-zero after the mapping defined by the sixth and seventh rows of Table \ref{table: projection p,k} if and only if $f(c_j)/Z(c_j) = (g^{e} + \eta g^{2^{s}-1-e})$ with $g^e \in S_{c_j}$ for all $j \in [t]$, where $S_{c_j}$ is as defined in Definition \ref{def: set Sc}.
\end{observation}

Step D from Section \ref{subsec: proof of Lemma 3-CSP is a proj of U} is implemented by the last four rows of Table \ref{table: projection p,k}, where the $y_{w_i,u}$'s are mapped in $\vecx \uplus \{0,1\}$ to give a monomial in $\vecx$ corresponding to each satisfying assignment, while the remaining $y_{a,u}$'s are set to $1$ to remove extra variables. This, along with Observations \ref{obs: p,k proj stage 1}, \ref{obs: p,k proj stage 2}, and \ref{obs: p,k proj stage 3}, gives Observation \ref{obs: p,k proj stage 4}.

\begin{observation}\label{obs: p,k proj stage 4}
    The projection $\pi$ as presented in Table \ref{table: projection p,k} is such that $\NW_{p, k}(\pi(\vecy)) = F_{\cC}(\vecx)$, where every monomial $\prod_{a \in F_p} y_{a,Z(a)f_\vecb(a)}$ of $\NW_{p, k}$ corresponding to the satisfying assignment $\vecb$ for $\Ccal$ gets mapped to $\prod_{i\in [m]} x_i^{b_i}$ and the remaining monomials of $\NW_{p, k}$ get mapped to $0$.
    
\end{observation}
Since $p = \text{poly}(m,t)$, we get $\tCSPfamily \leq_p \NW_{p, k}$.

\paragraph{Uniformity of $\pi$.} The evaluations of the polynomial $Z(z) = \prod_{r \in R} (z-r)$ can be computed in deterministic poly$(p)$ time. Thus, the mapping defined by the first two rows of Table \ref{table: projection p,k} can be computed efficiently. Then, $u/Z(a)$ can also be computed deterministically in poly$(p)$ time for all $a \in \F_p \backslash R$ and $u \in \F_p$. The construction of $P$ can be done, as before, by a Las Vegas expected polynomial time algorithm as shown in Lemma \ref{lem: irreducible interpolation lemma}. The mapping defined by the rest of the rows of Table \ref{table: projection p,k} can be shown to be computable in deterministic poly$(p)$ time by an argument similar to that for $\NW_{p,\lfloor \sqrt{p}/2 \rfloor} $. 

\begin{table}
    \centering
    \begin{tabular}{|c|c|c|}
        \hline
     \textbf{Variable} & \textbf{Mapping} & \textbf{Condition} \\
        \hline
        $y_{r,0}$ & $1$ &  $r \in R$ \\
         \hline
        $y_{r,b}$ & $0$ & $r \in R$, $b \in \F_p^{*}$ \\
         \hline
        $y_{a,u}$ & $0$ & \makecell{$a \in \F_p \backslash R, u \in \F_p$, \\ $(\frac{u}{Z(a)})^2 - 4 \eta P(a)$ is \emph{not} a square or zero}\\
        \hline
        $y_{a_0,u}$ & $1$ &  $u/Z(a_0) = 1 + \eta$\\
         \hline
        $y_{a_0,u}$ & $0$ &  $u/Z(a_0) \neq 1 + \eta$ \\
         \hline
        $y_{c_j,u}$, $j \in [t]$ & $1$ &  $u/Z(c_j) = g^e + \eta g^{2^{s_{c_j}} - 1 -e}$ for some $e \text{ s.t. } g^e \in S_{c_j}$\\
         \hline
        $y_{c_j,u}$, $j \in [t]$ & $0$ &  $u/Z(c_j) \neq g^e + \eta g^{2^{s_{c_j}} - 1 -e}$ for any $e \text{ s.t. } g^e \in S_{c_j}$\\
         \hline
        $y_{w_i,u}$, $i \in [m]$  & $x_i$ &  $u/Z(w_i) = g + \eta$\\
         \hline
        $y_{w_i,u}$, $i \in [m]$ & $1$ &  $u/Z(w_i) = 1 + g\eta$\\
         \hline
        $y_{w_i,u}$, $i \in [m]$ & $0$ &  $u/Z(w_i) \neq 1 + g\eta$ and $u/Z(w_i) \neq g + \eta$\\
         \hline
        $y_{a,u}$ & $1$ &  $a \notin \{a_0,c_1, \dots c_t,w_1, \dots, w_m\}\uplus R$ , $u \in \F_p$\\
        \hline
    \end{tabular}
    \caption{Projection $\pi$ for $\NW_{p, k}$}
     \label{table: projection p,k}
\end{table}

\section{\texorpdfstring{$\NP$}{NP}-hardness of Andreev's problem} \label{sec: proof of Thm 4}
In this section, we will prove the $\NP$-completeness of \nameref{prob: Andreev} under randomised Las Vegas reduction (Theorem \ref{thm: Zero test NW NPh}) and the $\#\P$-completeness of the counting version. First, we observe how Andreev's problem is connected to $\NWNZ$.

\begin{observation} \label{obs: NWNZ and Andreev}
    Andreev's problem is polynomial-time equivalent to $\NWNZ$ under many-one, parsimonious reductions.
\end{observation}
\begin{proof} 
\noindent \textbf{Andreev's problem $\leq_m$ $\NWNZ$:} Let $S$ and $d$ be as in the statement of Andreev's problem. Assume $|S| \geq q$, for otherwise the answer is No since there exists $a \in \F_q$ such that $(a,b) \notin S$ for all $b \in \F_q$. Also assume $d < q$, as this is the regime of interest. Map the set $S$ to the point $\veca \in \{0,1\}^{q \times q}$ so that $\veca_{i,j} = 1$ if and only if $(i,j) \in S$; this can be done in time $O(q^2)$. This produces an instance of $\NWNZ$ for $\NW_{q,d}(\vecy)$. If there exists $f \in \F_{q}[z]$ of degree $< d$ such that $(c,f(c)) \in S$ for all $c \in \F_{q}$, then the monomial $\prod_{c \in \F_q} y_{c,f(c)}$ in $\NW_{q,d}$ evaluates to $1$ after substitution by $\veca$ and thus $\NW_{q,d}(\veca) \neq 0$. Similarly, if $\NW_{q,d}(\veca) \neq 0$, then for some $f \in \F_{q}[z]$ of degree $< d$, the monomial $\prod_{c \in \F_q} y_{c,f(c)}$ must be non-zero after substituting $\vecy$ by $\veca$, which means for all $c \in \F_q$, $(c,f(c)) \in S$. Further note that $\NW_{q,d}(\veca)$ is equal to the number of $f \in \F_{q}[z]_{<d}$ such that $(c,f(c)) \in S$ for all $c \in \F_q$.
\\

\noindent \textbf{$\NWNZ$ $\leq_m$ Andreev's problem}: Note that for $\NW_{q,S',k}(\vecy)$ with $|S'| = d < q$, the rows corresponding to points outside $S'$ can be padded with ones, since we do not care about the evaluations of the polynomials on points outside $S'$. We thus consider $\NW_{q,k}(\vecy)$. Let $\veca \in \{0,1\}^{q \times q}$. Create the set $S = \{(i,j) \ | \ \veca_{i,j} \neq 0 \}$. It is then easy to see that $\NW_{q,k}(\veca) \neq 0$ if and only if there is an $f \in \F_{q}[z]$ of degree $< k$ such that $(c,f(c)) \in S$ for all $c \in \F_q$. In fact $\NW_{q,k}(\veca)$ is equal to the number of $f \in \F_{q}[z]_{<k}$ such that $(c,f(c)) \in S$ for all $c \in \F_q$. 
\end{proof}
Thus, establishing the $\NP$-hardness of Andreev's problem is equivalent to establishing the $\NP$-hardness of $\NWNZ$ and, similarly, the $\#\P$-hardness of the counting version of one problem can be inferred from that of the other. We show that $\NWNZ$ for $\NW_{p,\lfloor \sqrt{p}/2 \rfloor}$ is $\NP$-complete and the counting version of it (that is, evaluating $\NW_{p,\lfloor \sqrt{p}/2 \rfloor}$ at a $0/1$ input) is $\#\P$-complete by a randomised Las Vegas reduction from $\SAT$. The hardness holds more generally for $\NW_{p,k}$, where $k \in [p^{\epsilon},p/3]$. This proves Theorem \ref{thm: Zero test NW NPh} and Corollary \ref{corollary: Andreev NPh}.

\begin{proposition} \label{prop: Andreev NPC}
    There is a randomised Las Vegas, many-one, parsimonious reduction from $\SAT$ to $\NWNZ$, where $\NW_{p,k}$ is as in Theorem \ref{thm: VNP-completeness of NWq,sqrt(2)}. Consequently, Andreev's problem over $\F_p$ is $\NP$-complete under randomised reduction and the counting version is $\#\P$-complete for  any polynomial-time computable $d \in [p^{\epsilon},p/3]$, where $\epsilon \in (0,1)$ is any fixed constant and $p$ is as in Section \ref{subsec: projection broader k}.
\end{proposition}

\begin{proof}
The projection $\pi$, as described in Table \ref{table: projection sqrt(p)/2}, implies an bijection from the monomials of $F_{\cC}$, for any 3-constraint system $\cC$, to a specific subset of the monomials of $\NW_{p,\lfloor \sqrt{p}/2 \rfloor}$. Take $\SAT$ as the constraint system to define the $\tCSPfamily$. Thus, $\cC$ is a 3-CNF $\psi$, the constraints are clauses, and each monomial of $F_{\cC}(\vecx)$ corresponds to a satisfying assignment $\vecb$ for $\psi$ by the argument in Section \ref{subsec: projection sqrt(p)}. Replace all $x_i$ variables by $1$ in the mapping defined by $\pi$. This gives a 0/1 assignment $\veca \in \{0,1\}^{p \times p}$ of the $\vecy$ variables of $\NW$ such that $\NW(\veca) = F_{\cC}(\vecone) = \#\SAT(\psi)$, where the equality holds due to the correspondence between satisfying assignments and monomials. 

Thus, $\NW(\veca) \neq 0$ if and only if the $\SAT$ instance is satisfiable. Further, as discussed in Section \ref{subsec: projection sqrt(p)}, the projection $\pi$ defined in Table \ref{table: projection sqrt(p)/2} is computable in expected polynomial time. Hence, we get that $\NWNZ$ for $\NW_{p, \lfloor \sqrt{p}/2 \rfloor}$ is $\NP$-complete and the counting version is $\#\P$-complete under randomised Las Vegas reductions. The same argument holds for $\NW_{p,k}$ using the projection defined in Table \ref{table: projection p,k}, where $k$ is as in the proposition statement.
\end{proof}

\paragraph{Deterministic reduction?} Proposition \ref{prop: Andreev NPC} establishes the $\NP$-completeness of $\NWNZ$ and Andreev's problem, along with the $\# \P$-completeness of their counting versions, under randomised reductions. The source of randomness is the construction of the irreducible polynomials using Lemma \ref{lem: irreducible interpolation lemma}. It is unclear whether Lemma \ref{lem: irreducible interpolation lemma} can be derandomised, even assuming GRH, and we leave the derandomisation of the lemma as an open problem in Section \ref{sec:discussion}. 

There is also an alternative polynomial-time reduction (given by GPT 6 Astra again) which is deterministic, but its proof appears more elaborate and technical to us. In contrast, the randomised reduction presented here is cleaner and follows immediately from the $\VNP$-completeness proof of $\NW$ which in turn is based on Lemma \ref{lem: irreducible interpolation lemma} whose statement is natural and potentially useful elsewhere. Hence, we choose to present the randomised reduction in this work. 

\bibliography{reference}

@article{BZ08,
  author       = {Jinshan Zhang and
                  Fengshan Bai},
  title        = {An improved fully polynomial randomized approximation scheme {(FPRAS)} for counting the number of {H}amiltonian cycles in dense digraphs},
  journal      = {Theor. Comput. Sci.},
  volume       = {412},
  number       = {4-5},
  pages        = {419--429},
  year         = {2011},
  url          = {https://doi.org/10.1016/j.tcs.2010.10.014},
  doi          = {10.1016/J.TCS.2010.10.014},
  bibsource    = {dblp computer science bibliography, https://dblp.org}
}

@inproceedings{Lipton89,
  author       = {Richard J. Lipton},
  editor       = {Joan Feigenbaum and
                  Michael Merritt},
  title        = {New Directions In Testing},
  booktitle    = {Distributed Computing And Cryptography, Proceedings of a {DIMACS}
                  Workshop, Princeton, New Jersey, USA, October 4-6, 1989},
  series       = {{DIMACS} Series in Discrete Mathematics and Theoretical Computer Science},
  pages        = {191--202},
  publisher    = {{DIMACS/AMS}},
  year         = {1989},
  url          = {https://doi.org/10.1090/dimacs/002/13},
  doi          = {10.1090/DIMACS/002/13},
  bibsource    = {dblp computer science bibliography, https://dblp.org}
}

@article{Levin73,
title={Universal {S}equential {S}earch {P}roblems},
author = {Leonid A. Levin},
journal = {Problemy Peredachi Informatsii (Russian)},
year = {1973},
pages = {115--116},
volume = {9},
booktitle ={PINFTRANS: Problems
of Information Transmission},
url = {https://www.mathnet.ru/eng/ppi/v9/i3/p115}
}

@inproceedings{Cook71,
  author       = {Stephen A. Cook},
  editor       = {Michael A. Harrison and
                  Ranan B. Banerji and
                  Jeffrey D. Ullman},
  title        = {The Complexity of Theorem-Proving Procedures},
  booktitle    = {Proceedings of the 3rd Annual {ACM} Symposium on Theory of Computing,
                  May 3-5, 1971, Shaker Heights, Ohio, {USA}},
  pages        = {151--158},
  publisher    = {{ACM}},
  year         = {1971},
  url          = {https://doi.org/10.1145/800157.805047},
  doi          = {10.1145/800157.805047},
  bibsource    = {dblp computer science bibliography, https://dblp.org}
}

@book{Burgisser2000,
  author       = {Peter B{\"{u}}rgisser},
  title        = {Completeness and {R}eduction in {A}lgebraic {C}omplexity {T}heory},
  series       = {Algorithms and computation in mathematics},
  volume       = {7},
  publisher    = {Springer},
  year         = {2000},
  isbn         = {978-3-540-66752-0},
  bibsource    = {dblp computer science bibliography, https://dblp.org}
}

@article{JS82,
  author       = {Mark Jerrum and
                  Marc Snir},
  title        = {Some {E}xact {C}omplexity {R}esults for {S}traight-{L}ine {C}omputations over {S}emirings},
  journal      = {J. {ACM}},
  volume       = {29},
  number       = {3},
  pages        = {874--897},
  year         = {1982},
  url          = {https://doi.org/10.1145/322326.322341},
  doi          = {10.1145/322326.322341},
  bibsource    = {dblp computer science bibliography, https://dblp.org}
}

@misc{Anth26,
    author = {Claude Anthropic},
    title = {{VP} {$\neq$} {VNP} over every field},
    year = {2026},
    url = {https://github.com/anthropics/formal-math/blob/main/vp-vnp/paper.pdf}
}

@book{GareyJ79,
  author       = {M. R. Garey and
                  David S. Johnson},
  title        = {Computers and Intractability: {A} Guide to the Theory of NP-Completeness},
  publisher    = {W. H. Freeman},
  year         = {1979},
  isbn         = {0-7167-1044-7},
  bibsource    = {dblp computer science bibliography, https://dblp.org}
}

@inproceedings{KS17,
  author       = {Mrinal Kumar and
                  Ramprasad Saptharishi},
  editor       = {Ryan O'Donnell},
  title        = {An Exponential Lower Bound for Homogeneous Depth-5 Circuits over Finite
                  Fields},
  booktitle    = {32nd Computational Complexity Conference, {CCC} 2017, Riga, Latvia,
                  July 6-9, 2017},
  series       = {LIPIcs},
  volume       = {79},
  pages        = {31:1--31:30},
  publisher    = {Schloss Dagstuhl - Leibniz-Zentrum f{\"{u}}r Informatik},
  year         = {2017},
  url          = {https://doi.org/10.4230/LIPIcs.CCC.2017.31},
  doi          = {10.4230/LIPICS.CCC.2017.31},
  bibsource    = {dblp computer science bibliography, https://dblp.org}
}

@article{KS17b,
  author       = {Mrinal Kumar and
                  Shubhangi Saraf},
  title        = {Arithmetic Circuits with Locally Low Algebraic Rank},
  journal      = {Theory Comput.},
  volume       = {13},
  number       = {1},
  pages        = {1--33},
  year         = {2017},
  url          = {https://doi.org/10.4086/toc.2017.v013a006},
  doi          = {10.4086/TOC.2017.V013A006},
  bibsource    = {dblp computer science bibliography, https://dblp.org},
  note = {Conference version appeared in CCC 2016.}
}

@inproceedings{FKS16,
  author       = {Michael A. Forbes and
                  Mrinal Kumar and
                  Ramprasad Saptharishi},
  editor       = {Ran Raz},
  title        = {Functional Lower Bounds for Arithmetic Circuits and Connections to
                  Boolean Circuit Complexity},
  booktitle    = {31st Conference on Computational Complexity, {CCC} 2016, Tokyo, Japan,
                  May 29 - June 1, 2016},
  series       = {LIPIcs},
  volume       = {50},
  pages        = {33:1--33:19},
  publisher    = {Schloss Dagstuhl - Leibniz-Zentrum f{\"{u}}r Informatik},
  year         = {2016},
  url          = {https://doi.org/10.4230/LIPIcs.CCC.2016.33},
  doi          = {10.4230/LIPICS.CCC.2016.33},
  bibsource    = {dblp computer science bibliography, https://dblp.org}
}

@article{bertrand1845,
  author  = {Bertrand, Joseph},
  title   = {M{\'e}moire sur le nombre de valeurs que peut prendre une fonction quand on y permute les lettres qu'elle renferme},
  journal = {Journal de l'{\'E}cole Royale Polytechnique},
  year    = {1845},
  volume  = {18},
  number  = {30},
  pages   = {123--140}
}

@misc{Open26,
    author = {OpenAI},
    title = {{VP} and {VNP} are different},
    year = {2026},
    url = {https://github.com/openai/math/blob/main/preprints/VP-and-VNP-are-different-November-23-2026/paper.pdf}
}

@misc{OpenERH26,
    author = {OpenAI},
    title = {{The extended Riemann hypothesis for Dedekind zeta functions}},
    year = {2026},
    url = {https://github.com/openai/math/blob/main/preprints/The-extended-Riemann-hypothesis-for-Dedekind-zeta-functions-December-11-2026/paper.pdf}
}

@article{Mulmuley10,
  title={Explicit proofs and the flip},
  author={Mulmuley, Ketan},
  journal={arXiv preprint arXiv:1009.0246},
  year={2010}
}

@inproceedings{Dewan26,
  author       = {Agrim Dewan},
  editor       = {Michal Kouck{\'{y}} and
                  Daniela Petrisan},
  title        = {Testing Equivalence to the Hamiltonian Cycle Polynomial},
  booktitle    = {51st International Symposium on Mathematical Foundations of Computer
                  Science, {MFCS} 2026, Paris, France, August 24-28, 2026},
  series       = {LIPIcs},
  volume       = {386},
  pages        = {90:1--90:17},
  publisher    = {Schloss Dagstuhl - Leibniz-Zentrum f{\"{u}}r Informatik},
  year         = {2026},
  url          = {https://doi.org/10.4230/LIPIcs.MFCS.2026.90},
  doi          = {10.4230/LIPICS.MFCS.2026.90},
  bibsource    = {dblp computer science bibliography, https://dblp.org}
}

@article{KayalS16,
  author       = {Neeraj Kayal and
                  Chandan Saha},
  title        = {Lower Bounds for Depth-Three Arithmetic Circuits with small bottom
                  fanin},
  journal      = {Comput. Complex.},
  volume       = {25},
  number       = {2},
  pages        = {419--454},
  year         = {2016},
  url          = {https://doi.org/10.1007/s00037-016-0132-0},
  doi          = {10.1007/S00037-016-0132-0},
  bibsource    = {dblp computer science bibliography, https://dblp.org},
  note = {Conference version appeared in CCC 2015}
}

@article{Tavenas15,
  author       = {S{\'{e}}bastien Tavenas},
  title        = {Improved bounds for reduction to depth 4 and depth 3},
  journal      = {Inf. Comput.},
  volume       = {240},
  pages        = {2--11},
  year         = {2015},
  url          = {https://doi.org/10.1016/j.ic.2014.09.004},
  doi          = {10.1016/J.IC.2014.09.004},
  bibsource    = {dblp computer science bibliography, https://dblp.org},
  note	= {Conference version appeared in the proceedings of MFCS 2013}
}

@article{GKKS14,
  author       = {Ankit Gupta and
                  Pritish Kamath and
                  Neeraj Kayal and
                  Ramprasad Saptharishi},
  title        = {Approaching the Chasm at Depth Four},
  journal      = {J. {ACM}},
  volume       = {61},
  number       = {6},
  pages        = {33:1--33:16},
  year         = {2014},
  url          = {https://doi.org/10.1145/2629541},
  doi          = {10.1145/2629541},
  bibsource    = {dblp computer science bibliography, https://dblp.org},
  note = {Conference version appeared in CCC 2013}
}

@article{GKKS16,
  author    = {Ankit Gupta and
               Pritish Kamath and
               Neeraj Kayal and
               Ramprasad Saptharishi},
  title     = {{Arithmetic Circuits: {A} Chasm at Depth 3}},
  journal   = {{SIAM} J. Comput.},
  volume    = {45},
  number    = {3},
  pages     = {1064--1079},
  year      = {2016},
	note			= {Conference version appeared in the proceedings of FOCS 2013}
}

@phdthesis{grochowPhD,
   AUTHOR = {Grochow, Joshua A.},
    TITLE = {Symmetry and equivalence relations in classical and geometric complexity theory},
     YEAR = {2012},
   SCHOOL = {University of Chicago},
  ADDRESS = {Chicago, IL},
  URL = {https://home.cs.colorado.edu/~jgrochow/grochow-thesis.pdf}
}

@article{Andreev85,
  author  = {Andreev, A. E.},
  title   = {A method for obtaining lower bounds on the complexity of individual monotone functions},
  journal = {Doklady Akademii Nauk SSSR},
  year    = {1985},
  volume  = {282},
  number  = {5},
  pages   = {1033--1037},
  url     = {https://www.mathnet.ru/eng/dan9107},
  note    = {English translation in Soviet Mathematics Doklady, 31(3), 530--534, 1985}
}

@article{Johnson86,
  author  = {Johnson, David S.},
  title   = {The {NP}-completeness column: An ongoing guide},
  journal = {Journal of Algorithms},
  year    = {1986},
  month   = jun,
  volume  = {7},
  number  = {2},
  pages   = {289--305},
  doi     = {10.1016/0196-6774(86)90011-8},
  note    = {Column 17}
}

@article{Johnson05,
  author  = {Johnson, David S.},
  title   = {The {NP}-completeness column},
  journal = {ACM Transactions on Algorithms},
  year    = {2005},
  volume  = {1},
  number  = {1},
  pages   = {160--176},
  doi     = {10.1145/1077464.1077476},
  note    = {See Table I, p.~161, and Section 3}
}

@inproceedings{BS07,
  author    = {Bogdanov, Andrej and Safra, Muli},
  title     = {Hardness Amplification for Errorless Heuristics},
  booktitle = {48th Annual IEEE Symposium on Foundations of Computer Science (FOCS 2007)},
  year      = {2007},
  pages     = {418--426},
  publisher = {IEEE},
  doi       = {10.1109/FOCS.2007.25},
  url       = {https://eccc.weizmann.ac.il/report/2007/102/},
  note      = {Full version: ECCC Report TR07-102. See Section 4.1, p.~21, the paragraph on the complexity of $\mathrm{ddnf}$}
}

@inproceedings{Potu19,
  author    = {Potukuchi, Aditya},
  title     = {On the {$\mathrm{AC}^{0}[\oplus]$} Complexity of {Andreev}'s Problem},
  booktitle = {39th IARCS Annual Conference on Foundations of Software Technology and Theoretical Computer Science (FSTTCS 2019)},
  series    = {Leibniz International Proceedings in Informatics},
  volume    = {150},
  pages     = {25:1--25:14},
  year      = {2019},
  publisher = {Schloss Dagstuhl -- Leibniz-Zentrum f{\"u}r Informatik},
  doi       = {10.4230/LIPIcs.FSTTCS.2019.25},
  eprint    = {1907.07969},
  archivePrefix = {arXiv},
  url       = {https://drops.dagstuhl.de/entities/document/10.4230/LIPIcs.FSTTCS.2019.25}
}

@inproceedings{GuptaS19,
  author       = {Nikhil Gupta and
                  Chandan Saha},
  editor       = {Peter Rossmanith and
                  Pinar Heggernes and
                  Joost{-}Pieter Katoen},
  title     = {On the {S}ymmetries of and {E}quivalence {T}est for {D}esign {P}olynomials},
  booktitle    = {44th International Symposium on Mathematical Foundations of Computer
                  Science, {MFCS} 2019, Aachen, Germany, August 26-30, 2019},
  series       = {LIPIcs},
  volume       = {138},
  pages        = {53:1--53:16},
  publisher    = {Schloss Dagstuhl - Leibniz-Zentrum f{\"{u}}r Informatik},
  year         = {2019},
  url          = {https://doi.org/10.4230/LIPIcs.MFCS.2019.53},
  doi          = {10.4230/LIPICS.MFCS.2019.53},
  bibsource    = {dblp computer science bibliography, https://dblp.org}
}

@inproceedings{AgrawalV08,
  author       = {Manindra Agrawal and
                  V. Vinay},
  title        = {Arithmetic Circuits: {A} Chasm at Depth Four},
  booktitle    = {49th Annual {IEEE} Symposium on Foundations of Computer Science, {FOCS}
                  2008, October 25-28, 2008, Philadelphia, PA, {USA}},
  pages        = {67--75},
  publisher    = {{IEEE} Computer Society},
  year         = {2008},
  url          = {https://doi.org/10.1109/FOCS.2008.32},
  doi          = {10.1109/FOCS.2008.32},
  bibsource    = {dblp computer science bibliography, https://dblp.org}
}

@article{FournierLMS15,
  author       = {Herv{\'{e}} Fournier and
                  Nutan Limaye and
                  Guillaume Malod and
                  Srikanth Srinivasan},
  title        = {Lower Bounds for Depth-4 Formulas Computing Iterated Matrix Multiplication},
  journal      = {{SIAM} J. Comput.},
  volume       = {44},
  number       = {5},
  pages        = {1173--1201},
  year         = {2015},
  url          = {https://doi.org/10.1137/140990280},
  doi          = {10.1137/140990280},
  bibsource    = {dblp computer science bibliography, https://dblp.org},
  note = {Conference version appeared in STOC 2014}
}

@article{Raz09,
  author       = {Ran Raz},
  title        = {Multi-linear formulas for permanent and determinant are of super-polynomial
                  size},
  journal      = {J. {ACM}},
  volume       = {56},
  number       = {2},
  pages        = {8:1--8:17},
  year         = {2009},
  url          = {https://doi.org/10.1145/1502793.1502797},
  doi          = {10.1145/1502793.1502797},
  bibsource    = {dblp computer science bibliography, https://dblp.org},
  note = {Conference version appeared in STOC 2004}
}

@inproceedings{BDS24,
  author       = {Omkar Baraskar and
                  Agrim Dewan and
                  Chandan Saha},
  editor       = {Olaf Beyersdorff and
                  Mamadou Moustapha Kant{\'{e}} and
                  Orna Kupferman and
                  Daniel Lokshtanov},
  title        = {Testing {E}quivalence to {D}esign {P}olynomials},
  booktitle    = {41st International Symposium on Theoretical Aspects of Computer Science,
                  {STACS} 2024, Clermont-Ferrand, France, March 12-14, 2024},
  series       = {LIPIcs},
  volume       = {289},
  pages        = {9:1--9:22},
  publisher    = {Schloss Dagstuhl - Leibniz-Zentrum f{\"{u}}r Informatik},
  year         = {2024},
  url          = {https://doi.org/10.4230/LIPIcs.STACS.2024.9},
  doi          = {10.4230/LIPICS.STACS.2024.9},
  bibsource    = {dblp computer science bibliography, https://dblp.org}
}

@article{NW94,
  author       = {Noam Nisan and
                  Avi Wigderson},
  title        = {Hardness vs Randomness},
  journal      = {J. Comput. Syst. Sci.},
  volume       = {49},
  number       = {2},
  pages        = {149--167},
  year         = {1994},
  url          = {https://doi.org/10.1016/S0022-0000(05)80043-1},
  doi          = {10.1016/S0022-0000(05)80043-1},
  bibsource    = {dblp computer science bibliography, https://dblp.org},
  note = {Conference version appeared in FOCS 1988}
}

@article{AB87,
  author       = {Noga Alon and
                  Ravi B. Boppana},
  title        = {The monotone circuit complexity of Boolean functions},
  journal      = {Comb.},
  volume       = {7},
  number       = {1},
  pages        = {1--22},
  year         = {1987},
  url          = {https://doi.org/10.1007/BF02579196},
  doi          = {10.1007/BF02579196},
  bibsource    = {dblp computer science bibliography, https://dblp.org}
}

@inproceedings{Kayal12,
  author    = {Neeraj Kayal},
  title     = {Affine projections of polynomials: extended abstract},
  booktitle = {Proceedings of the 44th Symposium on Theory of Computing Conference,
               {STOC} 2012, New York, NY, USA, May 19 - 22, 2012},
  pages     = {643--662},
  year      = {2012}

}

@article{MR04,
    author = {Mignon, Thierry and Ressayre, Nicolas},
    title = {A quadratic bound for the determinant and permanent problem},
    journal = {International Mathematics Research Notices},
    volume = {2004},
    number = {79},
    pages = {4241-4253},
    year = {2004},
    month = {01},
    issn = {1073-7928},
    doi = {10.1155/S1073792804142566},
    url = {https://doi.org/10.1155/S1073792804142566},
    eprint = {https://academic.oup.com/imrn/article-pdf/2004/79/4241/2375754/2004-79-4241.pdf},
}

@inproceedings{Val79a,
  author       = {Leslie G. Valiant},
  editor       = {Michael J. Fischer and
                  Richard A. DeMillo and
                  Nancy A. Lynch and
                  Walter A. Burkhard and
                  Alfred V. Aho},
  title        = {Completeness Classes in Algebra},
  booktitle    = {Proceedings of the 11th Annual {ACM} Symposium on Theory of Computing,
                  April 30 - May 2, 1979, Atlanta, Georgia, {USA}},
  pages        = {249--261},
  publisher    = {{ACM}},
  year         = {1979},
  url          = {https://doi.org/10.1145/800135.804419},
  doi          = {10.1145/800135.804419},
  bibsource    = {dblp computer science bibliography, https://dblp.org}
}

@article{CGGRT26,
  author       = {Abhranil Chatterjee and
                  Sumanta Ghosh and
                  Rohit Gurjar and
                  Roshan Raj and
                  Thomas Thierauf},
  title        = {Bipartite Matching is in {NC}},
  journal      = {Electron. Colloquium Comput. Complex.},
  volume       = {{TR26}-100},
  eid          = {{TR26-100}},
  year         = {2026},
  url          = {https://eccc.weizmann.ac.il/report/2026/100},
  eprinttype   = {ECCC},
  eprint       = {TR26-100},
  bibsource    = {dblp computer science bibliography, https://dblp.org}
}

@article{Koiran12,
  author       = {Pascal Koiran},
  title        = {{Arithmetic circuits: The chasm at depth four gets wider}},
  journal      = {Theor. Comput. Sci.},
  volume       = {448},
  pages        = {56--65},
  year         = {2012},
  url          = {https://doi.org/10.1016/j.tcs.2012.03.041},
  doi          = {10.1016/J.TCS.2012.03.041},
  bibsource    = {dblp computer science bibliography, https://dblp.org}
}

@article{MS01,
  author       = {Ketan Mulmuley and
                  Milind A. Sohoni},
  title        = {{Geometric Complexity Theory {I:} An Approach to the {P} vs. {NP} and
                  Related Problems}},
  journal      = {{SIAM} J. Comput.},
  volume       = {31},
  number       = {2},
  pages        = {496--526},
  year         = {2001},
  url          = {https://doi.org/10.1137/S009753970038715X},
  doi          = {10.1137/S009753970038715X},
  bibsource    = {dblp computer science bibliography, https://dblp.org}
}

@inproceedings{Yehudayoff19,
  author       = {Amir Yehudayoff},
  editor       = {Moses Charikar and
                  Edith Cohen},
  title        = {Separating monotone {VP} and {VNP}},
  booktitle    = {Proceedings of the 51st Annual {ACM} {SIGACT} Symposium on Theory
                  of Computing, {STOC} 2019, Phoenix, AZ, USA, June 23-26, 2019},
  pages        = {425--429},
  publisher    = {{ACM}},
  year         = {2019},
  url          = {https://doi.org/10.1145/3313276.3316311},
  doi          = {10.1145/3313276.3316311},
  bibsource    = {dblp computer science bibliography, https://dblp.org}
}

@article{Kalorkoti85,
  author       = {K. Kalorkoti},
  title        = {A Lower Bound for the Formula Size of Rational Functions},
  journal      = {{SIAM} J. Comput.},
  volume       = {14},
  number       = {3},
  pages        = {678--687},
  year         = {1985},
  url          = {https://doi.org/10.1137/0214050},
  doi          = {10.1137/0214050},
  bibsource    = {dblp computer science bibliography, https://dblp.org},
  note ={Conference version appeared in ICALP 1982.}
}

@inproceedings{Nisan91,
  author       = {Noam Nisan},
  editor       = {Cris Koutsougeras and
                  Jeffrey Scott Vitter},
  title        = {Lower Bounds for Non-Commutative Computation (Extended Abstract)},
  booktitle    = {Proceedings of the 23rd Annual {ACM} Symposium on Theory of Computing,
                  May 5-8, 1991, New Orleans, Louisiana, {USA}},
  pages        = {410--418},
  publisher    = {{ACM}},
  year         = {1991},
  url          = {https://doi.org/10.1145/103418.103462},
  doi          = {10.1145/103418.103462},
  bibsource    = {dblp computer science bibliography, https://dblp.org}
}

@article{Zannier98,
title = {{Polynomials Modulo p Whose Values Are Squares
(Elementary Improvements on Some Consequences of Weil’s
Bounds).}},
author = {Umberto Zannier},
journal = {L'Enseignement Mathematique},
volume = {44},
year = {1998}
}

@article{CW07,
  author       = {Qi Cheng and
                  Daqing Wan},
  title        = {{On the List and Bounded Distance Decodability of Reed-Solomon Codes}},
  journal      = {{SIAM} J. Comput.},
  volume       = {37},
  number       = {1},
  pages        = {195--209},
  year         = {2007},
  url          = {https://doi.org/10.1137/S0097539705447335},
  doi          = {10.1137/S0097539705447335},
  bibsource    = {dblp computer science bibliography, https://dblp.org}
}

@article{GV05,
  author       = {Venkatesan Guruswami and
                  Alexander Vardy},
  title        = {{Maximum-likelihood decoding of Reed-Solomon codes is NP-hard}},
  journal      = {{IEEE} Trans. Inf. Theory},
  volume       = {51},
  number       = {7},
  pages        = {2249--2256},
  year         = {2005},
  url          = {https://doi.org/10.1109/TIT.2005.850102},
  doi          = {10.1109/TIT.2005.850102},
  bibsource    = {dblp computer science bibliography, https://dblp.org},
  note = {Conference version appeared in SODA 2005}
}

@article{GRS00,
  author       = {Oded Goldreich and
                  Ronitt Rubinfeld and
                  Madhu Sudan},
  title        = {Learning Polynomials with Queries: The Highly Noisy Case},
  journal      = {{SIAM} J. Discret. Math.},
  volume       = {13},
  number       = {4},
  pages        = {535--570},
  year         = {2000},
  url          = {https://doi.org/10.1137/S0895480198344540},
  doi          = {10.1137/S0895480198344540},
  bibsource    = {dblp computer science bibliography, https://dblp.org},
  note ={Conference version appeared in FOCS 1995}
}

@article{Sudan97,
  author       = {Madhu Sudan},
  title        = {{Decoding of Reed Solomon Codes beyond the Error-Correction Bound}},
  journal      = {J. Complex.},
  volume       = {13},
  number       = {1},
  pages        = {180--193},
  year         = {1997},
  url          = {https://doi.org/10.1006/jcom.1997.0439},
  doi          = {10.1006/JCOM.1997.0439},
  bibsource    = {dblp computer science bibliography, https://dblp.org}
}

@article{Weil41,
 ISSN = {00278424, 10916490},
 URL = {http://www.jstor.org/stable/86919},
 author = {André Weil},
 journal = {Proceedings of the National Academy of Sciences of the United States of America},
 number = {7},
 pages = {345--347},
 publisher = {National Academy of Sciences},
 title = {{On the Riemann Hypothesis in Function-Fields}},
 urldate = {2026-12-08},
 volume = {27},
 year = {1941}
}

@article{KR14,
  title={The variance of the number of prime polynomials in short intervals and in residue classes},
  author={Keating, Jonathan P and Rudnick, Ze{\'e}v},
  journal={International Mathematics Research Notices},
  volume={2014},
  number={1},
  pages={259--288},
  year={2014},
  publisher={OUP},
  url={https://arxiv.org/abs/1204.0708},
}

@inproceedings{KayalLSS14,
  author       = {Neeraj Kayal and
                  Nutan Limaye and
                  Chandan Saha and
                  Srikanth Srinivasan},
  editor       = {David B. Shmoys},
  title        = {Super-polynomial lower bounds for depth-4 homogeneous arithmetic formulas},
  booktitle    = {Symposium on Theory of Computing, {STOC} 2014, New York, NY, USA,
                  May 31 - June 03, 2014},
  pages        = {119--127},
  publisher    = {{ACM}},
  year         = {2014},
  url          = {https://doi.org/10.1145/2591796.2591823},
  doi          = {10.1145/2591796.2591823},
  bibsource    = {dblp computer science bibliography, https://dblp.org}
}

@inproceedings{GST20,
  author       = {Nikhil Gupta and
                  Chandan Saha and
                  Bhargav Thankey},
  editor       = {Shubhangi Saraf},
  title        = {A Super-Quadratic Lower Bound for Depth Four Arithmetic Circuits},
  booktitle    = {35th Computational Complexity Conference, {CCC} 2020, Saarbr{\"{u}}cken,
                  Germany (Virtual Conference), July 28-31, 2020},
  series       = {LIPIcs},
  volume       = {169},
  pages        = {23:1--23:31},
  publisher    = {Schloss Dagstuhl - Leibniz-Zentrum f{\"{u}}r Informatik},
  year         = {2020},
  url          = {https://doi.org/10.4230/LIPIcs.CCC.2020.23},
  doi          = {10.4230/LIPICS.CCC.2020.23},
  bibsource    = {dblp computer science bibliography, https://dblp.org}
}

@inproceedings{KayalSS14,
  author       = {Neeraj Kayal and
                  Chandan Saha and
                  Ramprasad Saptharishi},
  editor       = {David B. Shmoys},
  title        = {A super-polynomial lower bound for regular arithmetic formulas},
  booktitle    = {Symposium on Theory of Computing, {STOC} 2014, New York, NY, USA,
                  May 31 - June 03, 2014},
  pages        = {146--153},
  publisher    = {{ACM}},
  year         = {2014},
  url          = {https://doi.org/10.1145/2591796.2591847},
  doi          = {10.1145/2591796.2591847},
  bibsource    = {dblp computer science bibliography, https://dblp.org}
}

@book{GathenG03,
  author    = {Joachim von zur Gathen and
               J{\"{u}}rgen Gerhard},
  title     = {Modern computer algebra {(2.} ed.)},
  publisher = {Cambridge University Press},
  year      = {2003}
}

@book{Apostol1976,
  author    = {Apostol, Tom M.},
  title     = {Introduction to Analytic Number Theory},
  series    = {Undergraduate Texts in Mathematics},
  publisher = {Springer-Verlag},
  address   = {New York},
  year      = {1976},
  isbn      = {978-0-387-90163-3}
}

@book{lidl1997finite,
  author    = {Lidl, Rudolf and Niederreiter, Harald},
  title     = {Finite Fields},
  edition   = {2nd},
  series    = {Encyclopedia of Mathematics and its Applications},
  volume    = {20},
  publisher = {Cambridge University Press},
  address   = {Cambridge},
  year      = {1997},
  isbn      = {978-0-521-39231-0}
}

@article{Wan1997,
  author    = {Wan, Daqing},
  title     = {Generators and irreducible polynomials over finite fields},
  journal   = {Mathematics of Computation},
  volume    = {66},
  number    = {219},
  pages     = {1195--1212},
  year      = {1997},
  doi       = {10.1090/S0025-5718-97-00835-1}
}

@incollection{Valiant1992,
  author    = {Valiant, Leslie G.},
  title     = {Why is Boolean complexity theory difficult?},
  booktitle = {Boolean Function Complexity},
  editor    = {Paterson, M. S.},
  series    = {London Mathematical Society Lecture Note Series},
  volume    = {169},
  pages     = {84--94},
  publisher = {Cambridge University Press},
  year      = {1992}
}

@misc{alpoge2026grh,
  author       = {Alp{\"o}ge, Levent and {Anthropic}},
  title        = {{A Lean-Formalized Proof of the Generalized Riemann Hypothesis for Dirichlet $L$-functions}},
  year         = {2026},
  month        = nov,
  howpublished = {Online note and Lean 4 formalization, \url{https://alpo.ge}},
  note         = {Accessed: 2026-11-30}
}

@article{ReedSolomon60,
  title={Polynomial Codes Over Certain Finite Fields},
  author={Reed, Irving S. and Solomon, Gustave},
  journal={Journal of the Society for Industrial and Applied Mathematics},
  volume={8},
  number={2},
  pages={300--304},
  year={1960},
  publisher={SIAM},
  doi={10.1137/0108018}
}

@article{HopcroftK73,
  author       = {John E. Hopcroft and
                  Richard M. Karp},
  title        = {An n\({}^{\mbox{5/2}}\) Algorithm for Maximum Matchings in Bipartite
                  Graphs},
  journal      = {{SIAM} J. Comput.},
  volume       = {2},
  number       = {4},
  pages        = {225--231},
  year         = {1973},
  url          = {https://doi.org/10.1137/0202019},
  doi          = {10.1137/0202019},
  bibsource    = {dblp computer science bibliography, https://dblp.org}
}

@article{GuruswamiS99,
  author       = {Venkatesan Guruswami and
                  Madhu Sudan},
  title        = {{Improved decoding of Reed-Solomon and algebraic-geometry codes}},
  journal      = {{IEEE} Trans. Inf. Theory},
  volume       = {45},
  number       = {6},
  pages        = {1757--1767},
  year         = {1999},
  url          = {https://doi.org/10.1109/18.782097},
  doi          = {10.1109/18.782097},
  bibsource    = {dblp computer science bibliography, https://dblp.org}
}

@article{FF56,
  title={{A simple algorithm for finding maximal network flows and an application to the Hitchcock problem}},
  author={Ford Jr, Lester R and Fulkerson, Delbert R},
  journal={Canadian journal of Mathematics},
  volume={8},
  pages={399--404},
  year={1956},
  publisher={Cambridge University Press},
  doi={10.4153/CJM-1956-045-5}
}

@article{Kuhn1955,
  author  = {Kuhn, Harold W.},
  title   = {{The Hungarian Method for the Assignment Problem}},
  journal = {Naval Research Logistics Quarterly},
  volume  = {2},
  number  = {1--2},
  pages   = {83--97},
  year    = {1955},
  doi     = {10.1002/nav.3800020109}
}

@article{Petersen2001,
    author = {Petersen, Kyle},
    title = {Polynomials Over Finite Fields Whose Values Are Squares},
    journal = {Rose-Hulman Undergraduate Mathematics Journal},
    volume = {2},
    number = {1},
    year = {2001},
    url = {https://scholar.rose-hulman.edu/rhumj/vol2/iss1/3}
}
\bibliographystyle{alpha}

\appendix
\section{Algebraic preliminaries} \label{appendix: alg prelim}
This section includes all the algebraic preliminaries required for the proof of Lemmas \ref{lem: irreducible interpolation lemma}, \ref{lem: square-test}, and \ref{lem: nonsquare-bound}.

\subsection{Rings and fields}\label{subsubsec: RIngs and fields}
The first fact in this section is about finite fields. 
\begin{fact}\label{fact: Fq* is cyclic}
    Let $\F_q$ be a finite field. Then, $q = p^k$ where $p\in \N$ is a prime number and $k\in \N, k\geq 1$. Further, $\F_q^*$ is a cyclic group with respect to multiplication, i.e., there exists a generator $g\in \F_q^*$ such that for every $a\in \F_q^*$, $a = g^\ell$ for some $\ell \in \N$.
\end{fact}

Let $f\in \F_q[z]$ be a polynomial. Then, the \emph{ideal} of $\F_q[z]$ generated by $f$, denoted as $(f)$, is defined as $(f) = \{f\cdot g\,:\, g\in \F_q[z]\}$. The \emph{quotient ring modulo $f$}, denoted as $\F_q[z]/ (f)$, is defined as follows
\[
    \F_q[z]/(f):= \{[g]_f\, :\, g\in \F_q[z]\},
\]
where $[g]_f:= \{g + h\, : \, h\in (f)\}$ is the coset of $(f)$ in $\F_q[z]$. It follows that $\left(\F_q[z]/(f), +, \cdot\right)$ forms a ring. If a non-constant $f$ is not irreducible over $\F_q$, then $\F_q[z]/(f)$ is not an integral domain, i.e., there exist non-zero elements in $\F_q[z]/(f)$ whose product is equal to 0. The following easy-to-prove fact talks about invertible elements in $\F_q[z]/(f)$ and will be helpful in the proof of Lemma \ref{lem: irreducible interpolation lemma} given in Appendix \ref{sec: Proof of Irreducibilty Interpolation lemma}. 

\begin{fact}\label{fact: the set GM}
    Let $M\in \F_q[z]$ be a monic polynomial\footnote{Recall that a polynomial is monic if the coefficient of its highest degree monomial is 1.} and $G_M:= \left(\F_q[z]/(M)\right)^*$ be the set of all invertible elements in $\F_q[z]/(M)$. Then,
    \[
       G_M = \{g \in \F_{q}[z]_{< \deg M}\, :\, \gcd(g,M) = 1\}.
    \]

Furthermore, $G_M$ is a group with respect to polynomial multiplication modulo $M$.
\end{fact}

The fact below upper bounds the number of monic irreducible polynomials of a certain degree over a finite field. 

\begin{fact}[Chapter 3 of \cite{lidl1997finite}]\label{fact: ub on monic irreducibles of deg r over Fq}
    Let $\F_q$ be a finite field and $r\in \N$. Then, there are at most $\frac{q^r}{r}$ monic irreducible polynomials of degree exactly $r$ over $\F_q$.
\end{fact}

\subsection{Multiplicative, Dirichlet and quadratic characters}\label{subsubsec: characters}

\begin{definition}[Multiplicative characters]\label{def: character}
    Let $(G,\cdot)$ be a group. Then, a multiplicative character on $G$ is a group homomorphism $\chitilde: G \to \C^{*}$, where $\C^* = \C\setminus \{0\}$. 
\end{definition}

An example of a multiplicative character is the map $\chitilde: \GL_{n}(\R) \to \C^*$ defined as $\chitilde(A) := \det(A)$ for every $A \in GL_n(\R)$, where $GL_{n}(\R)$ is the set of all invertible $n\times n$ matrices over $\R$. It follows from the definition of characters that for every $g_1,g_2\in G$, $\chitilde(g_1\cdot g_2) = \chitilde(g_1)\chitilde(g_2)$ and $\chitilde(1_G) = 1$, where $1_G$ is the identity of $G$, and for every $g\in G$, $\chitilde(g)^{-1} = \chitilde(g^{-1})$. 

\begin{claim}\label{clm: conjugate of chi(x)}
         Let $G$ be a finite group and $\chitilde$ be a multiplicative character on $G$. Then, for every $g\in G$, $|\chitilde(g)| = 1$ and $ \overline{\chitilde(g)} = \chitilde(g)^{-1}$, where $\overline{\chitilde(g)}$ is the complex conjugate of $\chitilde(g)$. \footnote{Let $c:=a + \iota b \in \C$ be a complex number. Then recall that the conjugate of $c$ is $ \overline{c} := a - \iota b$ and the modulus of $c$ is $|c| = \sqrt{a^2+b^2}$.}
\end{claim}
\begin{proof}
    Let $|G| = m$. Then, for every $g\in G$, there exists an $r\in [m]$ such that $g^r = 1$. This implies $\chitilde(g^r) = \chitilde(g)^r = 1$. This means $\chitilde(g)$ is a root of unity, thus, $\abs{\chitilde(g)} = 1$ and $\chitilde(g)^{-1} = \overline{\chitilde(g)}$.
\end{proof}

\begin{fact}[Theorem 6.8 in \cite{Apostol1976}]\label{fact: number of characters on a finite group}
    Let $G$ be a finite commutative group. Then, the number of distinct characters on $G$ is equal to $|G|$.
\end{fact}

\begin{definition}[Order of a multiplicative character]\label{def: order of character}
     Let $\F_q$ be a finite field and $\varphi$ be a multiplicative character on $\F_q^{*}$. Then, the order of $\varphi$, denoted $\text{order}(\varphi)$, is the smallest positive integer $r$ such that $\varphi(x)^r = 1$ for every $x\in \F_q^*$.
\end{definition}
Let $M\in \F_q[z]$, $M \neq 0$. By Fact \ref{fact: the set GM}, $G_M = (\F_q[z]/(M))^*$ is the set of all polynomials of degree $< \deg(M)$ and coprime to $M$ in $\F_q[z]$, and a group with respect to multiplication modulo $M$. In the following definition, we extend a character (Definition \ref{def: character}) of $G_M$ to $\F_q[z]/(M)$. 
\begin{definition}[Dirichlet character modulo $M$]\label{def: Dirichlet character}
     Let $M\in \F_q[z]$ be a non-zero polynomial and $\chitilde: G_M \to \C^*$ be a character on $G_M$. A Dirichlet character modulo $M$ is a function $\chi: \F_q[z]/(M) \to \C$ that extends $\chitilde$ as follows: for every $H\in \F_q[z]/(M)$,
     \[
    \chi(H) := \begin{cases} 
            \chitilde(H) & \text{if }    \gcd(H,M)=1, \\
            0   & \text{ otherwise}.  
        \end{cases}
     \]
 \end{definition}

 Let $G,H\in \F_q[z]$ be arbitrary. Observe that if $G-H \in (M)$ then $\chi(G) = \chi(H)$. Further, $\chi(G\cdot H) = \chi(G)\chi(H)$. It is not hard to see that the number of Dirichlet characters is the same as the number of multiplicative characters on $(\F_q[z]/(M))^*$, which is by Fact \ref{fact: number of characters on a finite group}, equal to $\abs{(\F_q[z]/(M))^*}$. We classify Dirichlet characters as follows. 

 \begin{definition}[Principal and non-principal character]\label{def: Principal character}
     The principal character is a Dirichlet character modulo $M$ defined as $\chi_0:\F_q[z]/(M)\to \C$ such that for every $H\in G_M,$ $\chi_0(H) = 1$ and for every $G\in (\F_q[z]/(M)), G\notin G_M$,  $\chi_0(G) = 0$. Every Dirichlet character other than $\chi_0$ is called non-principal. 
 \end{definition}

The following special type of multiplicative character will play an important role in the proof of Lemmas \ref{lem: square-test} and \ref{lem: nonsquare-bound}.

\begin{definition}[Quadratic character]\label{def: quadratic character}
Let $\F_q$ be a finite field, where $q\in \N$ is odd. The quadratic character $\chi_2$ on $\F_q$ is a map $\chi_2: \F_q\to \{0,1,-1\}$ defined as follows 
 \begin{equation}\label{eq: quadratic character}
    \chi_2(a) := \begin{cases} 
             0 &  \text{if }  a = 0 \\
             1   & \text{ if $a\neq 0, a$ is a square in } \F_q^*\\
             -1 & \text{ if $a$ is a non-square in } \F_q^*
        \end{cases}
 \end{equation}
\end{definition}
Every non-zero $a\in \F_q$ satisfying $\chi_2(a) = 1$ is called a \emph{quadratic residue} and every $a\in \F_q$ such that $\chi_2(a) =-1$ is called a \emph{quadratic non-residue}. It is not difficult to verify that $\chi_2$ restricted to $\F_q^*$ is a multiplicative character. The observation below follows from the definition of $\chi_2$. 

\begin{observation}\label{obs: order of chi2 is 2}
     Let $\F_q$ be a finite field, where $q$ is odd, and $\chi_2:\F_q\to \{0,1,-1\}$ be the quadratic character of $\F_q$. Then, order$(\chi_2) = 2$.
 \end{observation}
\section{Proof of Lemma \texorpdfstring{\ref{lem: irreducible interpolation lemma}}{1}: interpolation of irreducibles}\label{sec: Proof of Irreducibilty Interpolation lemma}

In the lemma, we are given $D$ distinct elements $a_1,\ldots, a_D\in \F_q$ and we want to show that for every $v_1,\ldots, v_D\in \F_q^*$, there exists a monic irreducible polynomial $Q\in \F_q[z]$ of degree $L \geq 2D+2$ such that $Q(a_i) = v_i$ for every $i\in [D]$. Without the requirement that $Q$ be irreducible, this problem is just polynomial interpolation; enforcing irreducibility, however, makes the problem substantially more challenging. The proof of Lemma \ref{lem: irreducible interpolation lemma} is based on characters (Definition \ref{def: character}). We establish the required background before furnishing the formal details of the proof.

\subsection{Setup for the proof}

\subsubsection{Residue classes}\label{subsubsec: Dirichlet character}
Let $M:= \prod_{i\in [D]} (z-a_i)$, where $a_1,\ldots, a_D \in \F_q$ are the distinct $D$ elements of $\F_q$ given in the statement of Lemma \ref{lem: irreducible interpolation lemma}.
 Let $G_M = (\F_q[z]/(M))^{*}$ be the set of invertible elements of the quotient ring $\F_q[z]/(M)$, where $(M)$ is the ideal in $\F_q[z]$ generated by $M$ (see Appendix \ref{subsubsec: RIngs and fields}). By Fact \ref{fact: the set GM}, $(\F_q[z]/(M))^{*}$ is the set of polynomials in $\F_q[z]$ of degree less than that of $M$ and are coprime to $M$. We denote $|G_M|$ by $\Phi_M$ \footnote{This notation is inspired from the Euler totient function's value of an $n\in \N$, which counts the number of natural numbers $k$ such that $k < n$ and $k$ is coprime to $n$.}. As $M = \prod_{i\in [D]} (z-a_i)$, it follows from the Chinese remainder theorem that $\F_q[z]/(M)$ is isomorphic as a ring to $\F_q[z]/(z-a_1)\oplus\cdots \oplus \F_q[z]/(z-a_D)$. Hence, $\Phi_M = \prod_{i\in [D]} |(\F_q[z]/(z-a_i))^{*}|$, and it is easy to show that $|(\F_q[z]/(z-a_i))^{*}| = (q-1)$, which implies $\Phi_M = (q-1)^D$.

 \subsubsection{Three important counting formulas}\label{subsubsec: 3 counting formulas}

 We start this section with the following definition, which appears in \cite{KR14}.

 \begin{definition}[Von-Mangoldt weight of a polynomial]\label{def: Lambda(F)}
     Let $F\in \F_q[z]$ be a monic polynomial. Then, the Von-Mangoldt weight of $F$, denoted as $\Lambda(F)$, is defined as follows
      \[
    \Lambda(F) := \begin{cases} 
            \deg Q & \text{if }    F = Q^j \text{ for some irreducible $Q\in \F_q[z]$ and } j\in \N, j\geq 1 \\
            0   & \text{ otherwise}.  
        \end{cases}
     \]
 \end{definition}

 $\Lambda(F)$ can be defined for any polynomial, but we only require it for monic polynomials in $\F_q[z]$. 

 \begin{fact}\label{clm: sum of Lambda(F) = qn}
     Let $\F_q$ be a finite field and $n\in \N$. Then,
     \[
        \sum_{\substack{F\in \F_q[z],\;\deg(F) = n\\ F \text{ is monic}}} \Lambda(F)= q^n.
     \]
 \end{fact}
\begin{proof}
    Note that $\Lambda (F)$ is non-zero if and only if $F = Q^{d}$ such that $\deg(Q)d = n$ and $Q$ is irreducible. Fix $d$ and let the number of monic irreducible polynomials of degree $\frac{n}{d}$ be $\psi_q(\frac{n}{d})$, then  
    \[        \sum_{\substack{F\in \F_q[z],\;\deg(F) = n\\ F \text{ is monic}}} \Lambda(F) = \sum_{d | n} \frac{n}{d}\psi_q\left(\frac{n}{d}\right)  = q^n.
\]
where the first equality follows because for a fixed $d$ we have $\Lambda(Q^d) = \mathsf{deg}(Q) = \frac{n}{d}$, and the last equality follows from a standard result on irreducible polynomials over finite fields; see, for example, Corollary 3.21 in \cite{lidl1997finite}.
\end{proof}
 The next two facts are about Dirichlet characters (Definition \ref{def: Dirichlet character}). 

 \begin{fact}[Orthogonality of characters \cite{KR14}]\label{clm: orthogonality of characters}
     Let $M\in \F_q[z]$ be a monic polynomial. Let $\Phi_M$ be the size of $(\F_q[z]/(M))^*$. Then, for every $C\in \F_q[z]$ such that $\gcd(C,M) = 1$, for every $F\in \F_q[z],$ 
     \begin{equation} \label{eq: orthogonality of characters  = 1 F = C mod M}
        \frac{1}{\Phi_M}\cdot \left( \sum_{\substack{\chi: \chi \text{is a Dirichlet}\\ \text{character modulo } M}} \overline{\chi(C)} \cdot \chi(F)\right) = \mathbb{1}_{F = \CmodM},
     \end{equation}
 \end{fact}
 where $\overline{\chi(C)}$ is the conjugate of the complex number $\chi(C)$ and $\mathbb{1}_{F = \CmodM}$ is the indicator function defined as follows
 \begin{equation} \label{eq: 1 F = G mod M}
     \mathbb{1}_{F = \CmodM} :=\begin{cases} 
            1 & \text{if }    F = \CmodM, \\
            0   & \text{ otherwise}.  
        \end{cases}
 \end{equation}
 
The following fact about non-principal characters modulo $M$ (Definition \ref{def: Principal character}) can be found in Equation (3.33) of \cite{KR14}.
\begin{fact}[Non-principal characters and Von-Mangoldt weights \cite{KR14}]\label{clm: third counting formula}
    Let $M\in \F_q[z]$ be a monic polynomial of degree $D$. For every non-principal Dirichlet character $\chi$ modulo $M$ and $n \in \N$, the following formula holds.
    \[
        \left| \sum_{\substack{F\in \F_q[z] \text{ monic },\\ \deg(F) = n}} \Lambda(F) \chi (F) \right| \leq (D-1)q^{\frac{n}{2}}.
    \]
\end{fact}

\subsection{Proof of Lemma \texorpdfstring{\ref{lem: irreducible interpolation lemma}}{1}: existence and construction of \texorpdfstring{$Q$}{Q}}\label{subsec: Proof of Irreducible interpolation lemma}

\subsubsection{Existence of irreducible \texorpdfstring{$Q$}{Q}} \label{subsubsec: monic irreducible Q existence}

We first recall the parameters of Lemma \ref{lem: irreducible interpolation lemma}. We have $D,L,q \in \N$ such that $D\geq 1, L\geq 2D+2$ and $q\geq D+2$ is a power of a prime number. We want to prove that for every pairwise distinct elements $a_1,\ldots, a_D \in \F_q$ and every $v_1,\ldots, v_D\in \F_q^*$, there exists a monic \underline{irreducible} degree-$L$ polynomial $Q\in \F_q[z]$ such that for every $i\in [D], Q(a_i) = v_i$. If we did not have the irreducibility constraint, then it is an easy-to-accomplish task using any univariate polynomial interpolation technique, such as Lagrange's interpolation yielding a polynomial of degree at most $D-1$. Let $\pi(n,M,C)$ be defined as the number of monic irreducible polynomials of degree $n$ in the equivalence class $\CmodM$ in $\F_q[z]/(M)$ for certain specifically chosen univariates $M,C \in \F_q[z]$. The crux of proving Lemma \ref{lem: irreducible interpolation lemma} lies in guaranteeing the existence of $Q$ over the base field $\F_q$ by establishing a lower bound on $\pi(n,M,C)$. We accomplish this using Dirichlet characters (Definition \ref{def: Dirichlet character}) and the three counting formulas given in the previous section. Our proof also relies on the polynomial obtained by applying Lagrange's interpolation to $(a_1,v_1),\ldots, (a_D,v_D)$. 

Let $M(z):= \prod_{i\in [D]} (z - a_i)$ and $C\in \F_q[z]$ be the unique polynomial of degree less than $D$ satisfying $C(a_i) = v_i$ for every $i\in [D]$. Then, by Lagrange's interpolation,
\[
       C(z) = \sum_{i\in [D]} v_i \cdot \prod_{j\in [D]\setminus\{i\}} \frac{z - a_j}{a_i - a_j}. 
\]
Let $F\in \F_q[z]$ be an arbitrary polynomial satisfying $F(a_i) = v_i$ for every $i\in [D]$. Then, it follows that $F = \CmodM$ because $(F-C)(a_i) = 0$ for every $i\in [D]$, which implies $(z-a_i)| (F-C)$. As $v_i\neq 0$ for every $i\in [D]$, it follows that $\gcd(C,M) = 1$. Our goal is to establish a lower bound for $\pi(n,M,C)$. Recall $G_M = \left(\F_q[z]/(M)\right)^*$ and $\Phi_M = |G_M|$. As noted in Appendix \ref{subsubsec: Dirichlet character}, $\Phi_M = (q-1)^D$ by using Chinese remaindering. Consider the following important parameter, which will be crucial in our analysis. Let 
\begin{equation*}
    \Psi(n,M,C):= \sum_{\substack{\text{monic } F \in \F_q[z]\\ \deg(F) = n, F = \CmodM}} \Lambda(F),
\end{equation*}
where $\Lambda(F)$ is described in Definition \ref{def: Lambda(F)}. Observe that $\Psi(n,M,C)$ is a non-negative integer. It follows from Fact \ref{clm: sum of Lambda(F) = qn} that $\Psi(n,M,C)\leq q^n$. Recall the indicator function $\mathbb{1}_{F = \CmodM}$ defined in Equation \eqref{eq: 1 F = G mod M}. Then, the above equation can be rewritten as
\begin{equation} \label{eq: Psi(n,F,C)}
    \Psi(n,M,C):= \sum_{\substack{\text{monic } F \in \F_q[z]\\ \deg(F) = n}} \Lambda(F) \cdot \mathbb{1}_{F = \CmodM}.
\end{equation}
We first show a lower bound on $\Psi(n,M,C)$. On substituting the value of $\mathbb{1}_{F = \CmodM}$ from Equation \eqref{eq: orthogonality of characters  = 1 F = C mod M} given in Fact \ref{clm: orthogonality of characters}, we get
\begin{equation}\label{eq: simplification of Psi(n,M,C)}
\begin{split}
   \Psi(n,M,C) & = \sum_{\substack{\text{monic }F\in \F_q[z], \\ \deg(F) = n}} \Lambda(F) \cdot \frac{1}{\Phi_M} \left(\sum_{\chiM} \overline{\chi(C)} \cdot \chi(F)\right). \\ 
   & = \frac{1}{\Phi_M} \sum_{\substack{\text{monic } F\in \F_q[z]\\ \deg(F) = n}} \left(\sum_{\chiM} \Lambda(F) \overline{\chi(C)}\cdot \chi(F)\right)\\
   & = \frac{1}{\Phi_M} \sum_{\chiM} \overline{\chi(C)}\left(\sum_{\substack{\text{monic } F\in \F_q[z]\\ \deg(F) = n}}\Lambda(F) \chi(F) \right). 
\end{split}
\end{equation}
Here, in the subscript of the outer summation, $\chiM$ means the sum over the Dirichlet characters $\chi$ modulo $M$. We separately analyse the inner summation of the last expression in Equation \eqref{eq: simplification of Psi(n,M,C)} for the principal character $\chi_0$ modulo $M$  and non-principal characters. Definition \ref{def: Principal character} implies that for every $F\in \F_q[z]$, if $\gcd(F,M) = 1$ then $\chi_0(F) = 1$, otherwise $\chi_0(F) = 0$. Thus,
\begin{equation}\label{eq: chi0(C)}
     \chi_0(C) = \overline{\chi_0(C)} = 1.
\end{equation}
This implies that 
\begin{equation}\label{eq: sum wrt principal characters}
    \begin{split}
        \sum_{\substack{\text{monic } F\in \F_q[z]\\ \deg(F) = n}}\Lambda(F) \cdot \chi_0(F) & =  \left(\sum_{\substack{\text{monic } F\in \F_q[z]\\ \deg(F) = n, \gcd(F,M) = 1}} \Lambda(F)\right)\\
        & = \left(\sum_{\substack{\text{monic } F\in \F_q[z]\\ \deg(F) = n}}\Lambda(F)\right) - \left(\sum_{\substack{\text{monic } F\in \F_q[z]\\ \deg(F) = n, \gcd(F,M) \neq 1}} \Lambda(F)\right)\\
        & = q^n - \left(\sum_{\substack{F = (z-a_i)^n\\ \text{ for some } i\in [D]}} \Lambda(F) \right) (\text{by Fact \ref{clm: sum of Lambda(F) = qn} and Definition \ref{def: Lambda(F)}})\\
        & = q^n - D \quad (\text{by Definition \ref{def: Lambda(F)}}).
     \end{split}
\end{equation}
As every character modulo $M$ is either principal or non-principal, by substituting Equations \eqref{eq: sum wrt principal characters} and \eqref{eq: chi0(C)} in Equation \eqref{eq: simplification of Psi(n,M,C)}, we get the following, where the outer summation is over all non-principal Dirichlet characters modulo $M$
\begin{equation}\label{eq: simplifying chi0 in Psi(n,M,C}
    \Psi(n,M,C) = \frac{q^n - D}{\Phi_M} + \frac{1}{\Phi_M} \sum_{\substack{\chiM,\\ \chi \neq \chi_0}} \overline{\chi(C)} \cdot \left(\sum_{\substack{\text{monic } F\in \F_q[z]\\ \deg(F) = n}} \Lambda(F) \chi(F)\right).
\end{equation}
It follows from the triangle inequality on the modulus of complex numbers that
\begin{equation}\label{eq: sum wrt non-principal chi}
    \begin{split}
    \left| \sum_{\substack{\chiM,\\ \chi \neq \chi_0}} \overline{\chi(C)} \cdot \left(\sum_{\substack{\text{monic } F\in \F_q[z]\\ \deg(F) = n}} \Lambda(F) \chi(F)\right) \right| &\leq \sum_{\substack{\chiM,\\ \chi \neq \chi_0}} |\overline{\chi(C)}| \cdot  \left|\sum_{\substack{\text{monic } F\in \F_q[z]\\ \deg(F) = n}} \Lambda(F) \chi(F)\right|\\
    &= \sum_{\substack{\chiM,\\ \chi \neq \chi_0}}    \left|\sum_{\substack{\text{monic } F\in \F_q[z]\\ \deg(F) = n}} \Lambda(F) \chi(F)\right|\\
    &\leq (\Phi_M - 1)\cdot (D-1) q^{\frac{n}{2}} \quad \text{(by Fact \ref{clm: third counting formula} and Fact \ref{fact: number of characters on a finite group})}\\
    &\leq \Phi_M (D-1) q^{\frac{n}{2}}.
    \end{split}
\end{equation}
The first equality in the above chain follows from Definition \ref{def: Dirichlet character} and Claim \ref{clm: conjugate of chi(x)} as $|\overline{\chi(C)}| = 1$ for every non-principal Dirichlet character $\chi$ modulo $M$. It follows from Equation \eqref{eq: simplifying chi0 in Psi(n,M,C} and Equation \eqref{eq: sum wrt non-principal chi} that
\begin{equation}\label{eq: lb on Psi(n,M,C)}
    \Psi(n,M,C) \geq \frac{q^n - D}{\Phi_M} - (D-1) q^{\frac{n}{2}}.
\end{equation}
Now, we proceed towards an upper bound on $\Psi(n,M,C)$. Recall that $\pi(n,M,C)$ is defined as the number of monic irreducible polynomials of degree $n$ in the equivalence class $\CmodM$ in $\F_q[z]/(M)$. We know
\begin{equation}\label{eq: Psi(n,M,C) using pi(n,M,C)}
\begin{split}
    \Psi(n,M,C)&= \sum_{\substack{\text{monic } F \in \F_q[z]\\ \deg(F) = n, F = \CmodM}}
    \Lambda(F)\\
    & = \left(\sum_{\substack{\text{monic, irreducible } F \in \F_q[z]\\ \deg(F) = n, F = \CmodM}} \Lambda(F)\right) + \left(\sum_{\substack{\text{monic, reducible } F \in \F_q[z]\\ \deg(F) = n, F = \CmodM}} \Lambda(F)\right)\\
    & = n \cdot \pi(n,M,C) + E, \quad \text{ (by Definition \ref{def: Lambda(F)})}
\end{split}
\end{equation}
where we denote the summation in the second parenthesis as $E$, which means the error term. We now upper bound $E$, which will also give an upper bound on $\Psi(n,M,C).$ Note that
\[
 \begin{split}
     E& \leq \sum_{\substack{\text{monic, reducible } F \in \F_q[z]\\ \deg(F) = n}} \Lambda(F)\\
     & = \sum_{r\in \N, r|n,r<n} r \cdot |\{u\in \F_q[z] \text{ is monic, irreducible} \,:\, \deg(u) = r\}| \quad \text{(follows from Definition \ref{def: Lambda(F)})}\\
     & \leq \sum_{r\in \N, r|n, r<n} q^r \quad \text{ (by Fact \ref{fact: ub on monic irreducibles of deg r over Fq})}\\
     & \leq \sum_{r=1}^{\lfloor \frac{n}{2}\rfloor} q^r \quad \text{(The largest proper divisor of $n$ is at most $\left\lfloor\frac{n}{2}\right\rfloor$) }\\
     & \leq 2\cdot q^{\frac{n}{2}}  \quad \text{($\because$ sum of the geometric series and $q\geq 2$)}.
 \end{split}
\]
Thus, on substituting $E\leq 2\cdot q^{\frac{n}{2}}$ in $\Psi(n,M,C)$ in Equation \eqref{eq: Psi(n,M,C) using pi(n,M,C)}, we get 
\begin{equation} \label{eq: final ub on Psi(n,M,C}
   \Psi(n,M,C) \leq n\cdot \pi(n,M,C)+2q^{\frac{n}{2}}.
\end{equation}
Now, it follows from Equation \eqref{eq: lb on Psi(n,M,C)} and Equation \eqref{eq: final ub on Psi(n,M,C} that 
\begin{equation}\label{eq: n pi(n,M,C)}
 \begin{split}
     n\cdot \pi(n,M,C) &\geq \frac{q^n - D}{\Phi_M} - (D+1) q^{\frac{n}{2}}\\
     & \geq \frac{q^n - D}{q^D} - (D+1) q^{\frac{n}{2}} \quad \text{($\because \Phi_M = (q-1)^{D} \leq (q^D)$ due to Chinese remaindering})\\
     & = q^{n-D} -\left(\frac{D}{q^D} + (D+1)q^{\frac{n}{2}} \right).
 \end{split}
\end{equation}
Thus, we get from Equation \eqref{eq: n pi(n,M,C)} that
\begin{equation}\label{eq: final lb on pi(n,M,C)}
   \pi(n,M,C) \geq \frac{q^{n-D}}{n} \left(1 - \left( \frac{D}{q^n} + \frac{D+1}{q^{\frac{n}{2} - D}}\right) \right).
\end{equation}
Now, we set $n = L$. Since $L\geq 2D+2$ and $q \geq D+2$, we get 
\begin{align*}
    \left( \frac{D}{q^L} + \frac{D+1}{q^{\frac{L}{2} - D}}\right) 
    & \leq \left( \frac{D}{(D+2)^{2D+2}} + \frac{D+1}{(D+2)^{\frac{2D + 2}{2} - D}}\right) \\
        &= \left( \frac{D}{(D+2)^{2D+2}} + \frac{D+1}{D+2}\right) \\
        &< \left( \frac{D}{(D+2)^2} + \frac{D+1}{D+2}\right) \\
        &< \left( \frac{1}{D+2} + \frac{D+1}{D+2}\right) = 1.
\end{align*}

Substituting this into Equation \eqref{eq: n pi(n,M,C)}, we see that $\pi(L,M,C) > 0$. Since $\pi(L,M,C)$ is an integer, we have that $\pi(L,M,C)\geq 1$. Recall that $\pi(L,M,C)$ is the number of monic degree-$L$ irreducible polynomials in the equivalence class $\CmodM$. As $C$ is obtained by interpolating $(a_1,v_1),\ldots, (a_D, v_D)$ and $M = \prod_{i\in [D]} (z-a_i)$, as noted above, every polynomial $f$ in the equivalence class $\CmodM$ satisfies $f(a_i) = v_i$ for every $i\in [D]$. We thus get that there exists an irreducible monic polynomial $Q\in \F_q[z]$ of degree $L$ satisfying $Q(a_i) = v_i$ for every $i\in [D]$. In the following section, we argue that $Q$ can be computed in Las-Vegas polynomial time.

\subsubsection{Randomized (Las-Vegas) construction of the irreducible \texorpdfstring{$Q$}{Q}} \label{subsubsec: monic irreducible Q construction}

In the previous section, a lower bound on $\pi(n,M,C)$, which is the number of monic, degree-$n$, irreducible polynomials $F = C \mod M$, was shown by assuming $q \geq D+2$. This led to the existence of the polynomial $Q$ as in the statement of Lemma \ref{lem: irreducible interpolation lemma}. Assuming $q \geq 3D$, we now show how to construct a monic irreducible, degree $L \geq 2D+2$ polynomial $Q$ satisfying $Q(a_i) = v_i$. Treat the coefficients of $Q$ as variables, with the leading coefficient set to $1$ to ensure $Q$ is monic. The system of linear equations arising from $Q(a_i) = v_i$, where $a_i$'s and $v_i$'s are as in Lemma \ref{lem: irreducible interpolation lemma}, has $D$ equations and $L$ variables over $\F_q$. Since the $a_i$'s are all distinct, all $D$ equations are linearly independent over $\F_q$. As a result, the solution space contains $q^{L-D} \geq q^{D+2}$ many polynomials. Select a polynomial $Q'$ uniformly at random from the solution space. Then, the probability that $Q'$ is irreducible is

\begin{equation*}
\begin{split}
   \frac{ \pi(L,M,C)}{q^{L-D}} &\geq \frac{q^{L-D}}{Lq^{L-D}} \left(1 - \left(\frac{D}{q^L} + \frac{D+1}{q^{L/2 - D}}\right)\right) \quad (\text{ From Equation \eqref{eq: final lb on pi(n,M,C)}}) \\
    &\geq \frac{1}{L} \left(1 - \left(\frac{D}{q^{2D+2}} + \frac{D+1}{q}\right)\right) \quad (\text{ Since } L \geq 2D+2)\\
    &\geq \frac{1}{L} \left(1 - \left(\frac{D}{(3D)^{2D+2}} + \frac{D+1}{3D}\right)\right) \ \ \ (\text{Since } q\geq 3D) \\ 
    &\geq \frac{1}{L} \left(1 - \left(\frac{D}{(3D)^4} + \frac{D+1}{3D}\right)\right) \ \ \ \ \ \ \ (\text{Since } D \geq 1) \\ 
    &= \frac{1}{L} \left(1 - \left(\frac{1}{81D^3} + \frac{1}{3D} + \frac{1}{3}\right)\right) \\ 
    &\geq \frac{26}{81} \frac{1}{L} \ \ \ (\text{Since } D \geq 1)  \\
\end{split}
\end{equation*}
Thus, $Q$ can be constructed by first determining the solution space of the system of linear equations arising from $Q(a_i) = v_i$, sampling a random polynomial $Q'$ from the solution space, and testing $Q'$ for irreducibility; see Chapter 14 of \cite{GathenG03} for irreducibility testing algorithms. The probability that $Q'$ is irreducible is $p \geq \frac{26}{81L}$. If we let $X$ be the random variable corresponding to the number of repetitions, then $\Pr[X = i] = (1-p)^{i-1}p$, where $i \in \N$ and the probability is over the random choices of the algorithm. Note that $X$ is a geometric random variable, implying that the expected number of repetitions $E[X] = \frac{1}{p} \leq \frac{81L}{26} < 4L$. Hence, the expected running time is poly$(D, L, \log q)$.
\section{Proof of Lemma \texorpdfstring{\ref{lem: square-test}}{2}: Square-Value Lemma} \label{sec: Proof of the square value lemma}

The proof of Lemma \ref{lem: square-test} is based on Weil's bound for a sum of characters, which we discuss first and then prove the lemma.

\subsection{Setup for the proof}

Recall the definitions of multiplicative characters (Definition \ref{def: character}) and the order of a multiplicative character (Definition \ref{def: order of character}) from Appendix \ref{subsubsec: characters}.  

\begin{claim}[Weil's bound for multiplicative character]\label{clm: Weil's bound for multiplicative character}
    Let $q\in \N$ be a power of a prime number, $\overline{\F}_q$ be the algebraic closure of $\F_q$, and $\varphi$ be a multiplicative character on $\F_q^{*}$. Let $\chi:\F_q\to \C$ be defined as follows: $\chi(0)=0, \chi(a) = \varphi(a)$ for every $a\in \F_q^*$. Suppose $\text{order}(\varphi) = r > 1$. Let $G\in \F_q[z]$ be monic such that for any $h\in \F_q[z], G \neq h^r$. Let $s$ be the number of distinct roots of $G$ in $\overline{F}_q$. Then, for every $a\in \F_q^*$,
    \[
        \left|\sum_{b\in \F_q} \chi(a\cdot G(b))\right|\leq (s-1)\sqrt{q}.
    \]
\end{claim}

\noindent \textbf{Remark}. Note that the extension of the multiplicative character $\varphi$ is similar to the extension of a Dirichlet character $\tilde{\chi}$, as given in Appendix \ref{appendix: alg prelim}. The extension of $\varphi$ acts on $\F_q$, whereas the extension of $\tilde{\chi}$ acts on $\F_q[z]/(M)$, where $M\in \F_q[z]$ is a monic polynomial. The bounds given in the above claim and Fact \ref{clm: third counting formula} follow from Weil's Riemann Hypothesis for curves over finite fields (see Theorem 5.41 in \cite{lidl1997finite}). 

\subsection*{Quadratic specialisation of Weil's bound}
Let $q\in \N$ be a power of an odd prime and $\chi_2$ be the quadratic character on $\F_q$ (Definition \ref{def: quadratic character}), which is of order $2$ by Observation \ref{obs: order of chi2 is 2}. Let $T\in \F_q[z]$ be monic such that $T$ is not a square of any polynomial in $\F_q[z]$. Then, $T$ has at most $\deg(T)$ distinct roots in $\overline{\F}_q$, the algebraic closure of $\F_q$. Then, applying Claim \ref{clm: Weil's bound for multiplicative character}, we get that for every $c\in \F_q^{*}$,
   \begin{equation}\label{eq: Weil's bound on chi2}
        \left|\sum_{b\in \F_q} \chi_2(c\cdot T(b))\right|\leq (\deg(T)-1)\sqrt{q}.
    \end{equation}
We will see that the proof of Lemma \ref{lem: square-test} follows as a consequence of the bound given in Equation \eqref{eq: Weil's bound on chi2}.

\subsection{The proof}\label{subsec: proof of the sq value lemma}

 Let $p$ be an odd prime number. In this section, we prove that if $\Delta\in \F_p[z]_{< \sqrt{p}}$ is such that for every $a\in \F_p, \Delta(a) = 0$ or $\Delta(a) = b^2$ for some $b\in \F_p$ then $\Delta = h^2$ for some $h\in \F_p[z]$. Let $d:= \deg(\Delta)$. If $\Delta$ is the zero polynomial or $d = 0$, then the lemma holds trivially. Assume that $d\geq 1$. Then, we can express $\Delta$ as follows:
 \begin{equation}\label{eq: decomposition of Delta}
     \Delta = c\cdot H^2 \cdot T,
 \end{equation}
 where $c\in \F_p^*, T\in \F_p[z]$ is a monic and square-free polynomial over $\F_p$, and $H^2$ is the product of all the remaining powers of the irreducible factors of $\Delta$. It is important to note that $H$ and $T$ need not be coprime. We want to show that $T = 1$ and $c$ is a square, which will complete the proof. To show $T=1$, it suffices to show $T \in \F_p$ because $T$ is monic. 

 Suppose $T\not\in \F_p$, then $\deg(T)\geq 1$. Let $\chi_2:\F_p \to \{0,1,-1\}$ be the quadratic character on $\F_p$ (Definition \ref{def: quadratic character}). Then, observe that for every $a\in \F_p$
 \[
    \chi_2(\Delta(a)) := \begin{cases} 
             \chi_2(c\cdot T(a)) &  \text{if }  H(a) \neq 0 \\
             0   & \text{ otherwise}
        \end{cases}
 \]
 Consequently, 
 \begin{equation}\label{eq: sum of chi2(Delta(a))}
   \begin{split}
       \left|\sum_{a\in \F_p} \chi_2(\Delta(a))\right| 
       &=\left|\sum_{a\in \F_p, H(a)\neq 0} \chi_2(c\cdot T(a))\right|\\
       & = \left|\sum_{a\in \F_p} \chi_2(c\cdot T(a)) - \sum_{a\in \F_p, H(a)=0} \chi_2(c\cdot T(a)) \right|\\
       & \leq \left|\sum_{a\in \F_p} \chi_2(c\cdot T(a))\right| + \left|\sum_{a\in \F_p, H(a)=0} \chi_2(c\cdot T(a)) \right| \quad \text{ (by triangle inequality)}.
   \end{split}
 \end{equation}
 Recall that $T$ is monic and square-free and $c\in \F_p^*$. Then, by Claim \ref{clm: Weil's bound for multiplicative character}, we get that 
 \[
   \left|\sum_{a\in \F_p} \chi_2(c\cdot T(a))\right| \leq (\deg(T) - 1) \sqrt{p}. 
 \]
 Further, 
 \[
   \left|\sum_{a\in \F_p, H(a)=0} \chi_2(c\cdot T(a)) \right| \leq \deg(H),
 \]
 where $\deg(H)$ upper bounds the number of roots of $H$. On substituting these two in Equation \eqref{eq: sum of chi2(Delta(a))}, we get
 \[
   \begin{split}
       \left|\sum_{a\in \F_p} \chi_2(\Delta(a))\right| &\leq (\deg(T) - 1)\cdot \sqrt{p} + \deg(H)\\
    & \leq (d-1)\sqrt{p} \quad (\because d = \deg(\Delta) = 2 \deg(H) + \deg(T)  \text{ and } \sqrt{p} > 1).
   \end{split}
 \]
 Recall that $\Delta(a)$ is either 0 or a square in $\F_p^*$ for every $a\in \F_p$, and $\chi_2$ is a quadratic character on $\F_p$, which maps 0 to 0 and every non-zero element to $\pm 1$. As $\Delta$ has at most $d$ roots in $\F_p$, for every $a\in \F_p$, we get
 \[
    \left|\sum_{a\in \F_p} \chi_2(\Delta(a))\right| \geq p-d.
 \]
 By putting together the upper bound and the lower bound on $\left|\sum_{a\in \F_p} \chi_2(\Delta(a))\right|$, we get
 \[
   (p - d) \leq (d-1) \sqrt{p}.
 \]
 By rearranging the terms of this inequality, we get
 \[
     (\sqrt{p} - d)(\sqrt{p}+1)\leq 0,
 \]
 which implies $\sqrt{p}\leq d,$ where $d = \deg(\Delta)$. This contradicts our assumption that $\deg(\Delta) <\sqrt{p}$ in the statement of Lemma \ref{lem: square-test}. Hence, $\deg(T) = 0$, and as $T$ is monic, we get $T=1$. Hence, Equation \eqref{eq: decomposition of Delta} implies
 \[
     \Delta = c\cdot H^2,
 \]
 where $c\in \F_p^*$. Now, we show that $c$ is a square in $\F_p$. As $\deg(H) < \deg(\Delta)< \sqrt{p}$ there exists an $a\in \F_p$ such that $H(a)\neq 0$. At this $a$, we have $\Delta(a) = c\cdot H(a)^2$. Since $\Delta(a)$ is either zero or a square in $\F_p$ and $H(a)\neq 0$, therefore $ \Delta(a)\neq 0$.  Then, $\Delta(a)$ is a square in $\F_p^*$. Then,  $ \Delta(a) = c\cdot H^2(a)$ immediately implies that there exists a $b\in \F_p^*$ such that $c = b^2$. Thus, we get that $\Delta = (b\cdot H)^2$. Hence, $\Delta$ is a square in $\F_p[z]$. This completes the proof of Lemma \ref{lem: square-test}. \qed
\section{Proof of Lemma \texorpdfstring{\ref{lem: nonsquare-bound}}{3}: Bounding square evaluations}\label{sec: Proof of non-square evaluation bound}

Let $p\in \N$ be an odd prime number and $\Delta\in \F_p[z]$ be a non-square polynomial of degree $d$, i.e., there does not exist an $H\in \F_p[z]$ such that $\Delta  =  H^2$. Suppose $d\leq \frac{\sqrt{p}}{3}$. We want to prove that there are at most $\frac{2p}{3}$ field elements $a\in \F_p$ such that $\Delta(a)$ is either zero or a square in $\F_p^*$. Let $A_{0}, A_{s}, A_{ns}\subseteq \F_p$ be defined as follows
\[
   \begin{split}
   & A_{0} := \{a\in \F_p\,:\, \Delta(a)=0\}, \\
    &A_{s}:=\{a\in \F_{p}\,:\, \Delta(a) \neq 0, \Delta(a) \text{ is a square in } \F_p\},\\
    &A_{ns}:=\{a\in \F_{p}\,:\, \Delta(a) \text{ is not a square in } \F_p\}.
    \end{split}
\]
Note that $\{A_0, A_s, A_{ns}\}$ forms a partition of $\F_p$, which implies $|A_0\uplus A_s \uplus A_{ns}| = p$.

If $\Delta = cM^2$ for some quadratic non-residue $c \in \F_p^*$, then observe that when $M(a) \neq 0$, $\Delta(a)$ is not a square. Thus $A_s = \emptyset$, and $|A_0\uplus A_s| = |A_0| \leq \deg(M) = \frac{\deg(\Delta)}{2} \leq \frac{\sqrt{p}}{6} < \frac{2p}{3}$.

Now, assume $\Delta = cG$ for some monic, non-square $G \in \F_p[z]$ and some $c \in \F_p^*$. Let $\chi_2:\F_p\to \{0,1,-1\}$ be the quadratic character on $\F_p$ (Definition \ref{def: quadratic character}). Then, we have that $\chi_2(\Delta(a))$ is $1$ for every $a \in A_s$, $-1$ for every $a \in A_{ns}$, and $0$ for every $a\in A_0$. This implies,
\begin{equation} \label{eq: |As|-|Ans|}
   |A_s| - |A_{ns}| = \sum_{a\in \F_p} \chi_2(\Delta(a)) = \sum_{a\in \F_p} \chi_2(cG(a)) = \chi_2(c) \sum_{a\in \F_p} \chi_2(G(a)).
\end{equation}
Let $m_{\Delta}$ be the number of distinct roots of $\Delta$ in the algebraic closure of $\F_p$. As $\deg(\Delta) = d$, clearly $|A_0| \leq m_{\Delta}\leq d$.  We are interested in upper bounding $|A_0\uplus A_s|$, which can be expressed as
\[
   \begin{split}
    |A_0\uplus A_s| &= \frac{|A_0|+ |A_s|+ |A_{ns}| + |A_0| + |A_s| - |A_{ns}|}{2}\\
    & = \frac{|A_0 \cup A_s \cup A_{ns}| + |A_0| + |A_s| - |A_{ns}|}{2} \quad (\because \text{ $A_0, A_s,$ and $A_{ns}$ are disjoint})\\
    & \leq \frac{p + m_\Delta + \chi_2(c) \sum_{a\in \F_p} \chi_2(G(a))}{2} \quad (\because A_0\uplus A_s\uplus A_{ns} = \F_p, \text{and by Equation \eqref{eq: |As|-|Ans|}}),\\
    & \leq \frac{p+d+(d-1)\sqrt{p}}{2} \quad \text{(using $m_{\Delta}\leq d$; $\chi_2(c), \chi_2(G(a))\ \leq 1$; and by Claim \ref{clm: Weil's bound for multiplicative character})}\\
    & \leq \frac{p + \frac{\sqrt{p}}{3} +\left(\frac{\sqrt{p}}{3} - 1\right)\sqrt{p}}{2} \quad (\because d\leq \frac{\sqrt{p}}{3})\\\
    & <\frac{2p}{3}.
    \end{split}
\]
Thus, the number of $a\in \F_p$ such that $\Delta(a)$ is 0 or a square in $\F_p$ is less than $\frac{2p}{3}$, proving Lemma \ref{lem: nonsquare-bound}. \qed

\section{Downward self-reducibility of \texorpdfstring{$\NW$}{NW}} \label{appendix: downself NW}
In this section, we prove the downward self-reducibility of $\NW$. Note that the self-reducibility of $\NW$ is \emph{not} used in or related to the proof of any of the results in this work. 
\begin{observation} \label{obs: downward self NW}
Let $S \subseteq \F_q$, $k \in [2,|S|]$, then $\NW_{q,S,k}$ is downward self reducible.
\end{observation}
\begin{proof}
By definition  
\[\NW_{q,S,k}(\vecy) = \sum_{f \in \F_{q}[z]_{<k}} \prod_{a \in S} y_{a,f(a)}.\]
Fix a $b \in S$. Now, note that any polynomial $f$ can be written as $f(z) = g(z)(z-b) + f(b)$ by polynomial division. The polynomial $f$ uniquely determines $g$ and $f(b)$, and vice versa. Thus,

\[\NW_{q,S,k}(\vecy) = \sum_{f \in \F_{q}[z]_{<k}} y_{b,f(b)}\prod_{a \in S, a \neq b} y_{a,g(a)(a-b) + f(b)}.\]
For a fixed variable $y_{b,c}$, we get that the corresponding coefficient is the polynomial
\[ \sum_{g \in \F_{q}[z]_{<k-1}} \prod_{a \in S, a \neq b} y_{a,g(a)(a-b) + c}.\] Thus, we can rewrite $\NW_{q,S,k}$ as
\begin{equation}
    \NW_{q,S,k}(\vecy) = \sum_{c \in \F_q} y_{b,c} \NW_{q,S \backslash \{b\}, k-1 }(\vecy^{(c)}),
\end{equation}
where $\vecy^{(c)}$ is the set of variables $\{y_{u,c + (u-b)v}\}_{u \in S \setminus \{b\}, v \in \F_q}$. When $k = 1$, then $\NW_{q,S,1} = \sum_{c \in \F_q} \prod_{a\in S} y_{a,c}$.

Thus, oracle access to $\NW_{q,S \backslash \{b\}, k-1 }(\vecy^{(c)})$ can be used to evaluate $\NW_{q,S,k}$ at a given point, proving downward self-reducibility. 
\end{proof}

\end{document}